\documentclass[aps,pre,twocolumn,showpacs,amsmath,amssymb,superscriptaddress]{revtex4-2} 
\usepackage[utf8]{inputenc}
\usepackage{graphics,graphicx,color}
\usepackage{bm}
\usepackage{natbib}
\usepackage{amsmath,amssymb}
\usepackage{mathtools}
\usepackage{float}
\usepackage{verbatim}
\usepackage{dcolumn}

\usepackage{hyperref}
\hypersetup{
    colorlinks=true,
    citecolor=blue,
    linkcolor=blue,
    urlcolor=blue
}
\newcommand{\tw}{t_{\rm w}}
\newcommand{\dtb}{\Delta t_{\rm b}}
\newcommand{\be}{\begin{equation}}
\newcommand{\ee}{\end{equation}}
\newcommand{\bea}{\begin{eqnarray}}
\newcommand{\eea}{\end{eqnarray}}

\begin{document}
\title{Aging of an Athermal System: Space-Time Cluster Analysis of Spatiotemporal Relaxation Events} 

\author{Katharina Vollmayr-Lee}\email{kvollmay@bucknell.edu}
\affiliation{Department of Physics and Astronomy, Bucknell University,
      Lewisburg, Pennsylvania 17837, USA}
\author{Rituparno Mandal}
\affiliation{Institute for Theoretical Physics, University of G\"ottingen, Friedrich-Hund-Platz 1, 37077 G\"ottingen, Germany}
\affiliation{Soft Condensed Matter Group, Raman Research Institute, Bengaluru 560080, Karnataka, India}
\author{Peter Sollich}
\affiliation{Institute for Theoretical Physics, University of G\"ottingen, Friedrich-Hund-Platz 1, 37077 G\"ottingen, Germany}
\affiliation{Department of Mathematics, King's College London, Strand, London WC2R 2LS, United Kingdom}

\begin{abstract}
Using numerical simulation of a two-dimensional binary mixture of purely repulsive particles with harmonic interactions~
[Chacko \textit{et al.} Phys.~Rev.~Lett. 123, 108001 (2019)]
we study the aging of an athermal system at a packing fraction far above jamming. We probe the dynamics as the system dissipates energy with increasing waiting time, measured from the time of a quench from $T=\infty$ to $T=0$, using as indicator of relaxation events a measure of the velocity of a particle compared to the velocity of its neighbors. 
We identify both single particle rearrangement events and space-time clusters of connected events that characterize the multi-particle dynamics. We find non-trivial power law behavior for a range of physical observables, such as number of events and cluster size, during the aging process. The space-time clusters are mostly compact in both time and space and can be considered as the cores of irreversible plastic events.
We analyze the distribution of the number of cluster members, event duration, space-time cluster duration and the distribution of the quiescent time between successive events. We find a non-trivial coexistence of aging in the macroscopic behavior with renewal-type dynamics at single particle level and discuss the implications of this for coarse-grained modeling.
Overall, our work sheds light on hitherto unexplored spatiotemporal dynamics 
in 
aging athermal solids and has potential implications for understanding disordered materials such as foams and dense colloidal suspensions.

\end{abstract}

\maketitle

\section{Introduction}
For dense particulate disordered systems, complex dynamics has always been a point of interest. For example dynamical heterogeneities ({\textit{i.e.}}\ spatially heterogeneous regions of ``fast'' and ``slow'' particles; for review articles see \cite{GlotzerReview,boehmer,silescu,edigerReview,berthierdynhetbook}) and intermittent dynamics ({\it i.e.}\ heterogeneity in time) have been widely observed and analysed~\cite{Sibani2019,MandalSollich2021,HeuerJPC2008,Appignanesi2006,CandelierPRL2009,CandelierEtAlPRL2010,EvensonRuta2015,VasishtEtAlDelGadoPRL2018,BouzidEtAlDelGadoNatCom2017}.
These studies include a wide range of scenarios, from thermal to athermal systems, from fragile to strong glass formers, from polymer glasses to metallic glasses etc. Important examples are binary Lennard-Jones systems \cite{GlotzerReview,VogelDoliwaHeuerGlotzerJCP2004,KVLBakerEPL2006,KVLZippeliusPRE2005,KVLJCP2004,KVLKobBinderZippeliusJCP2002,FalkLangerPRE1998,CiamarraPastoreConiglioSoftMat2016,parsaeian08,castilloNatPhys2007,RuscherRottlerSoftMat2020,RuscherRottlerTribLet2021,SiboniRaabeVarnikEPL2015,SiboniRaabeVarnikEPL2015,Shimada2024}, soft spheres \cite{OligschlegerPRB1999,CandelierEtAlPRL2010,ParsaeianCastilloPRL2009,MavimbelaParsaeianCastillo2019,MosayebiIlgWidmerCooperDelGadoPRL2014,WidmerCooperPerryHarrowellReichmanJCP2009,WidmerCooperPerryHarrowellReichmanNatPhy2008,KeimEtAlPRL2014,SpeckChandlerJCP2012,ChackoEtalReichmanPRL2021}, 
the network forming strong glass former SiO$_2$ \cite{KVLCastilloJCP2016,helfferichepl2015,KVLZippeliusDefects,KVLPRL2013,Vogelpre2004,Vogelprl2004}, metallic glasses \cite{ShenEtalRuta2026,ruta2013,EvensonRuta2015,KlugeSchoberPRB2004,TeichlerDefectDiffForum1997}, polymers \cite{WarrenRottlerEPL2009,WarrenRottlerPRL2010,SmessaertRottlerPRE2013,helfferichepl2015,HelfferichEtAlPRE89partI,HelfferichEtAlPRE89partII,HelfferichEPJE2014}, gel networks~\cite{ColomboWidmerCooperDelGadoPRL2013,BouzidEtAlDelGadoNatCom2017}, emulsions~\cite{VasishtEtAlDelGadoPRL2018}, active matter~\cite{MandalSollich2021,MandalSollichPRL2020,MandalEtAlNatCom2020,ReichhardtReichhardtNewJPhys2018}, and colloids~\cite{MandalEtAlSoftMat2025,BrownEtAlYodhHabdasEPL2016,ZhangYunkerHabdasYodhPRL2011,MishraEtAlYodhPRE2019,MishraEtAlYodhJPCB2019,LatkaEtAlYodhHabdasEPL2009,YunkerEtAlYodhRepProgPhys2014,WeeksWeitzPRL2002,ChenEtAlWeeksPRE2010,NarumiEtAlWeeksSoftMat2011,WeeksEtAlScience2000}. Amongst these, most studies of athermal systems have either explored driven granular packings~\cite{AvilaSoftMat2016,CandelierPRL2009,DauchotMartyBiroliPRL2005,LechenaultDauchotEtAlEPL2008,BritoEtAlSoftMat2010} or quasistatic sheared athermal systems~\cite{StaniferManningSoftMatter2022,RidoutRockLiuPNAS2022,HeussingerChaudhuriBarratSoftMat2010}.

A number of the studies cited above have analysed single particle rearrangements as well as cooperativity among these rearrangement events~\cite{KVLBakerEPL2006,KVLPRL2013,helfferichepl2015,StaniferManningSoftMatter2022,CiamarraPastoreConiglioSoftMat2016,GebremichaelVogelGlotzerMolSim2004,GebremichaelVogelGlotzerJCP2004,VogelDoliwaHeuerGlotzerJCP2004,GebremichaelEtAlJCPB2005,OligschlegerPRB1999,WarrenRottlerEPL2009,WarrenRottlerPRL2010,SmessaertRottlerPRE2013,helfferichepl2015,HelfferichEtAlPRE89partI,HelfferichEtAlPRE89partII,HelfferichEPJE2014, CandelierEtAlPRL2010,CandelierPRL2009,ZhangYunkerHabdasYodhPRL2011,MishraEtAlYodhPRE2019,LatkaEtAlYodhHabdasEPL2009,YunkerEtAlYodhRepProgPhys2014,WeeksEtAlScience2000,SpeckChandlerJCP2012,KlugeSchoberPRB2004,TeichlerDefectDiffForum1997}. This has revealed striking resemblances in single particle rearrangements across a wide range of systems in non-equilibrium steady states generated by external driving~\cite{helfferichepl2015}. In contrast, how exactly the single particle dynamics takes place 
in {\em aging} non-equilibrium systems, specifically for an athermal system with steepest descent gradient dynamics, is still an open question.

Motivated by the work of Chacko \textit{et al.}~\cite{ChackoPRL2019} we study here aging in an overdamped athermal amorphous solid, where relaxation processes of the system slow down algebraically with time, generating dynamical heterogeneities and intermittent dynamics with an increasing length scale. 
The energy landscape for this athermal process has been studied recently \cite{Nishikawa2022,FolenaPRX2020,FolenaEtalJStatMech2021,GonzalezLopezLerner2020,FolenaPhysicaA_IntroReview}. 
Exploring the same system as in Ref.~\cite{ChackoPRL2019}, we focus on 
the {\em single particle dynamics} during the athermal aging process. We identify single particle rearrangement events and analyse in detail the spatiotemporal statistics of these events (defined for each particle) as well as collective rearrangements where events form space-time clusters. 
This includes features such as size, shape, and duration, 
all of which we show to have a non-trivial dependence on the age $t_{\rm w}$ after the quench. For the single particle dynamics we find striking similarities with single particle dynamics in other types of disordered systems, suggestive of a local renewal process triggering events. We discuss the implications of this for coarse-grained modeling of athermal dynamics and demonstrate that a model of independent clusters does not describe our data, implying that there must be structural memory or a similar mechanism that favors repeated triggering of events around certain particles.

\begin{figure}
\begin{center}
\includegraphics[width=0.4 \textwidth]{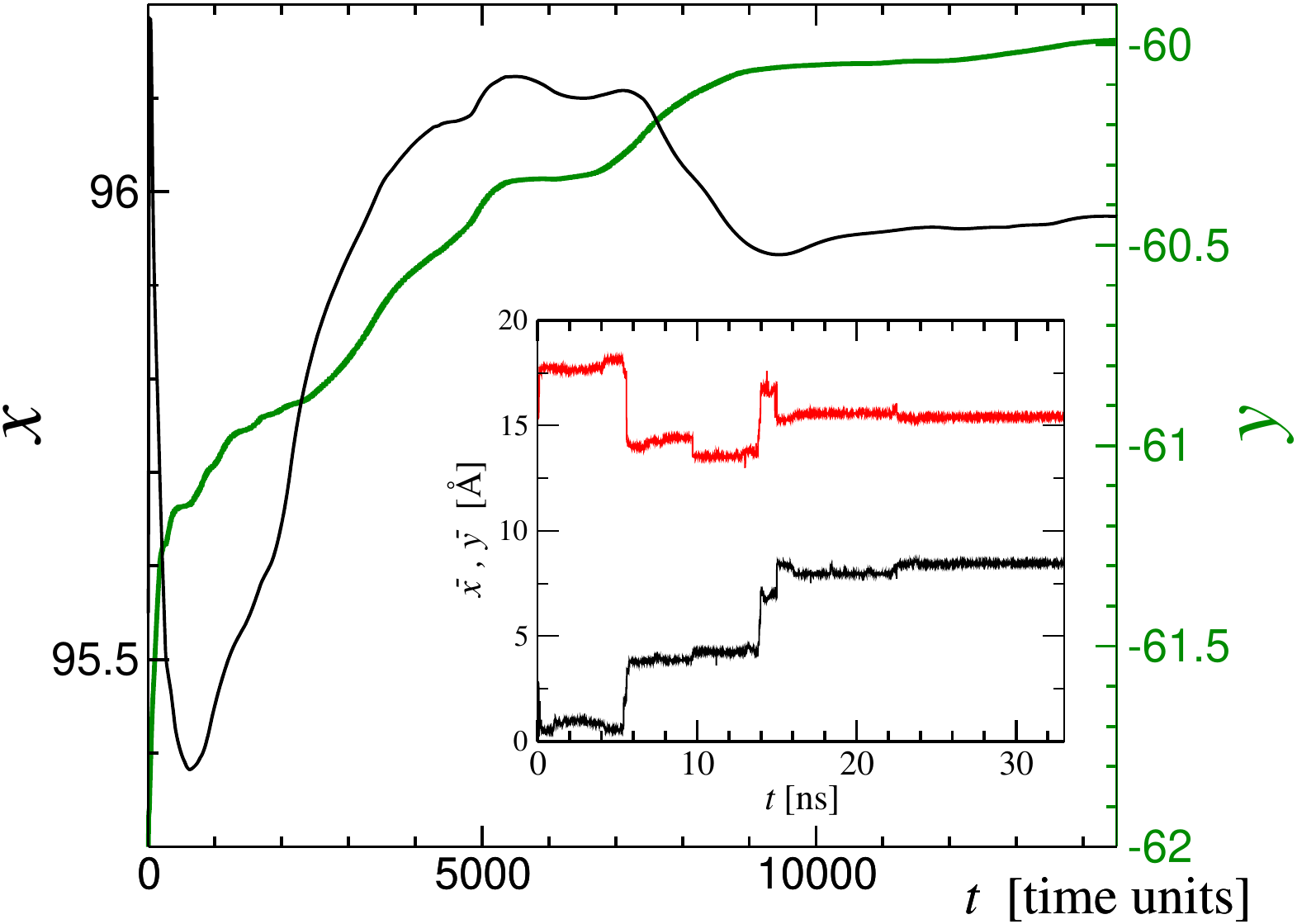}
\caption{Single particle trajectory: Lines show $x$ and $y$ components of the position of a typical particle as a function of time. The main panel shows an example for the system studied here, defined by Eqs.~(\ref{eq:Vij},\ref{eq:dridt}).
The inset shows trajectories for the glass former SiO$_2$ (taken from Fig.~1 of \cite{KVLZippeliusDefects}). These exhibit sharp jumps that are typical for thermal glasses, while the trajectories in our aging athermal system (main panel) are comparatively smooth.}
\label{fig:traj_CodeMarch31_0035_4255}
\end{center}
\end{figure}

\begin{figure*}
\begin{center}
\includegraphics[width=0.92 \textwidth]{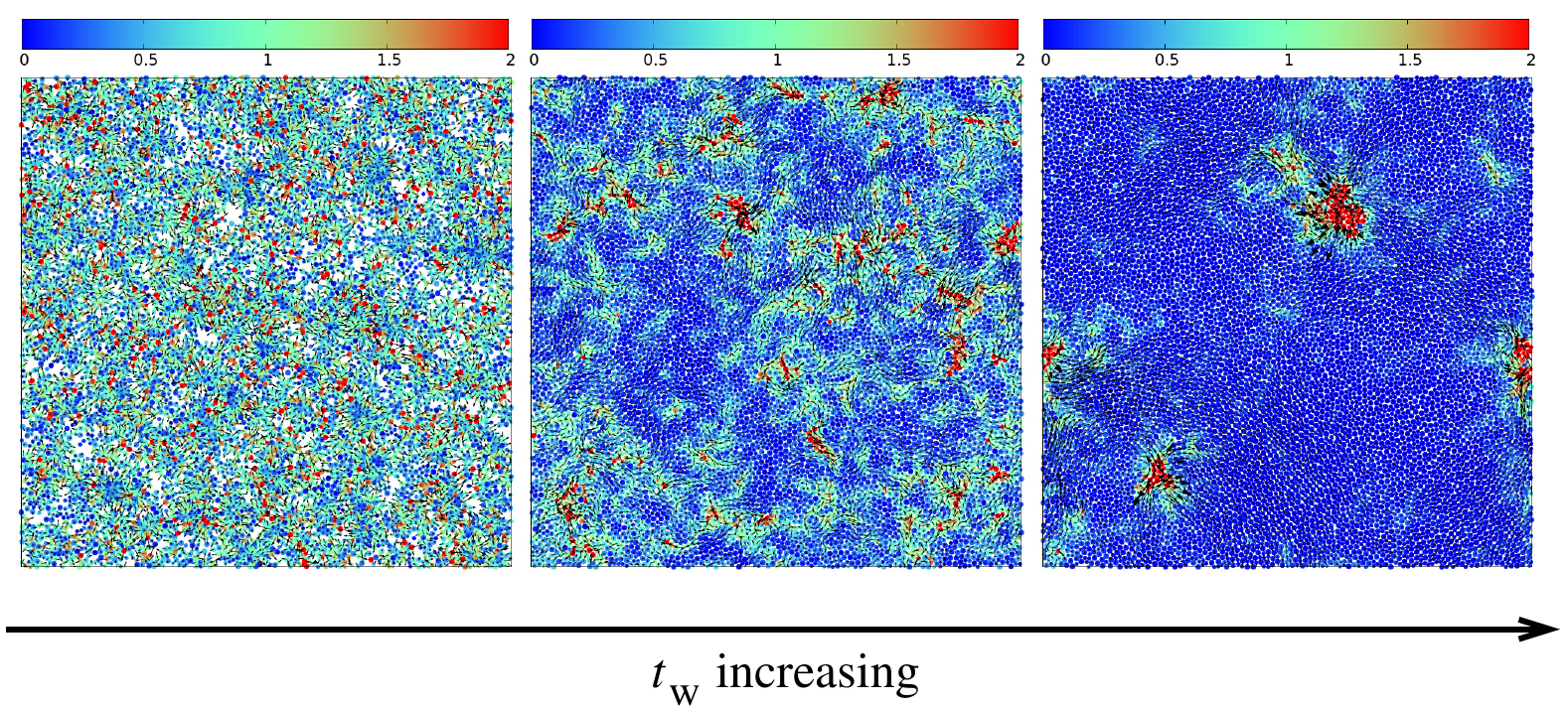}
\caption{Snapshots of the particle positions at times $t_{\rm w}=10, 10^3,$ and $1.2 \times 10^5$,  
where $t_{\rm w}=0$ corresponds to the starting time. Color indicates $v_{{\rm diff},i}$ as defined in Eq.~(\ref{eq:vdiffi}), with values from 0 (blue) to 2 and larger (red). Arrows on each particle indicate normalized velocity vectors with components $(v_{x,i}/\sqrt{\langle v^2 \rangle}, v_{y,i}/\sqrt{\langle v^2 \rangle})$ where
$\langle v^2 \rangle$ is the instantaneous mean square velocity. (For visibility we multiplied the normalized velocity vectors by a factor of two.) Snapshots are for the complete system, so $-L/2 < x < L/2$ and $-L/2 < y < L/2$ with $L/2=113.64$.}
\label{fig:snapshotsvdiff}
\end{center}
\end{figure*}

The paper is organized as follows. In Section \ref{sec:Methodology} we set out our methodology. In subsection \ref{sec:ModelSimul} we start by giving details of the model and the numerical simulation. Next, in subsection \ref{sec:EventCriterion}, we discuss how we define events at the scale of a single particle. Space-time clusters, which describe spatiotemporally cooperative rearrangements, are defined in subsection \ref{sec:SpaceTimeCluster}. 
We present our results in Sec.~\ref{sec:Results}, study the implications for coarse-grained modeling in Sec.~\ref{sec:numerical_model}, 
and give a discussion and summary in Sec.~\ref{sec:DiscussionsSummary}.

\section{Methodology}
\label{sec:Methodology}

In this section we discuss the details of our simulation approach and the definitions of single particle events and space-time clusters. The parameters and definitions given here will be used throughout the rest of the article.

\subsection{Model \& Simulation}
\label{sec:ModelSimul}
We use the same model as Chacko \textit{et al.}~\cite{ChackoPRL2019}, originally proposed by Durian~\cite{durianPRL1995,DurianPRE1997} to describe the dynamics of athermal dense solids such as foams. The interaction potential $V_{ij}$ between two particles $i$ and $j$ is a harmonic repulsion when particles overlap and zero otherwise:
\begin{equation}
\label{eq:Vij}
    V_{ij} =  \frac{1}{2} G R^d \left(1-\frac{r_{ij}}{(R_i+R_j)}\right)^2
                        \theta (R_i+R_j-r_{ij})\ .
\end{equation}
Here $r_{ij}$ is the distance between the particles and $R_i$ and $R_j$ are their radii. The Heaviside function $\theta(\ldots)$ ensures that the potential is non-zero only when the particles overlap. The prefactor $GR^d$ sets the energy scale, with $G$ an elastic modulus, $R$ a typical particle size and $d$ the spatial dimension.
We study a binary mixture of $N_A=N_B=5000$ particles of type A and B, {\it i.e.}\ $N=N_A+N_B=10^4$ particles overall, with radii $R_A=R$, $R_B=1.4 R$ and in $d=2$ spatial dimensions. 
We simulate the athermal dynamics with the following equation of motion:
\begin{equation}
     \frac{\mathrm{d}\mathbf{r}_i}{\mathrm{d}t}
    = - \frac{1}{\zeta}\sum \limits_{j \ne i}
     \frac{\partial V \left (\left |\mathbf{r}_i-\mathbf{r}_j \right | \right )}
          {\partial \mathbf{r}_i}.
 \label{eq:dridt}
\end{equation}
We choose units of time, length and energy such that the drag coefficient $\zeta$, the particle radius of $A$-type particles $R$, and the elastic modulus $G$ are all unity. We integrate Eq.~(\ref{eq:dridt}) with periodic boundary conditions and with the Euler integration scheme with fixed time step $\Delta t=10^{-2}$ 
for $1.6 \times 10^7$ integration steps.
For all simulations the packing fraction is kept fixed at the large value $\phi=0.9$. We perform $50$ independent simulation runs, in each case starting at time $t=0$ with random initial particle positions, uniformly distributed within the simulation box. The athermal relaxation dictated by the dynamics defined in Eq.~(\ref{eq:dridt}), up to the waiting time $t_{\rm w}$, determines the age of the system.  

In the next subsection, we start by defining the relaxation events, which subsequently allow us to define space-time clusters of events overlapping in both time and space. We then analyse the statistics of such events by examining the size, time scale, and shape associated with these space-time clusters, comparing wherever possible with previous results on dense disordered systems.

\subsection{Event Criterion}
\label{sec:EventCriterion}

\begin{figure}
\begin{center}
\includegraphics[width=\columnwidth]{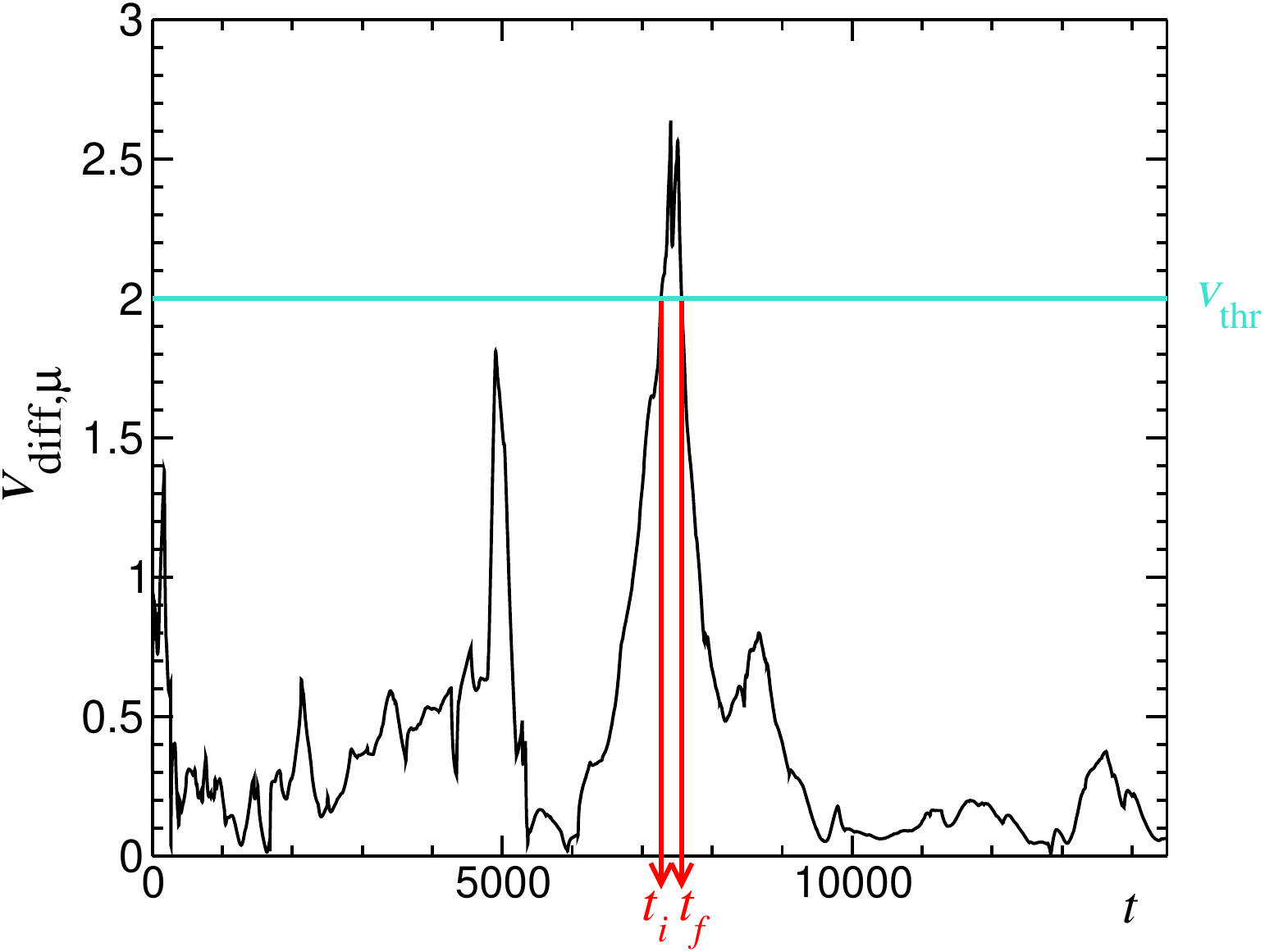}
\caption{Definition of relaxation event. Shown is a time series of $v_{{\rm diff}}$ for a typical particle. We say a relaxation event is in progress once $v_{\rm diff}$ exceeds a threshold, taken as $v_{\rm thr}=2$. This defines the start time $t_{\rm i}$ (at position ${\mathbf r}_i$) and end time $t_{\rm f}$  (at position ${\mathbf r}_f$) of an event.
         }
\label{fig:jumpdef_v2}
\end{center}
\end{figure}
In previous studies \cite{KVLJCP2004,KVLBakerEPL2006,KVLPRL2013,KVLZippeliusDefects,HelfferichEtAlPRE89partI,HelfferichEtAlPRE89partII,WarrenRottlerEPL2009,WarrenRottlerPRL2010,CandelierPRL2009,LatkaEtAlYodhHabdasEPL2009} single-particle trajectories were analyzed and plastic events were identified as occurring when the time averaged position of a particle undergoes a sudden jump, of a size significantly larger than the average fluctuations about the time-averaged position. The inset of Fig.~\ref{fig:traj_CodeMarch31_0035_4255} shows an example. However, in our athermal system this approach is not applicable because single-particle trajectories are continuous and smooth, as shown in the main panel of Fig.~\ref{fig:traj_CodeMarch31_0035_4255}. As an alternative to jump criteria, plastic events can be detected using the quantity $D^2_{{\rm min},i}$~\cite{FalkLangerPRE1998}, which quantifies the degree of non-affinity in particle displacements around particle $i$. Because displacements are involved, the calculation of $D^2_{{\rm min},i}$ requires information about the positions of a particle and its neighbors at two different times, or equivalently positions and velocities of a particle and its neighbors at a single time. To identify the microscopic relaxation events in our system, we take an approach similar to this.
However, we directly calculate a quantity (for each particle $i$) that measures how unusual the velocity of a particle is compared to the average velocity of its neighbors. We thus use the following identifier $v_{{\rm diff},i}(t)$ for relaxation events:
\begin{equation}
v_{\rm diff,i}(t) = \sqrt{ 
     \frac{\left ( 
        \mathbf{v}_i(t) - \frac{\sum_j f_{\rm w}(r_{ij}) \mathbf{v}_j(t)}
                          {\sum_j f_{\rm w}(r_{ij})}
            \right)^2
     }
     {\frac{1}{N} \sum \limits_{j=1}^N \mathbf{v}_j^2(t)}
    }
 \label{eq:vdiffi}
\end{equation}
Here $\mathbf{v}_i(t) = \frac{\mathrm{d}\mathbf{r}_i}{\mathrm{d}t}$ 
is the instantaneous velocity and the weight function $f_{\rm w}$ is defined as 
\begin{equation}
 f_{\rm w}(r_{ij}) = \left ( 1 - \frac{r_{ij}^2}{r_{\rm cut}^2} \right )
                 \, \theta(r_{\rm cut}-r_{ij})
\end{equation}
with cutoff  $r_{\rm cut}=4R_B=5.6$.
\begin{figure}
\begin{center}
\includegraphics[width=\columnwidth]{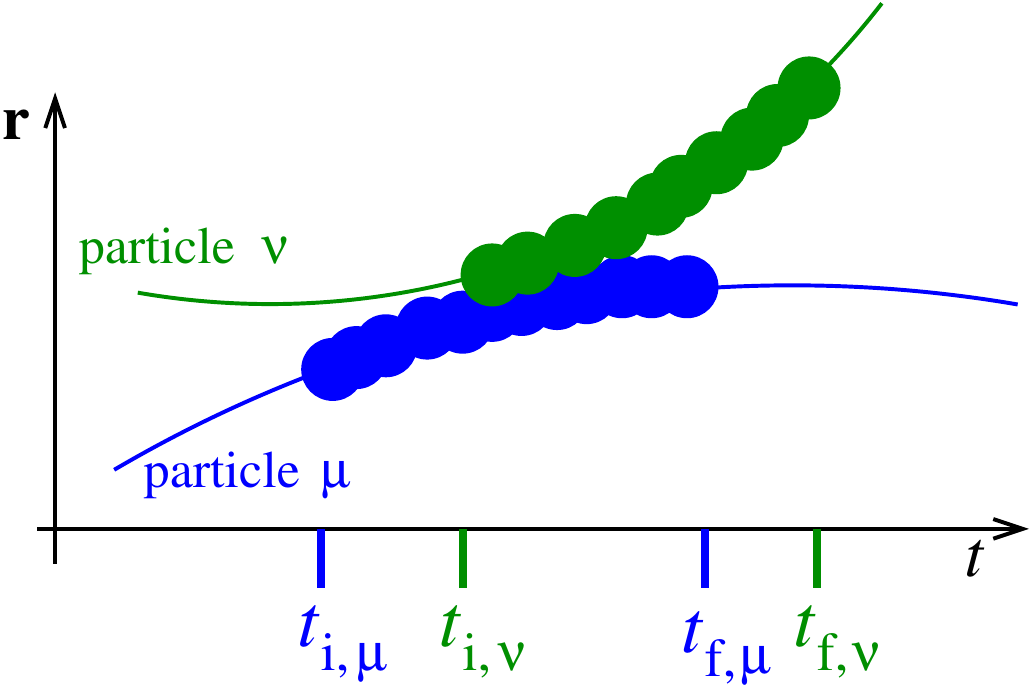}
\caption{Sketch of condition for two relaxation events to be connected, {\it{i.e.}}\ in the same space-time cluster; see Eqs.~(\ref{eq:connectdefti},\ref{eq:connectdeftR}). Particle $\mu$ has a relaxation event 
starting at time 
$t_{{\rm i},\mu}$ and ending at time $t_{{\rm f},\mu}$. The relaxation event of particle $\nu$ from $t_{{\rm i},\nu}$ to $t_{{\rm f},\nu}$ is connected to the first event if particles $\mu$ and $\nu$ overlap when the second event starts, {\it{i.e.}}\ at $t_{{\rm i},\nu}$.
}\label{fig:conneteventsdef}
\end{center}
\end{figure}
By using this weight function, which drops to zero continuously as $r_{ij}$ approaches the cutoff $r_{\rm cut}$, we assign the average velocity of the neighboring particles while avoiding discontinuities due to discrete changes in the number of neighbors within the cutoff radius $r_{\rm cut}$. Furthermore, since the kinetic energy of the system continues to decrease during the aging process~\cite{ChackoPRL2019}, we use in Eq.~(\ref{eq:vdiffi}) the velocity relative to the neighbors normalized by the mean (over all particles) squared velocity. Fig.~\ref{fig:snapshotsvdiff} shows an intensity plot of the event indicators $v_{\rm diff,i}$ for all particles $i$, at waiting times
$t_{\rm w}=10, 10^3,$ and $1.2 \times 10^5$. The color indicates $v_{{\rm diff},i}$ ranging from $0$ (blue) to $2$ and above (red).

Looking at typical time series of $v_{\rm diff}$ for a given particle, we find that they exhibit sharp peaks that correlate well with plastic events identified visually from movies of the dynamics. As illustrated in Fig.~\ref{fig:jumpdef_v2}, we therefore say that a particle undergoes a relaxation event (or ``jump'') during the time
when $v_{{\rm diff}}(t) > v_{\rm thr}$. For all results shown in this paper, we choose the corresponding threshold value as $v_{\rm thr}=2$. With this criterion for events, we 
obtain an initial time $t_{\rm i}$  and initial particle position ${\mathbf r}_{\rm i}$ for each event, and similarly a final time $t_{\rm f}$ and a final position ${\mathbf r}_{\rm f}$. 
Already the individual events that we identify are therefore extended in space-time, having a certain duration and particle displacement. This is different from jump analyses performed earlier 
\cite{KVLJCP2004,HelfferichEtAlPRE89partI,OligschlegerPRB1999,WarrenRottlerEPL2009,WarrenRottlerPRL2010,YunkerEtAlYodhRepProgPhys2014,KlugeSchoberPRB2004}, where jump events were assigned to a specific time so that a space-time analysis only entered once clusters of jump events were considered. In the work presented here, the smooth single particle trajectories (see Fig.~\ref{fig:traj_CodeMarch31_0035_4255}) lead us to a definition of events that are themselves inherently spatiotemporal in nature.

In the following we 
report only 
events with $t_{\rm i}>\Delta t$ as temporal properties of events before this point are inaccessible due to our finite simulation time step. We will also reserve $i$ as the index for ``initial'' and therefore switch to using Greek letters $\mu$, $\nu$ as particle indices instead of  $i$, $j$. 

\subsection{Space-Time Cluster Definition}
\label{sec:SpaceTimeCluster}
\label{sec:clusterdef}

Fig.~\ref{fig:snapshotsvdiff} indicates that there is an increase in spatial correlations as $t_{\rm w}$ increases along the sequence of snapshots from left to right: we find extended regions of  particles with $v_{{\rm diff},\mu}(t) \lessapprox 0.1$ (blue region in Fig.~\ref{fig:snapshotsvdiff}) and small regions of particles with $v_{{\rm diff},\mu}(t) \geqslant 2.0$ (red regions). These spatially correlated structures become more pronounced (see Fig.~\ref{fig:snapshotsvdiff} right) at the latest time shown, $t_{\rm w}=1.2 \times 10^5$. This observation is consistent with the results of Ref.~\cite{ChackoPRL2019}, which reported similar behavior in snapshots of the particle velocities (using a color scale in $\log_{10} v$ centered around the median value).

\begin{figure}
\begin{center}
\includegraphics[width=\columnwidth]{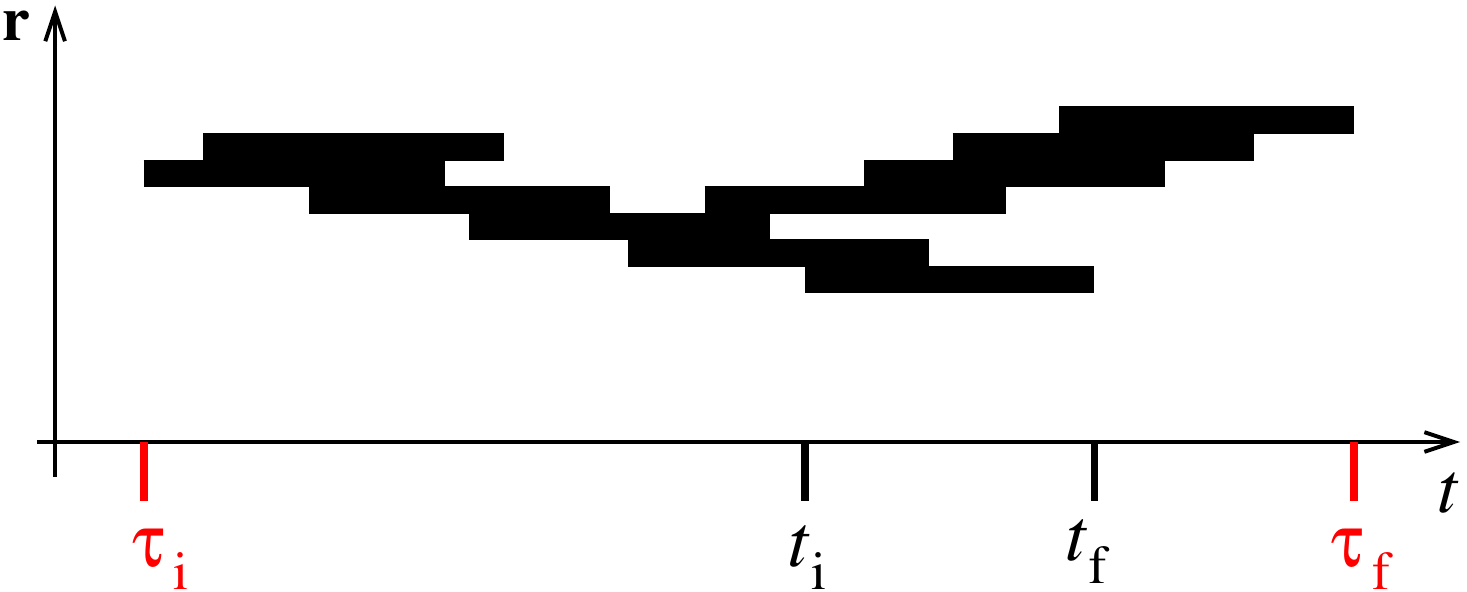}
\caption{Sketch of a space-time cluster. Each individual event is shown as a horizontal line because the change in position of a particle during an event is typically small.
The thickness of the line corresponds to the diameter 
of the corresponding particle in this representation with only one spatial dimension. When the lines representing two events overlap, they are connected according to the definition in Eqs.~(\ref{eq:connectdefti},\ref{eq:connectdeftR}). 
The sketch also illustrates the definitions of the start and end time of a space-time cluster, $\tau_{\rm i}$ and $\tau_{\rm f}$, which are the smallest start time $t_{\rm i}$ and largest end time $t_{\rm f}$, respectively, of all events in the cluster.}
\label{fig:clustertauitaufdef}
\end{center}
\end{figure}

To quantify these spatial correlations we now define space-time clusters. As illustrated in Fig.~\ref{fig:conneteventsdef}, we say that two events 
of particles $\mu$ and $\nu$, 
with start times $t_{i,\mu}$ and $t_{i,\nu}$ 
and end times $t_{f,\mu}$ and $t_{f,\nu}$, are connected if the following two conditions are satisfied:
\begin{eqnarray}
t_{{\rm i},\mu} \le t_{{\rm i},\nu} &\le&  t_{{\rm f},\mu} \label{eq:connectdefti}\\
\left | \mathbf{r}_{\mu}(t_{{\rm i},\nu}) - \mathbf{r}_{\nu}(t_{{\rm i},\nu}) \right | & \le & 
R_{\mu} + R_{\nu}
\label{eq:connectdeftR}
\end{eqnarray}
In words, particle $\nu$ must start an event while an event 
of  
particle $\mu$ is ongoing, and at that point in time the two particles must interact. 
When two events are connected in this way, we assign them to the same space-time cluster. As sketched in Fig.~\ref{fig:clustertauitaufdef} 
for one cluster, the resulting clusters are extended in space and in time (vertical and horizontal axis in Fig.~\ref{fig:clustertauitaufdef}). We define the start time $\tau_{\rm i}$ of a cluster as the smallest start time $t_{\rm i}$ of the events within it, and similarly the cluster end time $\tau_{\rm f}$ as the latest $t_{\rm f}$ of the events in the cluster.

\begin{figure}[t]
\begin{center}
\includegraphics[width=\columnwidth]{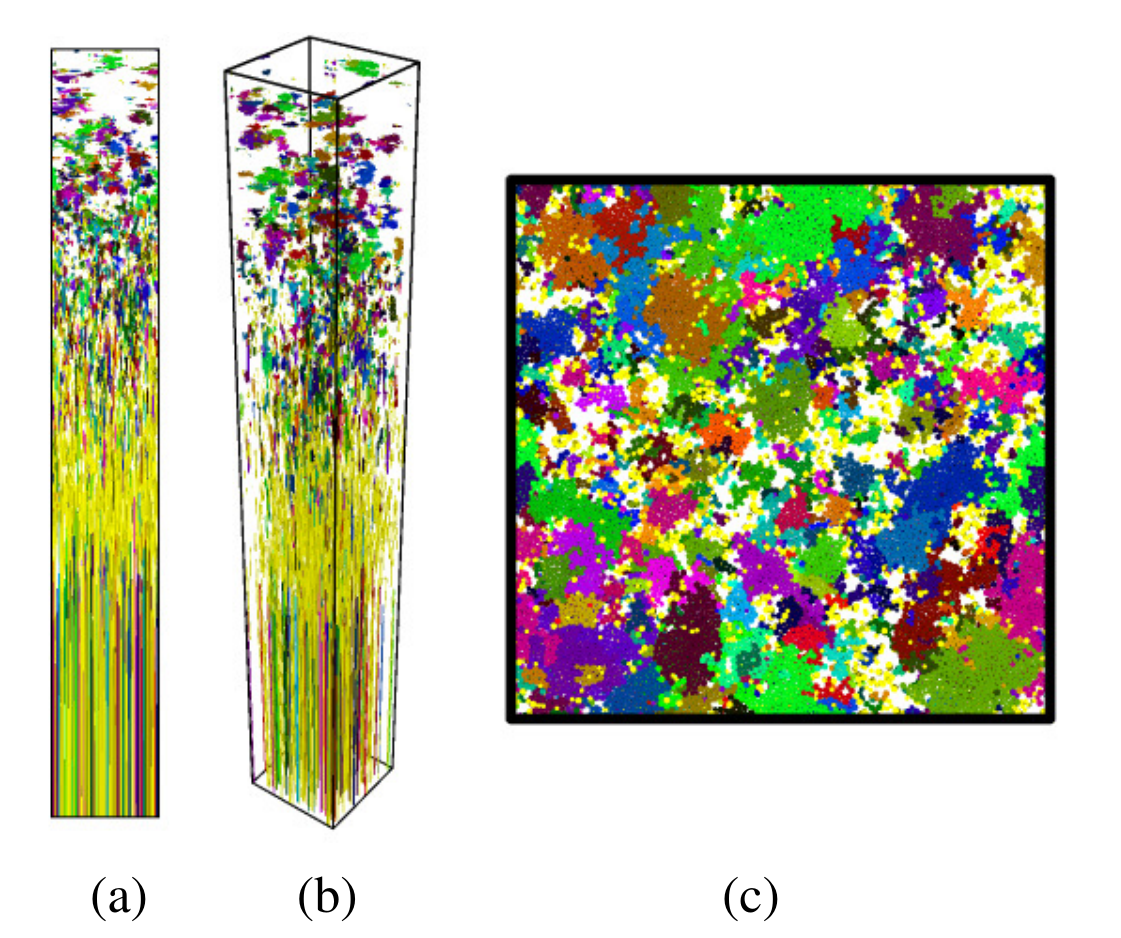}
\caption{Space-time clusters of events for one simulation run. The vertical $z$-axis shows logarithmic age, $z=\ln(t_{\rm w})$ 
for $t_{\rm w} \in [0.01,1.2\times 10^5]$.
Each event is shown as a cylinder with base $(x_{\rm i},y_{\rm i})$, the initial position of the particle concerned, and radius depending on the particle type. The length of the cylinder is proportional to $\ln(t_{\rm f}/t_{\rm i})$. We show three different projections: (a) $(x,z)$ (side view), (b) three dimensional view,  (c) $(x,y)$ projection (top view). All events in a single space-time cluster are shown in the same color. The smallest clusters with only $1$ or $2$ members are plotted in yellow. The clusters are initially small as is visible in (a,b) but become fewer and larger with increasing age $t_{\rm w}$.}
\label{fig:jevents_clustcoltw1to12000000_threeViews}
\end{center}
\end{figure}

Using the definitions above, we identify all events during each simulation run and group them into space-time clusters. 
Fig.~\ref{fig:jevents_clustcoltw1to12000000_threeViews} shows these space-time clusters for one simulation run and for times $t_{\rm w}=0.01$ 
to $t_{\rm w}=1.2 \times 10^{5}$, in three different projections of the three-dimensional space-time. In (a) the horizontal coordinate is a space coordinate and in both (a) and (b) the vertical axis is time; in (c) the space-time clusters are viewed from the top, {\it{i.e.}} they are projected onto the spatial plane, with the horizontal and vertical axes corresponding to the $x$ and $y$ coordinates. Events belonging to the same cluster are shown with the same color. The smallest clusters, consisting of one or two events, are shown in yellow. One observes that with increasing age $t_{\rm w}$ fewer clusters occur while their size increases. Since our criterion for an event to occur is how unusual a particle's velocity is compared to the velocities of its neighbors, the increasing size of clusters indicates increasing {\it{dynamical heterogeneities}}. After this qualitative overview, we present in the following section 
a detailed analysis of the events and space-time clusters. 

\section{Results}
\label{sec:Results}

We start with an analysis of the number of new events and new clusters per unit time, {\em i.e.}\ the rate at which events and clusters appear. We then quantify the cluster size by counting the number of events of each cluster, followed by an analysis of various time scales of the clusters. We finally characterize the shape of the clusters, {\it{i.e.}}\ their compactness in space and in time. 

\subsection{Number of New Events and Number of New Clusters per Unit Time}
\label{sec:dCdt}

In this section we characterize the number of events and clusters observed during the athermal aging process. Since our analysis is for space-time events and clusters, this needs some care. We do not count the number of events and clusters occurring {\em at} a specific time $t_{\rm w}$, because this would mix new events/clusters, appearing at or just before $t_{\rm w}$, with others that have been ongoing for some time. As such it would relate to a mix of past, present and future~\footnote{This aspect will be important when we relate our results to the work of Chacko \textit{et al.}~ \cite{ChackoPRL2019}: there, all ongoing events at a chosen time were analysed, and the total number of particles identified as taking part in an event was kept constant at $10\%$ of the total number, {\em i.e.}\ at $0.1N$. 
}. Instead we count the number of new events/cluster occurring in a time interval. To avoid having to bin time, we 
actually measure the cumulative numbers
\begin{align}
    C_{\rm e}(t) &  = \mbox{number of events with} \quad t_{\rm i} \le t \\
    C_{\rm cl}(t) & = \mbox{number of clusters with} \quad \tau_{\rm i} \le t 
\end{align}
To obtain uncertainties, we analyze the 50 independent simulation runs in five subgroups, each containing ten independent simulation runs. For each subgroup all events are sorted by their $t_{\rm i}$ and $\tau_{\rm i}$, respectively, and are numbered accordingly. The resulting pairs $(C_j,t_j)$, where $C_j$ is the total number of events that have started up to time $t_j$, are our numerical realization of $C_{\rm e}(t)$. For $C_{\rm cl}(t)$ we proceed analogously.

\begin{figure}[h]
\vspace*{3mm}
\begin{center}
\includegraphics[width=\columnwidth]{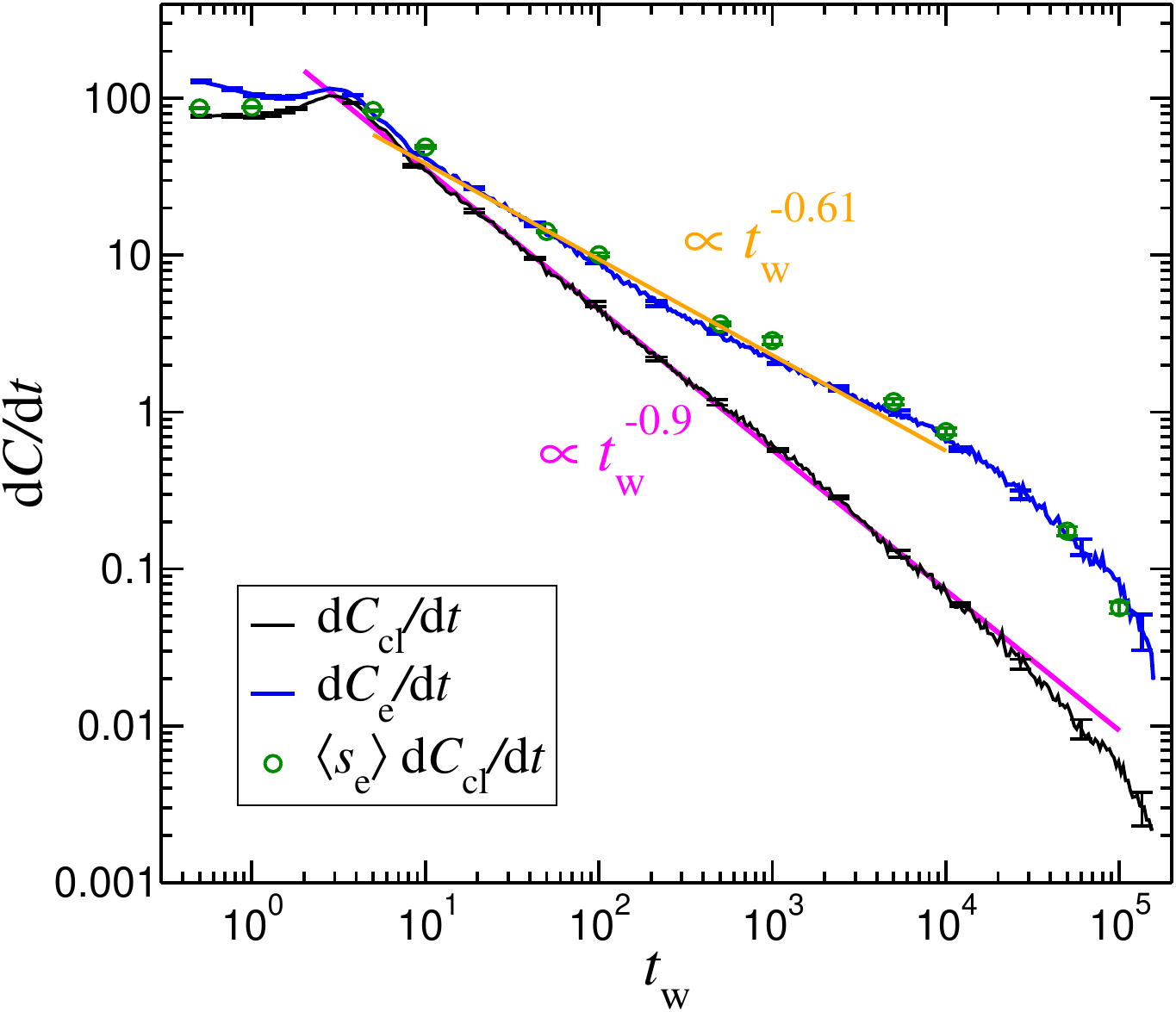}
\caption{The number of new events and clusters appearing per unit time, {\em i.e.}\, $\frac{{\rm d}C_{\rm e}}{{\rm d}t}$ and 
$\frac{{\rm d}C_{\rm cl}}{{\rm d}t}$,  respectively, plotted against age $t_{\rm w}$. 
Error bars show uncertainties estimated from results for five independent subgroups of simulation runs.
The magenta line is a power law fit for the range $3 \le t_{\rm w} \le 2 \times 10^4$ with exponent $-0.9$.
We also show that $\frac{{\rm d}C_{\rm e}}{{\rm d}t}$ is well approximated by $\langle s_{\rm e} \rangle 
\frac{{\rm d}C_{\rm cl}}{{\rm d}t}$ where $\langle s_{\rm e} \rangle$ is the average number of events in a cluster (see Sec.~\ref{sec:ClusterSize}).
The orange line is a power law fit for the range $5 \le t_{\rm w} \le 10^4$ with exponent $-0.61$ consistent with 
$\langle s_{\rm e} \rangle 
\frac{{\rm d}C_{\rm cl}}{{\rm d}t} \propto t_{\rm w}^{0.29} \times t_{\rm w}^{-0.9}$
(for $\langle s_{\rm e}\rangle$ see Sec.~\ref{sec:ClusterSize}).
}
\label{fig:dCdtNclNe}
\end{center}
\end{figure}

The rate of appearance of new events or clusters is then determined by a numerical derivative, which for smoothness we take 100 events or clusters apart:
\begin{equation}
    \frac{{\rm d}C}{{\rm d}t}(t_j)= \frac{
 \frac{C_{j+50}+C_{j+49}}{2} -  \frac{C_{j-50}+C_{j-49}}{2}
 }{
 \frac{t_{j+50}+t_{j+49}}{2} -  \frac{t_{j-50}+t_{j-49}}{2}
} \mbox{.}
\end{equation}
The resulting values of $\frac{{\rm d}C}{{\rm d}t}(t_j)$ are then averaged over uniform bins on a logarithmic time axis, and plotted against the average of the $t_j$ in each bin.
Uncertainties are estimated from the standard deviation among the five independent subgroups of simulation runs. 
The resulting 
$\frac{{\rm d}C_{\rm e}}{{\rm d}t}$ and 
$\frac{{\rm d}C_{\rm cl}}{{\rm d}t}$ are shown in Fig.~\ref{fig:dCdtNclNe}.

Consistent with Fig.~\ref{fig:jevents_clustcoltw1to12000000_threeViews}, the number of new events and the number of new clusters per unit time both decrease with increasing age $t_{\rm w}$. For the interpretation of these and all following cluster analysis results, we should exclude large $t_{\rm w} \gtrapprox 10^4$ because of the finite duration of the simulation runs of $t_{\rm tot}=1.6 \times 10^5$ and because events are only identified if $t_{\rm f} < t_{\rm tot}$.
For $t_{\rm w}\in [3,2\times 10^4]$, so below this limit, we find that $\frac{{\rm d}C_{\rm cl}}{{\rm d}t}(t)$ decays as a power law with exponent $-0.9$. For the number of new events, 
Fig.~\ref{fig:dCdtNclNe} shows that 
$\frac{{\rm d}C_{\rm e}}{{\rm d}t}(t)$  is well approximated by $\langle s_{\rm e} \rangle 
\frac{{\rm d}C_{\rm cl}}{{\rm d}t}(t)$ where $\langle s_{\rm e} \rangle$ is the average number of events in a cluster as described in the next subsection.
We also include in Fig.~\ref{fig:dCdtNclNe} a power law fit to $\frac{{\rm d}C_{\rm e}}{{\rm d}t}$ for the range $t_{\rm w} \in [5,10^4]$. This fit 
$\frac{{\rm d}C_{\rm e}}{{\rm d}t} \propto t_{\rm w}^{-0.61}$ is consistent with $\langle s_{\rm e} \rangle 
\frac{{\rm d}C_{\rm cl}}{{\rm d}t} \propto t_{\rm w}^{0.29} \times t_{\rm w}^{-0.9}$.

\subsection{Cluster Size}
\label{sec:ClusterSize}

\begin{figure}[h]
\begin{center}
\includegraphics[width=\columnwidth]{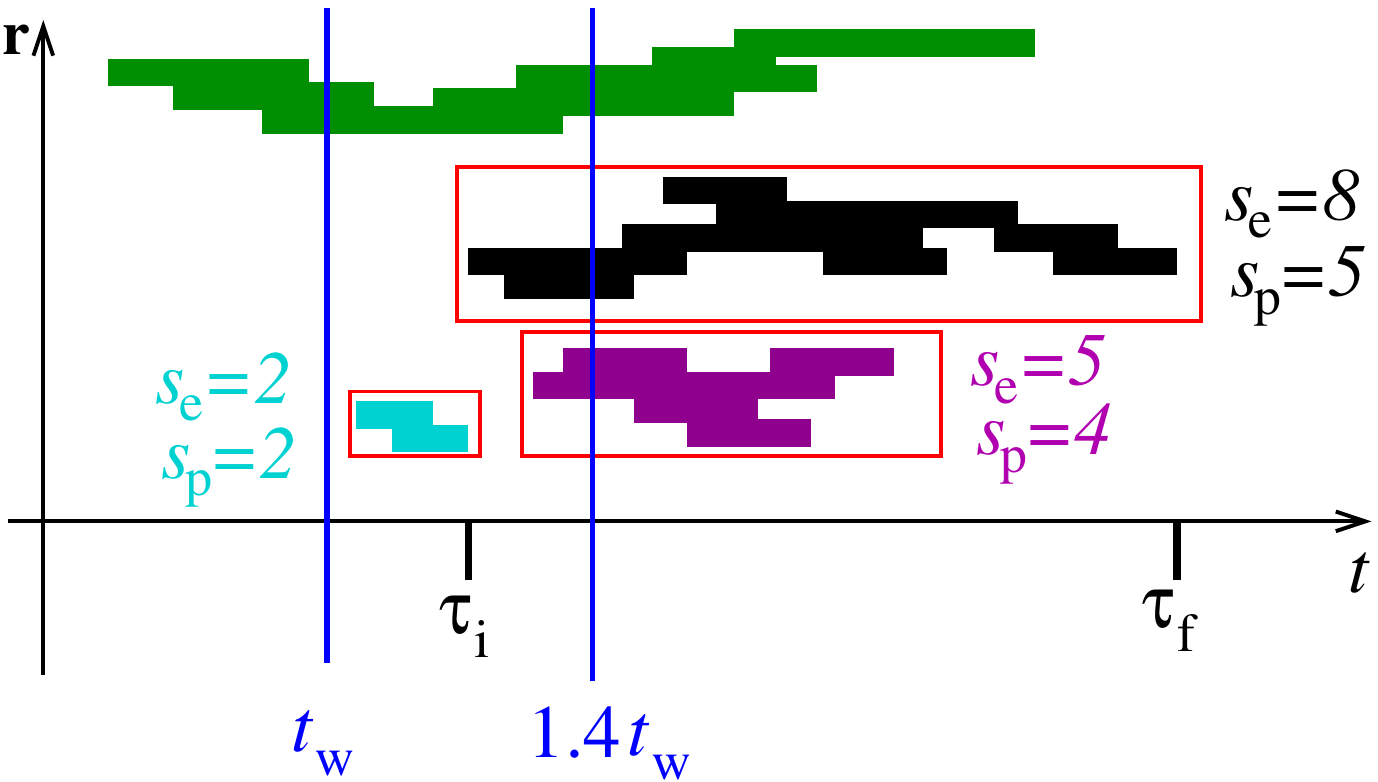}
\caption{Sketch illustrating which clusters are analyzed for a given waiting time $t_{\rm w}$: we select all clusters (indicated by red frames) 
with $t_{\rm w} \le \tau_i \le 1.4 t_{\rm w}$. We define cluster size via either $s_{\rm e}$, the number of relaxation events within a cluster, or via $s_{\rm p}$, the number of distinct particles undergoing relaxation events belonging to the cluster.}
\label{fig:sespdef}
\end{center}
\end{figure}

\begin{figure}[h]
\begin{center}
\includegraphics[width=\columnwidth]{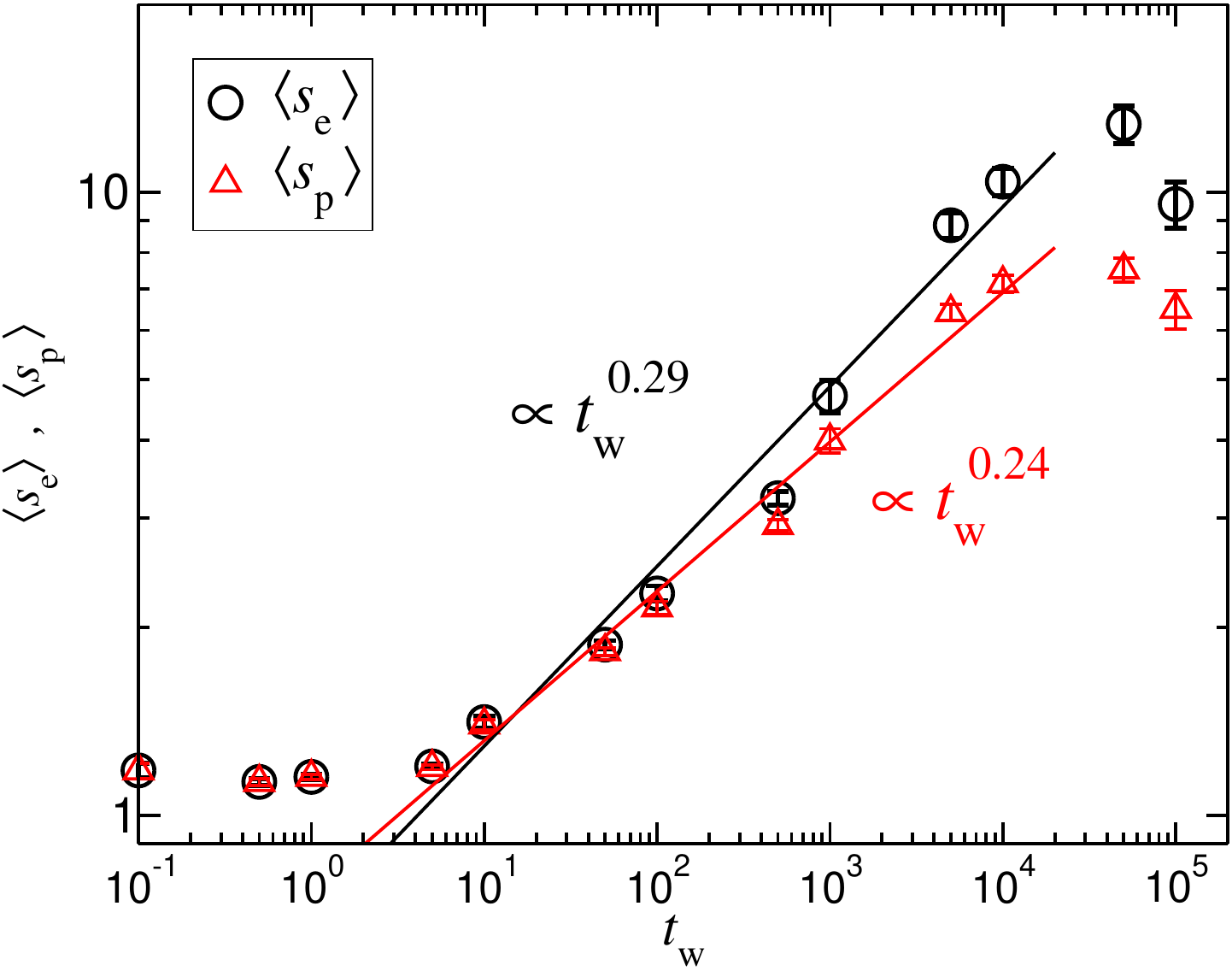}
\caption{Average cluster sizes $\langle s_{\rm e}\rangle$ and $\langle s_{\rm p}\rangle$ as defined in the text and in Fig.~\ref{fig:sespdef}, shown as a function of $t_{\rm w}$. 
}
\label{fig:sesptwrangeoftw}
\end{center}
\end{figure}

In this section we analyze the size of space-time clusters by counting the number of relaxation events or particles they contain, and how this size changes over time. 
We analyze clusters that start in the time range $[t_{\rm w}, 1.4 \, t_{\rm w}]$ (which means  $t_{\rm w} \le \tau_i \le 1.4 t_{\rm w}$; see Fig.~\ref{fig:sespdef} for a schematic). This definition ensures that the duration of a space-time cluster does not affect whether it is included in the statistics for a given waiting time $t_{\rm w}$; instead, it is only the cluster start time $\tau_{\rm i}$ that determines to which $t_{\rm w}$-bin the cluster is assigned. The time interval $[t_{\rm w}, 1.4 \, t_{\rm w}]$ is chosen to ensure that we continue to acquire enough statistics as $t_{\rm w}$ increases. 
Space-time clusters are identified as described in \ref{sec:clusterdef} and we define the size $s_{\rm e}$ as the number of relaxation events belonging to a cluster. As an alternative
we also determine $s_{\rm p}$ as the number of distinct particles to which the events in a cluster are associated. As a particle can in principle undergo multiple relaxation events within a space-time cluster (see sketch in Fig.~\ref{fig:sespdef}), one has $s_{\rm p}\leq s_{\rm e}$.
We obtain averages $\langle s_{\rm e}\rangle$ and $\langle s_{\rm p}\rangle$ by averaging over all clusters with $t_{\rm w} \le \tau_i \le 1.4 t_{\rm w}$ and over the 50 independent simulation runs. 
The resulting cluster sizes $\langle s_{\rm e}\rangle$ and $\langle s_{\rm p}\rangle$ are shown in Fig.~\ref{fig:sesptwrangeoftw}. 
We find that $\langle s_{\rm e}\rangle$ and $\langle s_{\rm p}\rangle$ increase with increasing $t_{\rm w}$ following a relatively weak power law across around three decades in $t_{\rm w}$. For a similar observation see Fig.~12 in the study of Yunker {\textit{et al.}}~\cite{YunkerEtAlYodhRepProgPhys2014}, who find for a colloidal system an initial increase of average cluster size. 
More recently, Nath and Karmakar~\cite{nath2025growthdynamicstaticcorrelations} have studied characteristic length scales in the {\em thermal} aging dynamics of a three-dimensional glass former. They find for the dynamical length scales obtained from finite size scaling of the dynamical susceptibility and from spatial correlation functions a power law growth with $t_{\rm w}$ with exponents  $0.184$ to $0.194$ and $0.15$ to $0.24$, respectively. These exponent values are intriguingly similar to our cluster size growth results for an athermal system. While the quantities analyzed in Ref.~\cite{nath2025growthdynamicstaticcorrelations} are distinct from ours and cannot be compared directly, we note that 
in Ref.~\cite{nath2025growthdynamicstaticcorrelations} the dynamical susceptibility and the spatial correlation functions are a measure of fluctuations and correlations in the overlap function, which is a measure of particle displacements. This is similar to our criterion of $v_{{\rm diff},i}$, which compares the velocity of particle $i$ to its neighbors' velocities.

\begin{figure}[h]
\begin{center}
\includegraphics[width=\columnwidth]{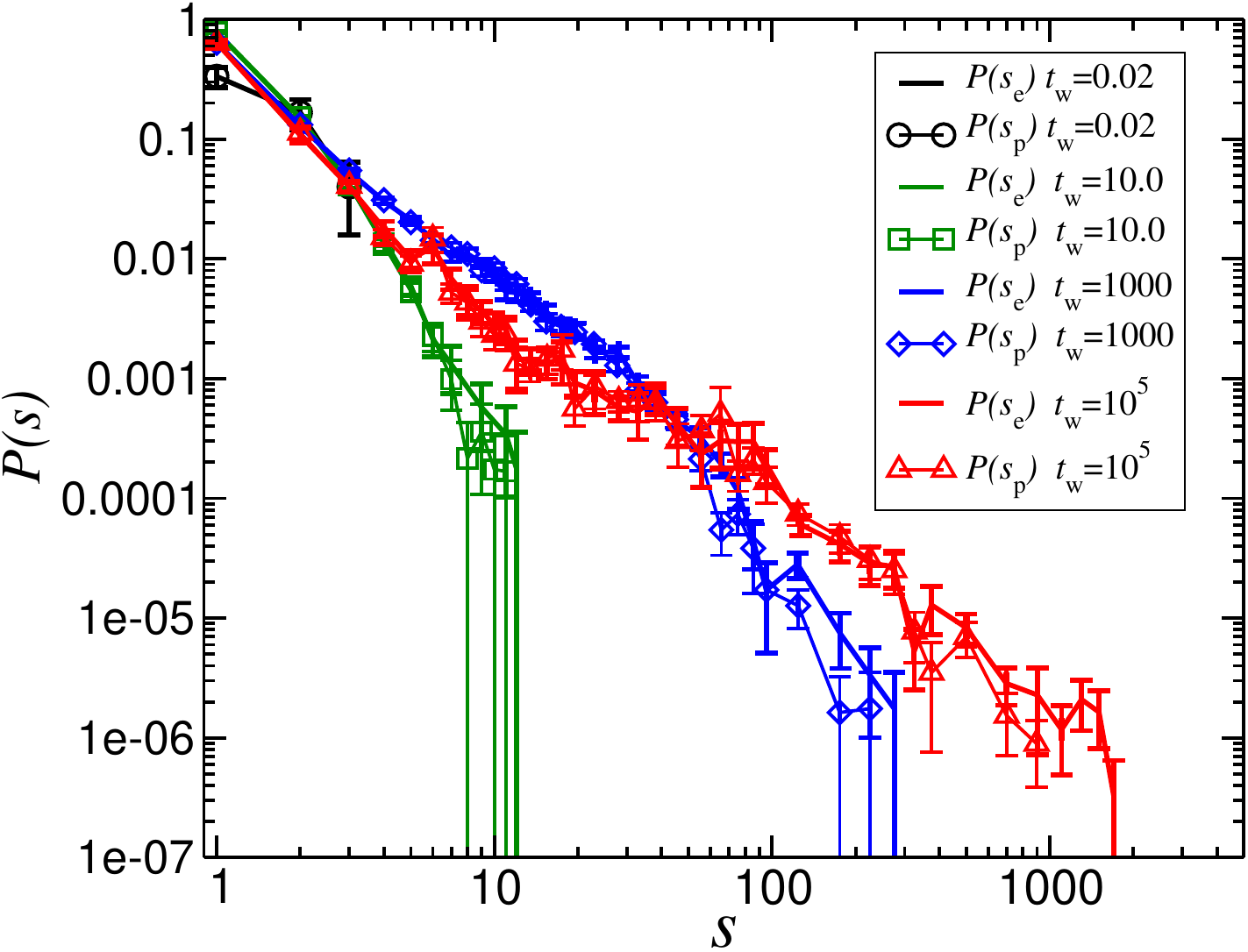}
\caption{Distributions of cluster sizes $s_{\rm e}$ (number of events in a cluster) and of $s_{\rm p}$ (number of distinct particles having relaxation events within a cluster). Notice that $P(s_{\rm e})$ and $P(s_{\rm p})$ are very similar, indicating that multiple relaxation events of the same particle are rare within clusters.}
\label{fig:Pofsesptwrange}
\end{center}
\end{figure}

For more detailed information we next consider the cluster size distributions. In Fig.~\ref{fig:Pofsesptwrange} we show $P(s_{\rm e})$ and $P(s_{\rm p})$ for several waiting times $t_{\rm w}$. Consistent with the very similar averages $\langle s_{\rm e}\rangle$ and $\langle s_{\rm p}\rangle$ in Fig.~\ref{fig:sesptwrangeoftw}, we find qualitatively and quantitatively similar distributions, indicating that in any given cluster only a few particles undergo multiple events. 
In Sec.~\ref{sec:clustershape} 
we will revisit this feature as one of the indicators for compact space-time clusters.

\begin{figure}[h]
\begin{center}
\includegraphics[width=\columnwidth]{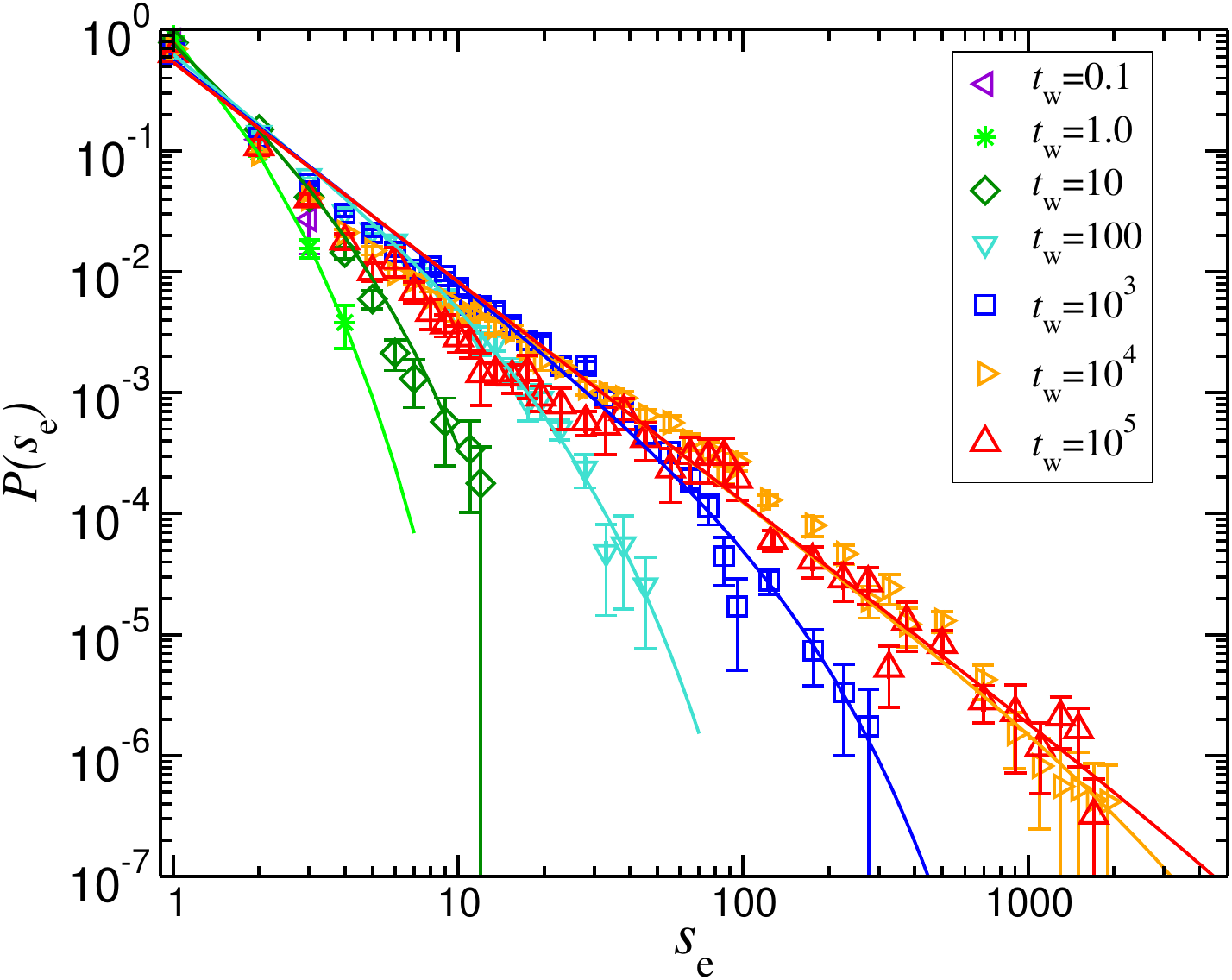}
\caption{Distribution of cluster sizes $P(s_{\rm e})$. Solid lines show fits of the form $P(s_{\rm e})=A s_{\rm e}^{-a} \exp{(-s_{\rm e}/s_{\rm c})}$ with the same $a=1.813$ for all $t_{\rm w}$.
         }
\label{fig:PofsetwrangePoissonPowerLaw_PowExp_updated}
\end{center}
\end{figure}

\begin{figure}[h]
\begin{center}
\includegraphics[width=\columnwidth]{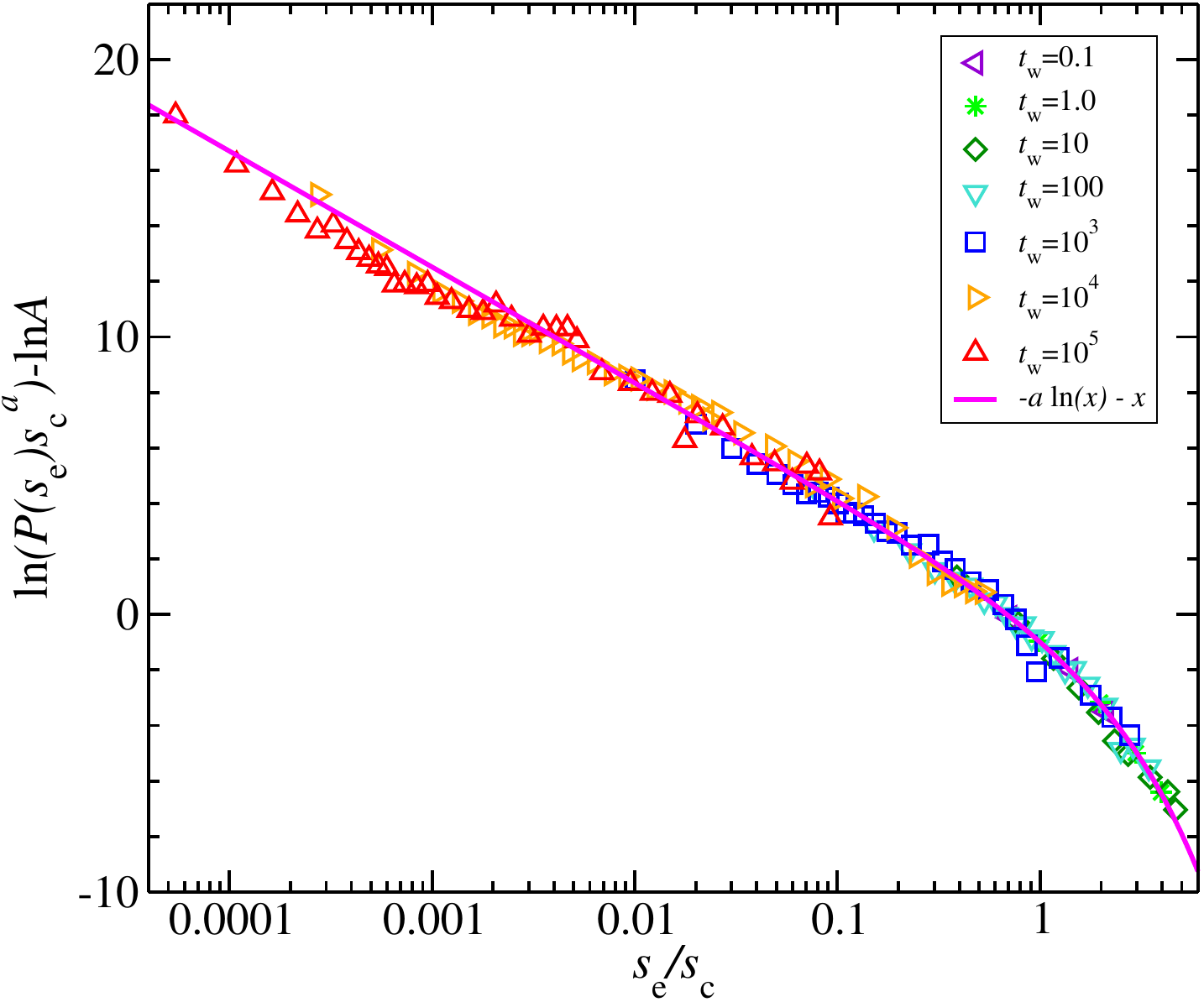}
\caption{Data collapse of cluster size distributions $P(s_{\rm e})$ for a range of waiting times $t_{\rm w}$, using Eq.~(\ref{eq:Pofspowexpfit}) with the optimal $a=1.813$.
Plotting $\ln (P(s_{\rm e}) s_{\rm c}^a/A)$ versus $s_{\rm e}/s_{\rm c}$ results in the collapse of the data for all $t_{\rm w}$ onto the common curve given by Eq.~(\ref{eq:Pofspowexpfit}),
{\it i.e.}\ $-a \ln \left(s_{\rm e}/s_{\rm c} \right )  - s_{\rm e}/s_{\rm c}$
(magenta line).
}
\label{fig:lnofPofsexsctoaminusAversusseDivsc}
\end{center}
\end{figure}

Because of the similarity of $P(s_{\rm e})$ and $P(s_{\rm p})$, we restrict further investigation to $P(s_{\rm e})$. 
We find that the cluster size distributions at different $t_{\rm w}$ are well fitted by the form
\begin{equation}
   P(s_{\rm e})=A s_{\rm e}^{-a} \exp{(-s_{\rm e}/s_{\rm c})}
   \label{eq:Pofspowexpfit}
\end{equation}
where $A$ is fixed by normalization. We obtain good fits (Fig.~\ref{fig:PofsetwrangePoissonPowerLaw_PowExp_updated}) with a constant ($t_{\rm w}$-independent) $a$, letting only the cutoff $s_{\rm c}$ (and with it $A$) depend on $t_{\rm w}$.
For the fitting we first determined, for each $t_{\rm w}$ and at fixed $a$, the best fit of 
$\ln(P(s_{\rm e}))=\ln A - a \ln s_{\rm e} - s_{\rm e}/s_{\rm c}$ 
using the single ($t_{\rm w}$-dependent) parameter $s_{\rm c}$. 
The optimal value of $a$ 
was then found by optimizing the data collapse of $\ln\big(P(s_{\rm e}) s_c^a/A\big)$ as a function of $s_{\rm e}/s_c$, using as objective function
\begin{equation}
\chi^2_a=\sum_{t_{\rm w}} \sum_{s_{\rm e}}\left[
      \ln ( P(s_{\rm e}) s_{\rm c}^a/A )
      + a \ln (s_{\rm e}/s_{\rm c}) + s_{\rm e}/s_{\rm c}
\right]^2
 \label{eq:Critadef}
\end{equation}
with the sum over $t_{\rm w}$ covering the range $0.05 \le t_{\rm w} \le 10^4$.
The resulting data collapse is shown in Fig.~\ref{fig:lnofPofsexsctoaminusAversusseDivsc}, with the optimal $a=1.813$.
Given the very good data collapse, we conclude that Eq.~(\ref{eq:Pofspowexpfit}) with a $t_{\rm w}$-independent $a$ provides a good description of the cluster size distributions $P(s_{\rm e})$.

\begin{figure}[h]
\begin{center}
\includegraphics[width=\columnwidth]{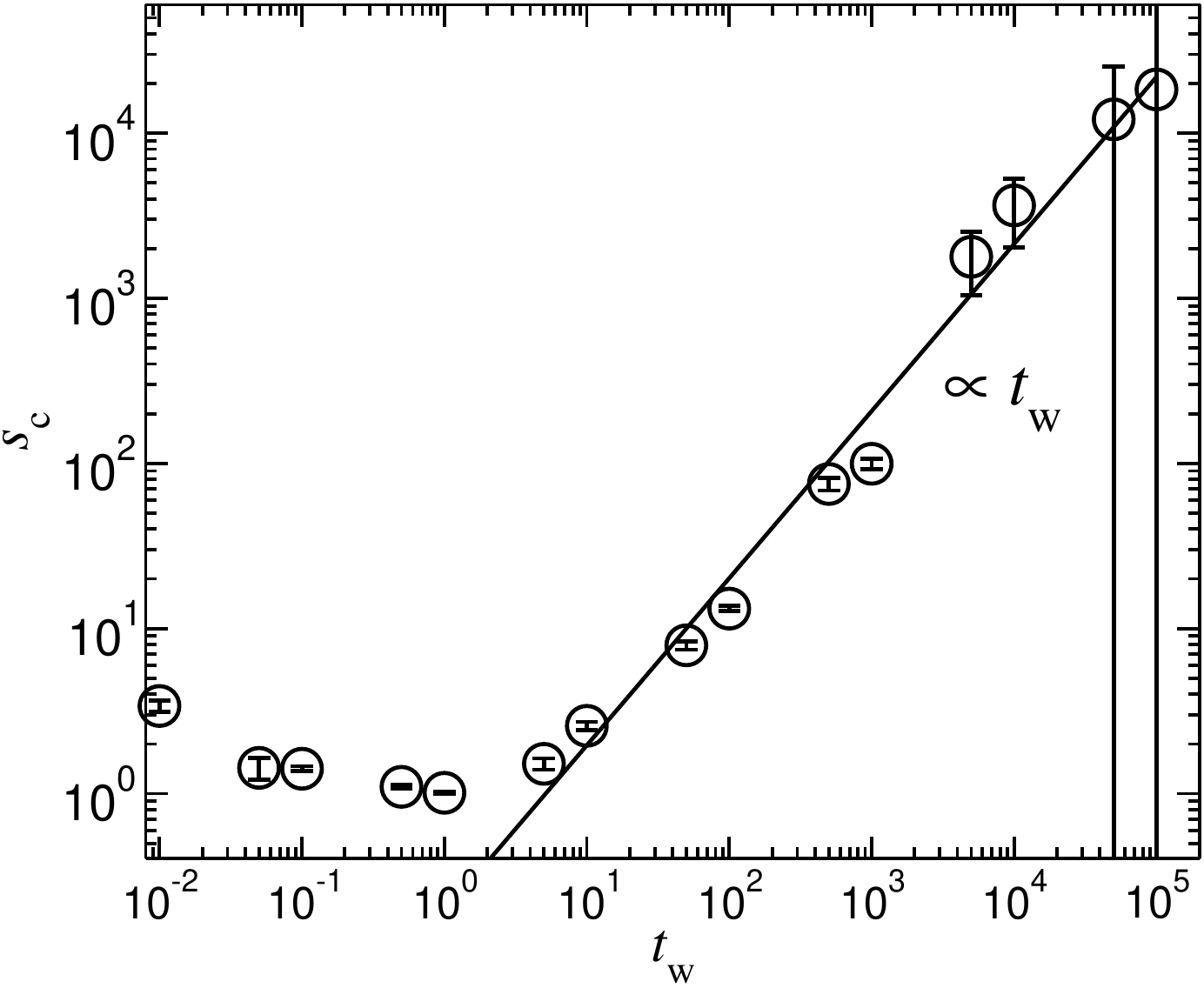}
\caption{Characteristic cluster size $s_{\rm c}(t_{\rm w})$ obtained from fitting $P(s_{\rm e})$ to Eq.~(\ref{eq:Pofspowexpfit}) with $a=1.813$. 
The $t_{\rm w}$-dependence is well described by a  power law with unit exponent 
for $t_{\rm w}$ in the range $[3,10^5]$. 
}
\label{fig:sctwrangeoftw}
\end{center}
\end{figure}

The size cutoff $s_{\rm c}$ in Eq.~(\ref{eq:Pofspowexpfit}) defines a characteristic cluster size. As shown in Fig.~\ref{fig:sctwrangeoftw}, once $s_{\rm c}$ becomes larger than order unity, it depends on $t_{\rm w}$ as a power law to a good approximation; fitting for $t_{\rm w} \ge 3$ gives for the exponent the value 
$1.01$, which within the accuracy of the data and fit is indistinguishable from 1. 

Note that the characteristic (cutoff) cluster size $s_{\rm c}$ appearing in our fits of $P(s_{\rm e})$ grows rather faster with $t_{\rm w}$ than the average cluster size $\langle s_{\rm e}\rangle$,
{\it cf.}\ 
Fig.~\ref{fig:sesptwrangeoftw}.
The difference can be understood qualitatively from the following analysis. With $P(s_{\rm e}) = A  s_{\rm e}^{-a} \exp(-s_{\rm e}/s_c)$ (see Fig.~\ref{fig:PofsetwrangePoissonPowerLaw_PowExp_updated}) and $1<a<2$, one finds $A\approx (a-1)$  
for large $s_{\rm c}$ and $\langle s_{\rm e} \rangle \approx (a-1) \Gamma(2-a) s_c^{2-a}$ where $\Gamma(x)$ is the Gamma function. Inserting $s_c \propto t_{\rm w}$, it follows that 
asymptotically $\langle s_{\rm e} \rangle \propto s_c^{2-a} \propto t_{\rm w}^{2-a}$. For $a=1.813$ this gives a growth exponent $\langle s_{\rm e} \rangle \propto t_{\rm w}^{0.19}$ well below unity for the average cluster size. The exponent we found in Fig.~\ref{fig:sesptwrangeoftw} is somewhat larger because of pre-asymptotic effects, as one can check by evaluating $\langle s_{\rm e}\rangle$ numerically from Eq.~(\ref{eq:Pofspowexpfit}), which gives an effective exponent around 0.25 in the time range considered. 

\subsection{Time Scales}
\label{sec:TimeScales}

\begin{figure}[h]
\begin{center}
\includegraphics[width=\columnwidth]{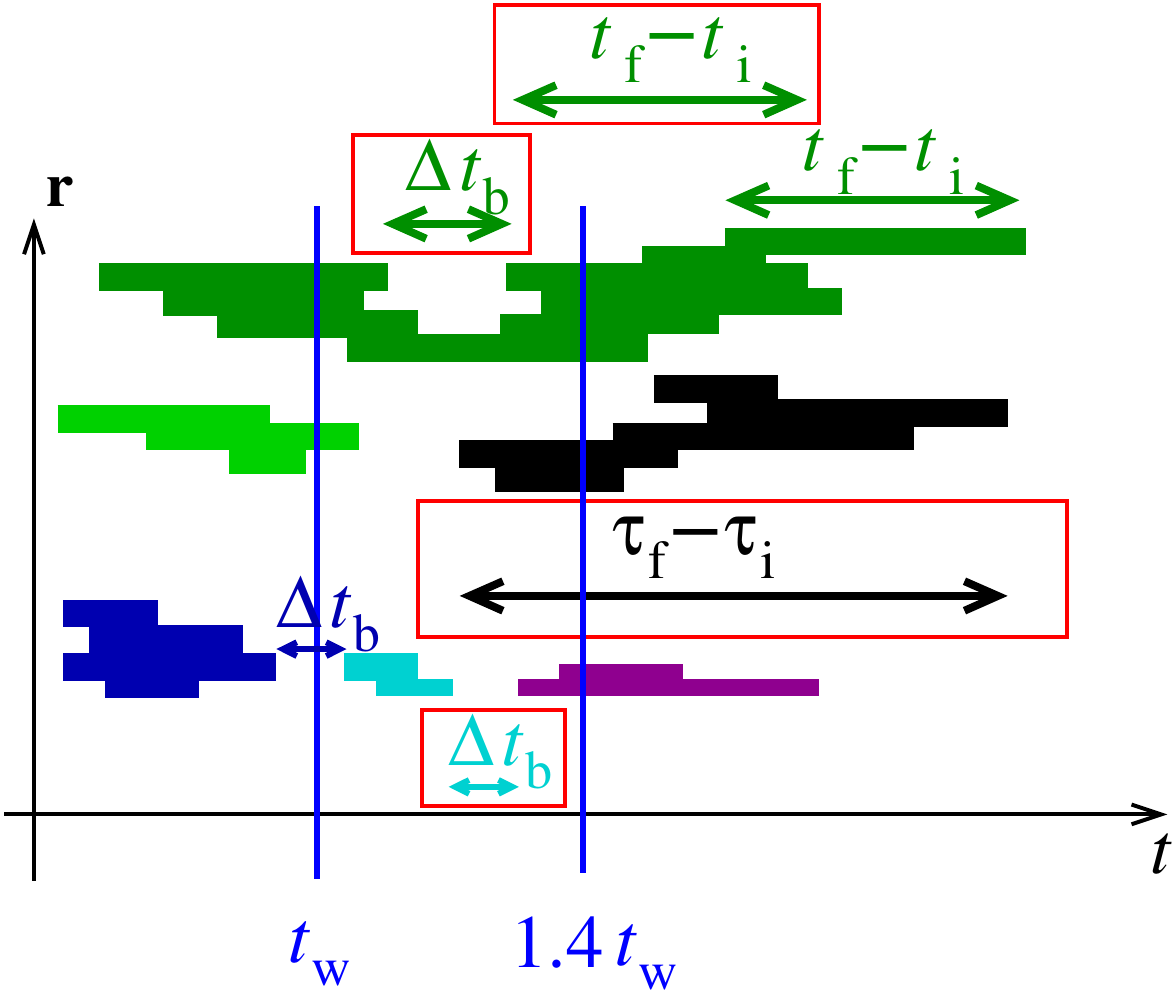}
\caption{Sketch to illustrate definitions of the duration of individual events ($t_f-t_i$), space-time clusters of events ($\tau_f-\tau_i$) and quiescent periods between events of individual particles, $\Delta t_{\rm b}$. 
}
\label{fig:Deltatsdef}
\end{center}
\end{figure}

Next we investigate the time scales characterizing the rearrangement events and space-time clusters. In Fig.~\ref{fig:Deltatsdef} we illustrate the definitions of three time scales. The event duration is $t_{\rm f}-t_{\rm i}$ and the cluster duration is $\tau_{\rm f} - \tau_{\rm i}$ (see also Fig.~\ref{fig:clustertauitaufdef}). The quiescent time $\Delta t_{\rm b}$ is the time between two consecutive events of the same particle. The $\Delta t_{\rm b}$ interval starts at the end ($t_{\rm f}$) of one event and ends at the beginning ($t_{\rm i}$) of the next event of the same particle. The two consecutive events defining $\Delta t_{\rm b}$ may belong to the same cluster (as in the dark green cluster at the top of Fig.~\ref{fig:Deltatsdef}) or to two different clusters (see dark blue, cyan and violet clusters at the bottom of Fig.~\ref{fig:Deltatsdef}). To study how these time scales depend on $t_{\rm w}$ we proceed as before, using the start of each of the relevant time intervals to determine to which time window $[t_{\rm w},1.4 \,t_{\rm w}]$ it belongs. In Fig.~\ref{fig:Deltatsdef} we show by red frames examples for $t_{\rm f}-t_{\rm i}$, $\Delta t_{\rm b}$ and $\tau_{\rm f}-\tau_{\rm i}$ that would be analyzed for the indicated time range $[t_{\rm w},1.4 \, t_{\rm w}]$. Explicitly, we use for measurements of $t_{\rm f}-t_{\rm i}$ events with $t_{\rm w} \le t_{\rm i} \le 1.4 \, t_{\rm w}$; for measurements of $\tau_{\rm f}-\tau_{\rm i}$ clusters with $t_{\rm w} \le \tau_{\rm i} \le 1.4 \, t_{\rm w}$; and for measurements of $\Delta t_{\rm b}$ we use inactive intervals starting with the end $t_{\rm f}$ of a relaxation event obeying $t_{\rm w} \le t_{\rm f} \le 1.4 \, t_{\rm w}$.

\begin{figure}[h]
\begin{center}
\includegraphics[width=\columnwidth]{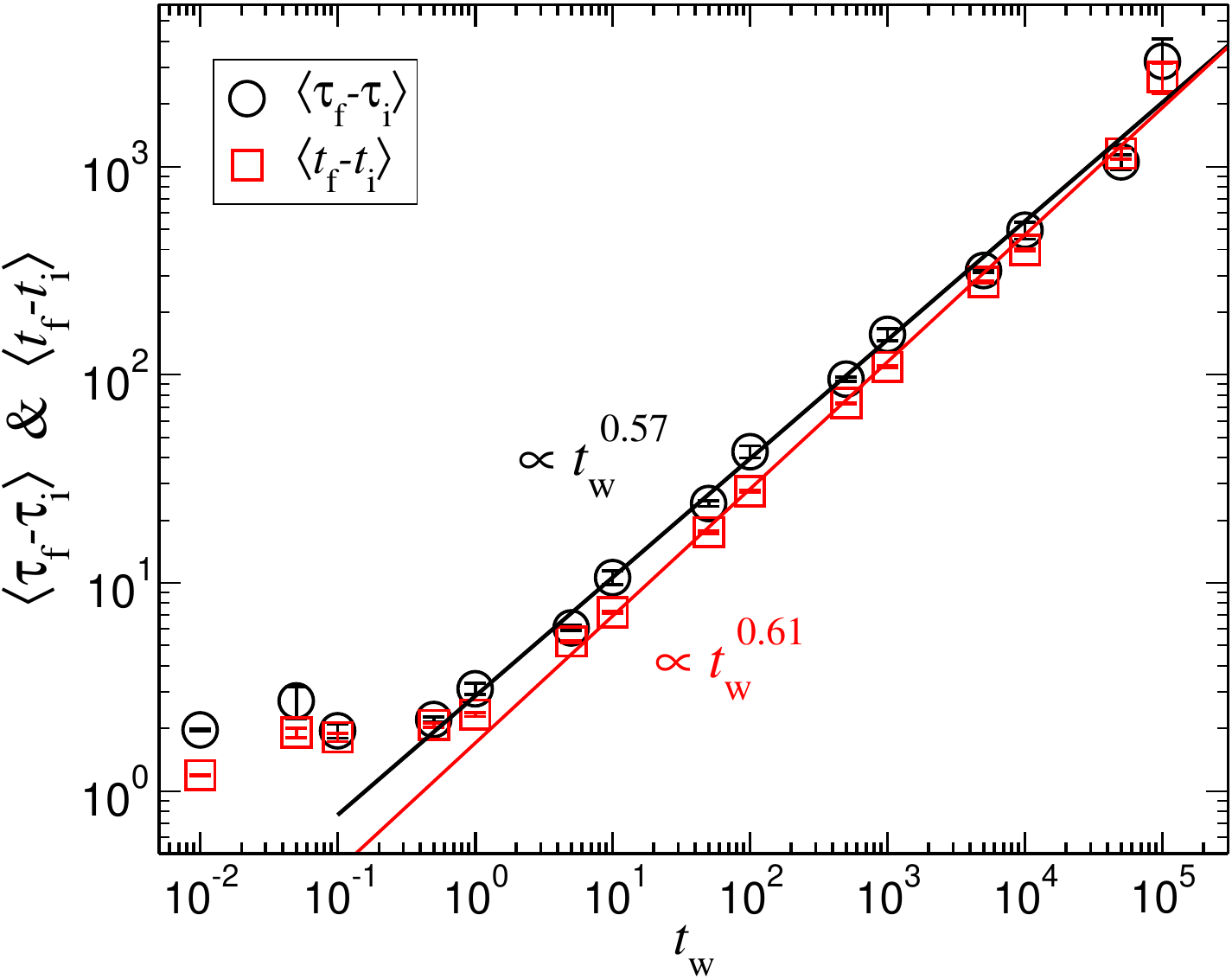}
\caption{Waiting time dependence of average cluster duration $\langle \tau_{\rm f}-\tau_{\rm i}\rangle$ and average event duration $\langle t_{\rm f}-t_{\rm i}\rangle$. Averages are taken over clusters or events starting in $[t_{\rm w},1.4 \,t_{\rm w}]$, and over 50 independent simulation runs. Error bars are determined from the 50 independent simulation runs. Both cluster and event duration increase with $t_{\rm w}$ following a power law, with best fit exponents of $0.57$ and $0.61$, respectively.}
\label{fig:DeltatsoftwOnlytfmtitaufmtaui}
\end{center}
\end{figure}

We start with a discussion of event and cluster durations before moving on to the statistics of $\Delta t_{\rm b}$. 
In Fig.~\ref{fig:DeltatsoftwOnlytfmtitaufmtaui} we show the average event duration $\langle t_{\rm f}-t_{\rm i}\rangle$ and cluster duration $\langle \tau_{\rm f}-\tau_{\rm i}\rangle$ against $t_{\rm w}$. For each $t_{\rm w}$, averages are taken over events or clusters starting in $[t_{\rm w},1.4 \,t_{\rm w}]$ as explained above, and over 50 independent simulation runs. We find that both event and cluster durations increase with $t_{\rm w}$, following power laws with exponents around $0.6$. Not only the exponents but also the prefactors are similar between event and cluster durations. This is a feature to which we will return in Sec.~\ref{sec:clustershape}.

\begin{figure}[h]
\begin{center}
\includegraphics[width=\columnwidth]{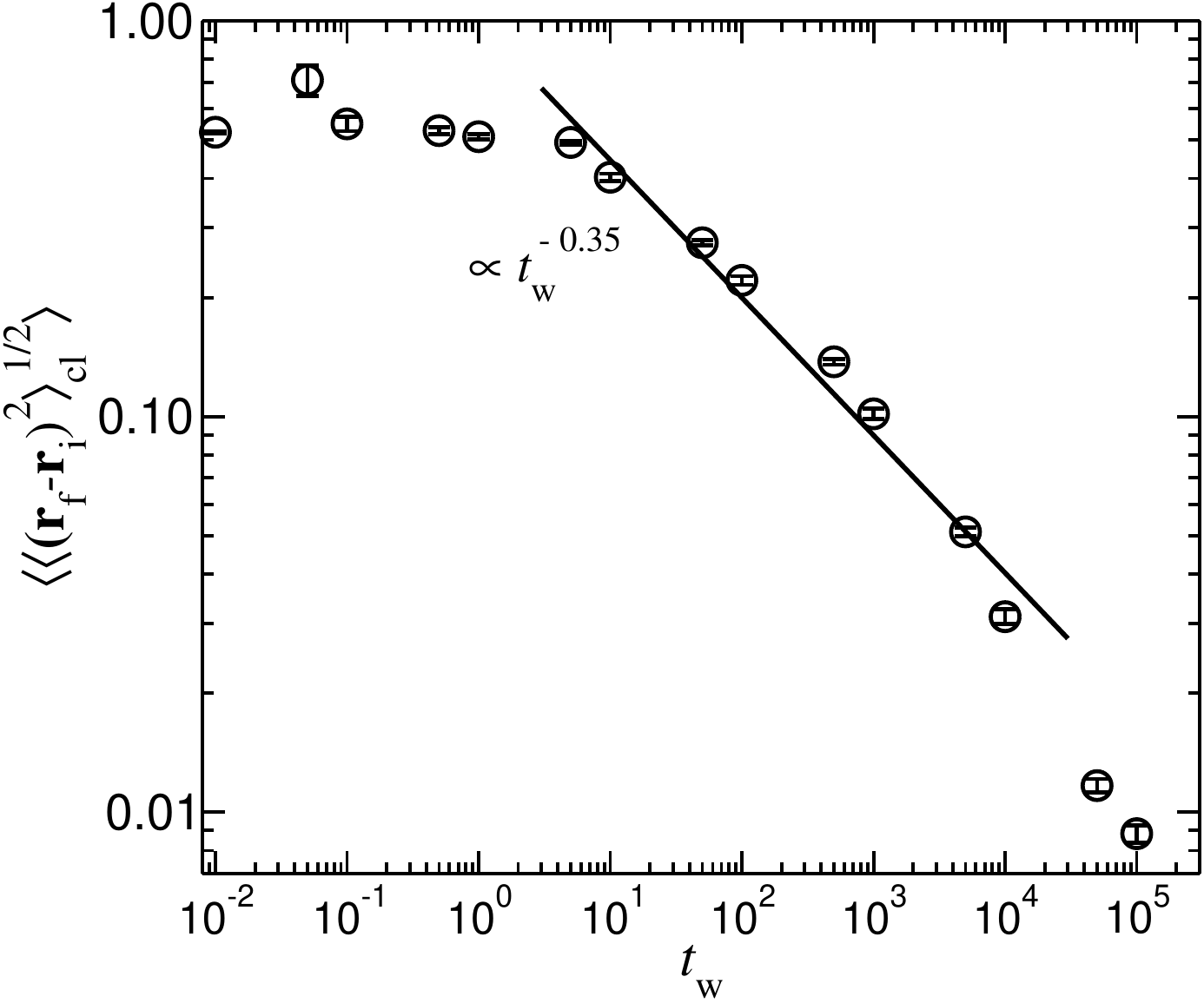}
\caption{ Average displacement of particles in cluster $\langle \sqrt{\langle ({\mathbf r}_{\rm f}-{\mathbf r}_{\rm i})^2\rangle_{\rm cl}}\rangle$. 
 Included is a power law fit with exponent $-0.35$ for the fit range $4 \le t_{\rm w} \le 10^4$. 
}
\label{fig:deltarcl}
\end{center}
\end{figure}

Note that the duration or ``lifetime'' of space-time event clusters grows less strongly (with an exponent $\approx 0.6$) than the decay of the root mean squared particle speed $\sqrt{\langle v^2\rangle}$, for which a decay exponent of $0.92$ was measured by Chacko \textit{et al.}~\cite{ChackoPRL2019}\footnote{The root mean squared particle speed decay exponent has since been found to be $0.92$ for a variety of potentials in two dimensions and when quenched from sufficiently high temperature~\cite{Nishikawa2022}.}.
This means that either typical particle displacements within a cluster of events must decrease with $t_{\rm w}$ (with an exponent around $-0.9+0.6=-0.3$), {\em or} that displacements stay roughly constant but typical speeds of particles in clusters / events become larger (by the same factor $t_{\rm w}^{0.3}$) than $\sqrt{\langle v^2\rangle}$. 
To  determine which scenario applies to our simulations, we show in Fig.~\ref{fig:deltarcl} the average displacement of particles in space-time clusters $\langle \sqrt{\langle ({\mathbf r}_{\rm f}-{\mathbf r}_{\rm i})^2\rangle_{\rm cl}}\rangle$ 
where $\langle \ldots \rangle_{\rm cl}$ is an average over events in a cluster.
We find a clear decrease of typical displacements with $t_{\rm w}$, according to a power law with exponent around  $-0.35$ and thus consistent with the first scenario above. To further support this conclusion we have also measured the root mean square velocity of particles during rearrangement events within each single space-time cluster, $
\left\langle({\mathbf r}_{\rm f}-{\mathbf r}_{\rm i})^2/(t_{\rm f}-t_{\rm i})^2\right\rangle_{\rm cl}^{1/2}$,
and find (data not shown) that on average this decays as $\approx t_{\rm w}^{-0.91}$, {\it i.e.}\ with an exponent matching the one in Ref.~\cite{ChackoPRL2019} for the root mean square velocity.

\begin{figure}[h]
\begin{center}
\includegraphics[width=\columnwidth]{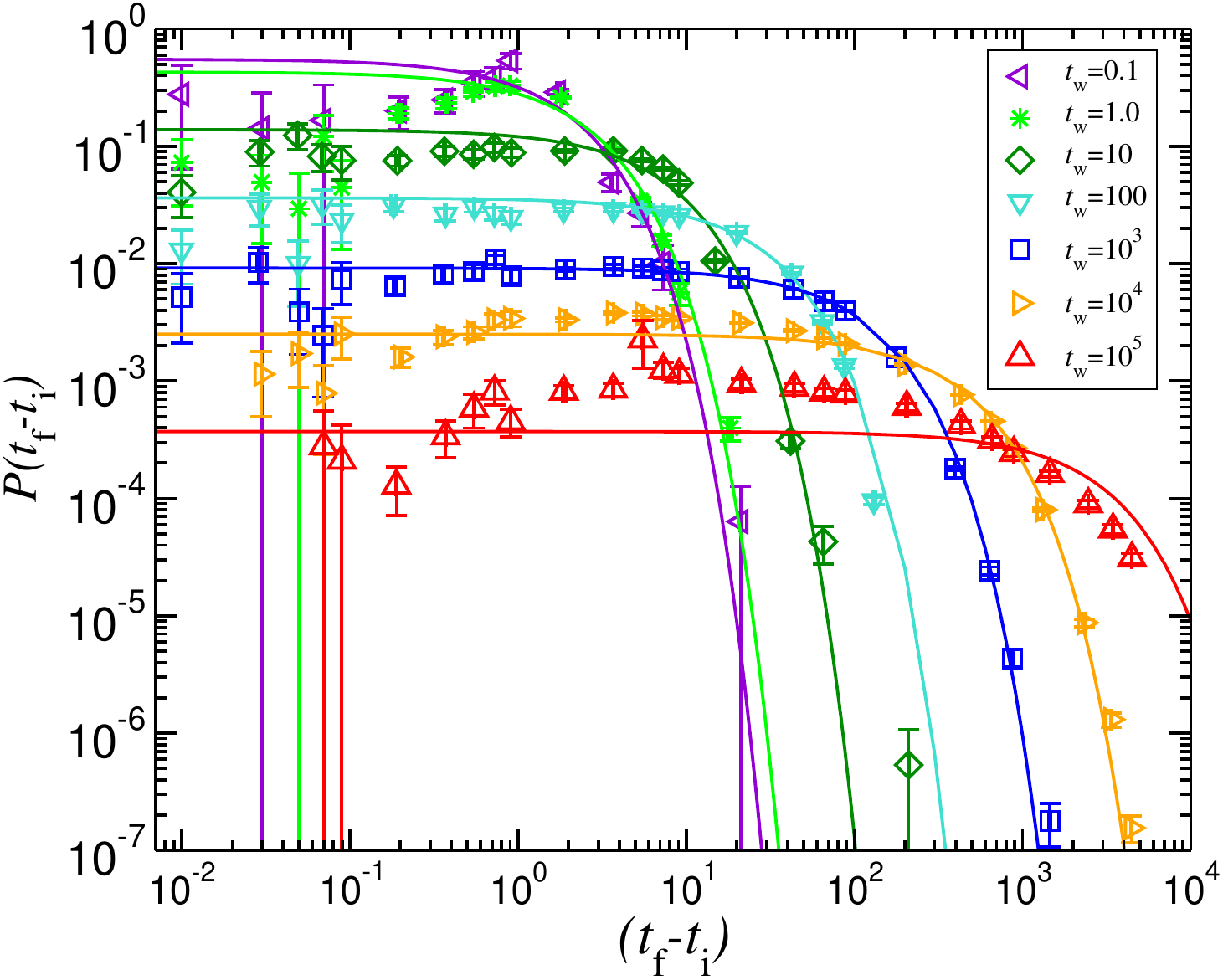}
\caption{Distribution of the time duration of events, $P(t_{\rm f}-t_{\rm i})$ as defined in Fig.~\ref{fig:Deltatsdef} and in the main text. We also include (solid lines) fits of the form of Eq.~(\ref{eq:expfit}), {\it i.e.}\ exponential distributions corresponding to a Poisson process.
         }
\label{fig:PoftfminustitwrangePoisson}
\end{center}
\end{figure}

\medskip
 To further characterize the event duration and the duration of space-time events, we now analyze how the distributions of these two time scales, $(t_{\rm f}-t_{\rm i})$ and $(\tau_{\rm f}-\tau_{\rm i})$, change as a function of waiting time. We find that the distribution of the duration of events, $P(t_{\rm f}-t_{\rm i})$, and the distribution of the duration of space-time clusters, $P(\tau_{\rm f}-\tau_{\rm i})$, are both exponential,
\begin{equation}
    P(t_{\rm f}-t_{\rm i})= r \, \exp(-r (t_{\rm f}-t_{\rm i}))
    \label{eq:expfit}
\end{equation}
with a similar expression for $P(\tau_{\rm f}-\tau_{\rm i})$. This corresponds to a Poisson process governing these durations, with a $t_{\rm w}$-dependent rate $r=\langle t_{\rm f}-t_{\rm i}\rangle^{-1}$.
As shown in Fig.~\ref{fig:PoftfminustitwrangePoisson}, with the only exception of $t_{\rm w}=10^5$ the exponential fit curves to $P(t_{\rm f}-t_{\rm i})$ are in good agreement with our data. We find a similar agreement for $P(\tau_{\rm f}-\tau_{\rm i})$.

\begin{figure}[t]
\begin{center}
\includegraphics[width=\columnwidth]{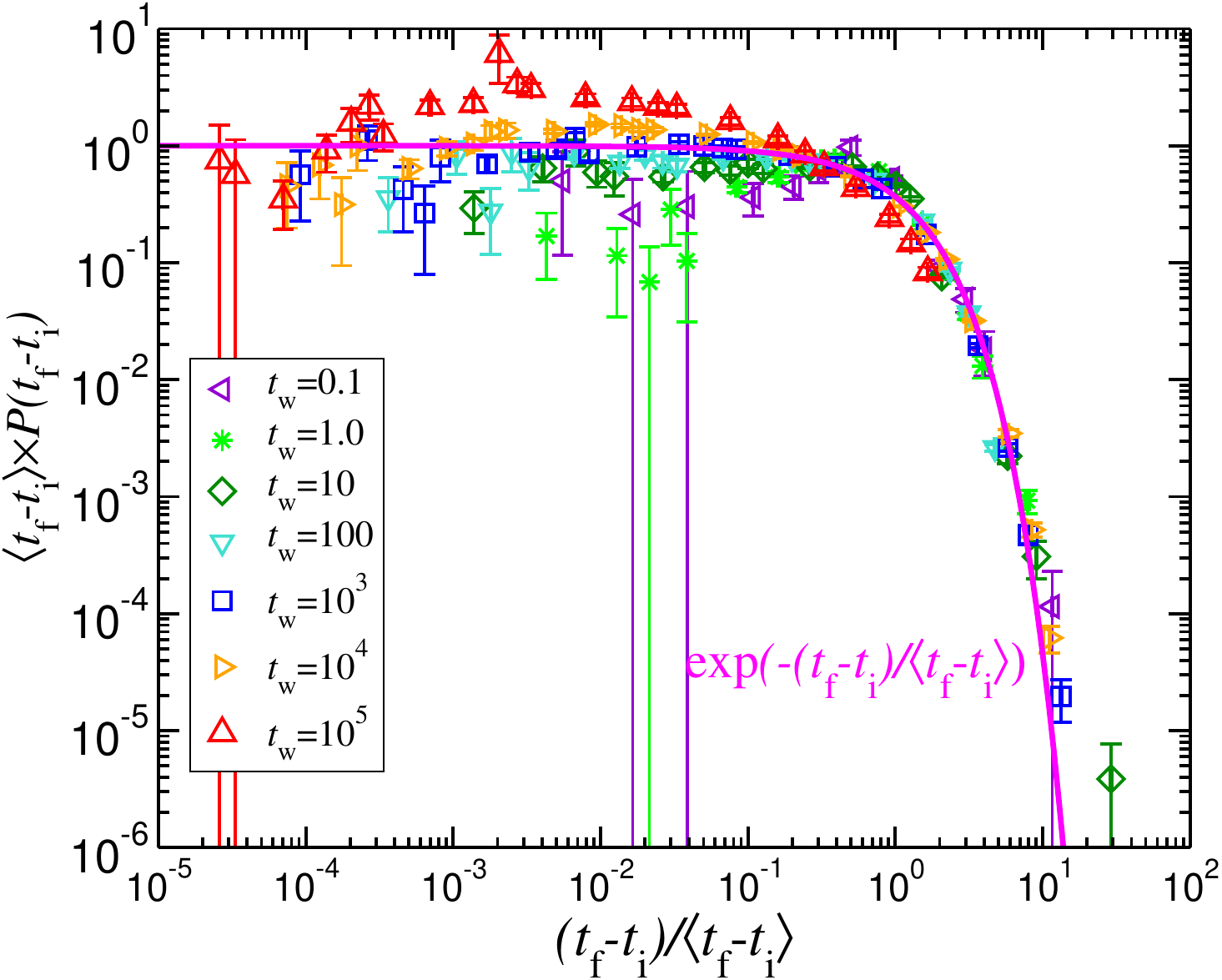}
\caption{Rescaled distribution of the time duration of events, $P(t_{\rm f}-t_{\rm i})$. We plot $\langle t_{\rm f}-t_{\rm i}\rangle \times P(t_{\rm f}-t_{\rm i})$ as function of $(t_{\rm f}-t_{\rm i})/\langle t_{\rm f}-t_{\rm i}\rangle$. We also include the 
exponential 
$\exp[-(t_{\rm f}-t_{\rm i})/\langle t_{\rm f}-t_{\rm i}\rangle]$.
         }
\label{fig:PoftfminustitwrangeRescaled}
\end{center}
\end{figure}

\begin{figure}[h]
\begin{center}
\includegraphics[width=\columnwidth]{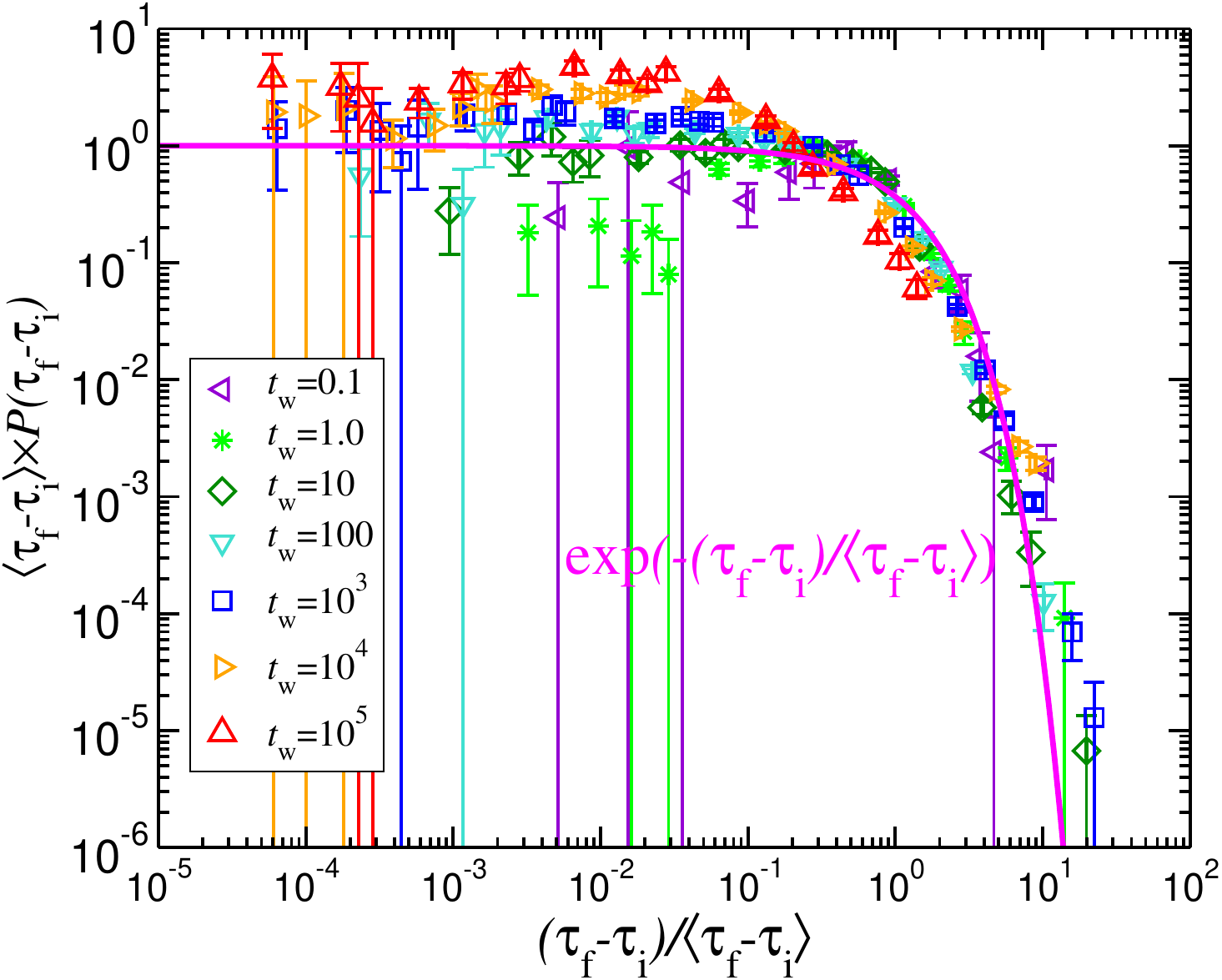}
\caption{Rescaled distribution of the space-time cluster duration, $P(\tau_{\rm f}-\tau_{\rm i})$. We plot $\langle \tau_{\rm f}-\tau_{\rm i}\rangle \times  P(\tau_{\rm f}-\tau_{\rm i})$ as function of $(\tau_{\rm f}-\tau_{\rm i})/\langle \tau_{\rm f}-\tau_{\rm i}\rangle$. We also include the 
exponential 
$\exp[-(\tau_{\rm f}-\tau_{\rm i})/\langle \tau_{\rm f}-\tau_{\rm i}\rangle]$.
         }
\label{fig:PoftaufminustauitwrangeRescaled}
\end{center}
\end{figure}

 Since the exponential fit of Eq.~(\ref{eq:expfit}) is in good agreement with our data, we expect a data collapse when plotting $P(t_{\rm f}-t_{\rm i}) \langle t_{\rm f}-t_{\rm i}\rangle$ as function of $(t_{\rm f}-t_{\rm i})/\langle t_{\rm f}-t_{\rm i}\rangle$ and similarly $P(\tau_{\rm f}-\tau_{\rm i}) \langle \tau_{\rm f}-\tau_{\rm i}\rangle$ as a function of $(\tau_{\rm f}-\tau_{\rm i})/\langle \tau_{\rm f}-\tau_{\rm i}\rangle$. This is demonstrated in Fig.~\ref{fig:PoftfminustitwrangeRescaled} and Fig.~\ref{fig:PoftaufminustauitwrangeRescaled}.
 

\begin{figure}[h]
\begin{center}
\includegraphics[width=\columnwidth]{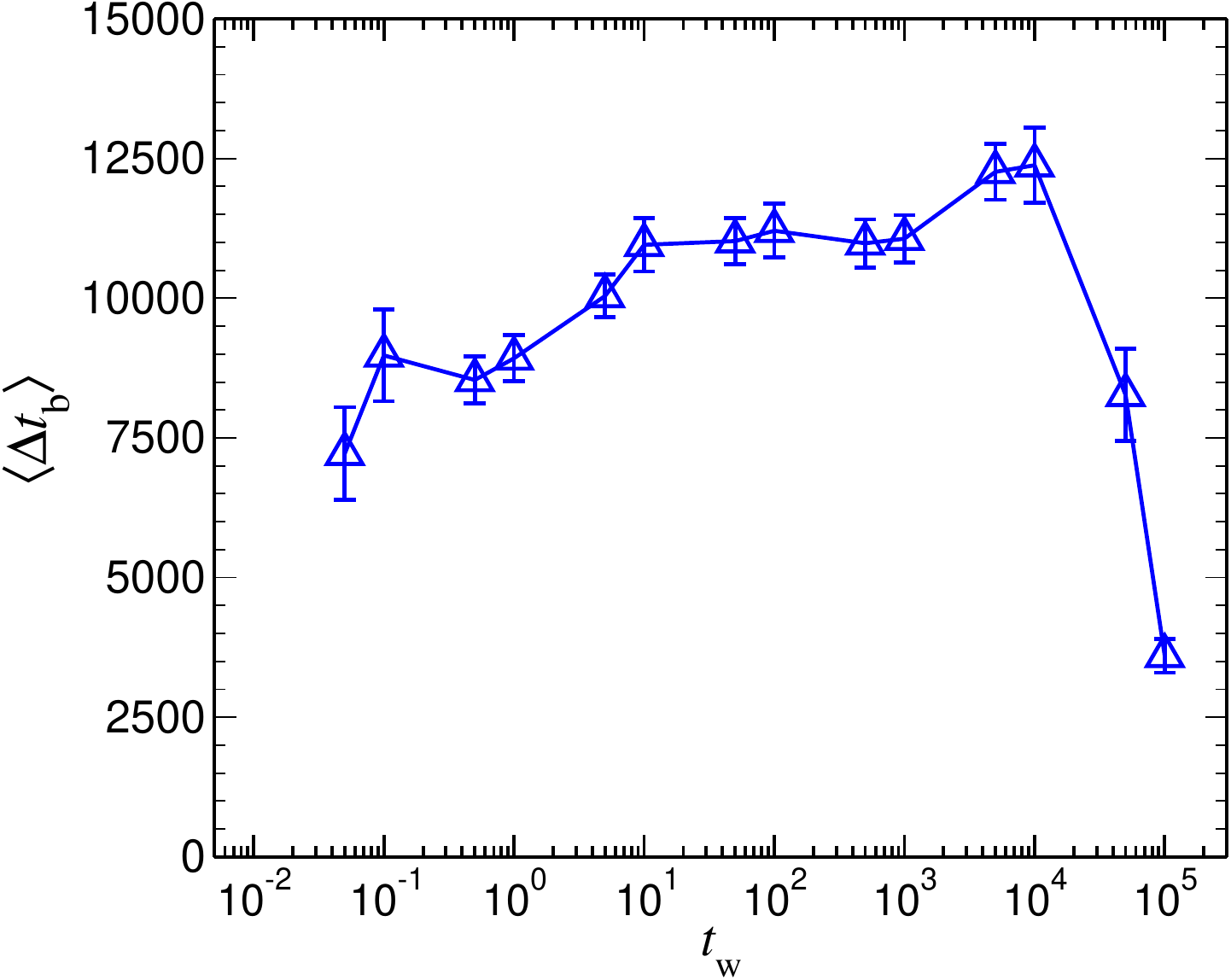}
\caption{Quiescent time between successive events of the same particle, $\Delta t_{\rm b}$, as defined in the text and in Fig.~\ref{fig:Deltatsdef}. With increasing $t_{\rm w}$ the average quiescent time $\langle \Delta t_{\rm b} \rangle$ increases only slightly (compared to $\langle t_{\rm f}-t_{\rm i}\rangle$ and $\langle \tau_{\rm f}-\tau_{\rm i}\rangle$), i.e. is almost $t_{\rm w}$ independent. The decrease of $\langle \Delta t_{\rm b}\rangle$ for $t_{\rm w} > 10^4$ is due to the finite duration of the simulations.
         }
\label{fig:DeltatsoftwOnlydeltatb}
\end{center}
\end{figure}

Next we investigate the quiescent time between successive events $\langle \Delta t_b \rangle$ as defined above and illustrated in Fig.~\ref{fig:Deltatsdef}.
Contrary to $\langle t_{\rm f}-t_{\rm i}\rangle$ and $\langle \tau_{\rm f}-\tau_{\rm i}\rangle$, which increase significantly with increasing $t_{\rm w}$, the mean quiescent time $\langle \Delta t_{\rm b}\rangle$ depends only weakly on the waiting time $t_{\rm w}$ as shown in Fig.~\ref{fig:DeltatsoftwOnlydeltatb}. 
The decreasing trend with $t_{\rm w}$ for larger waiting times is an artefact arising from the finite simulation time. Thus $\langle \Delta t_{\rm b}\rangle$  seems to be roughly constant, {\it{i.e.}} independent of waiting time $t_{\rm w}$.  
A similar independence of $\langle \Delta t_{\rm b}\rangle$ has been found for jump analysis in SiO$_2$ \cite{KVLPRL2013}. 

\begin{figure}[h]
\begin{center}
\includegraphics[width=\columnwidth]{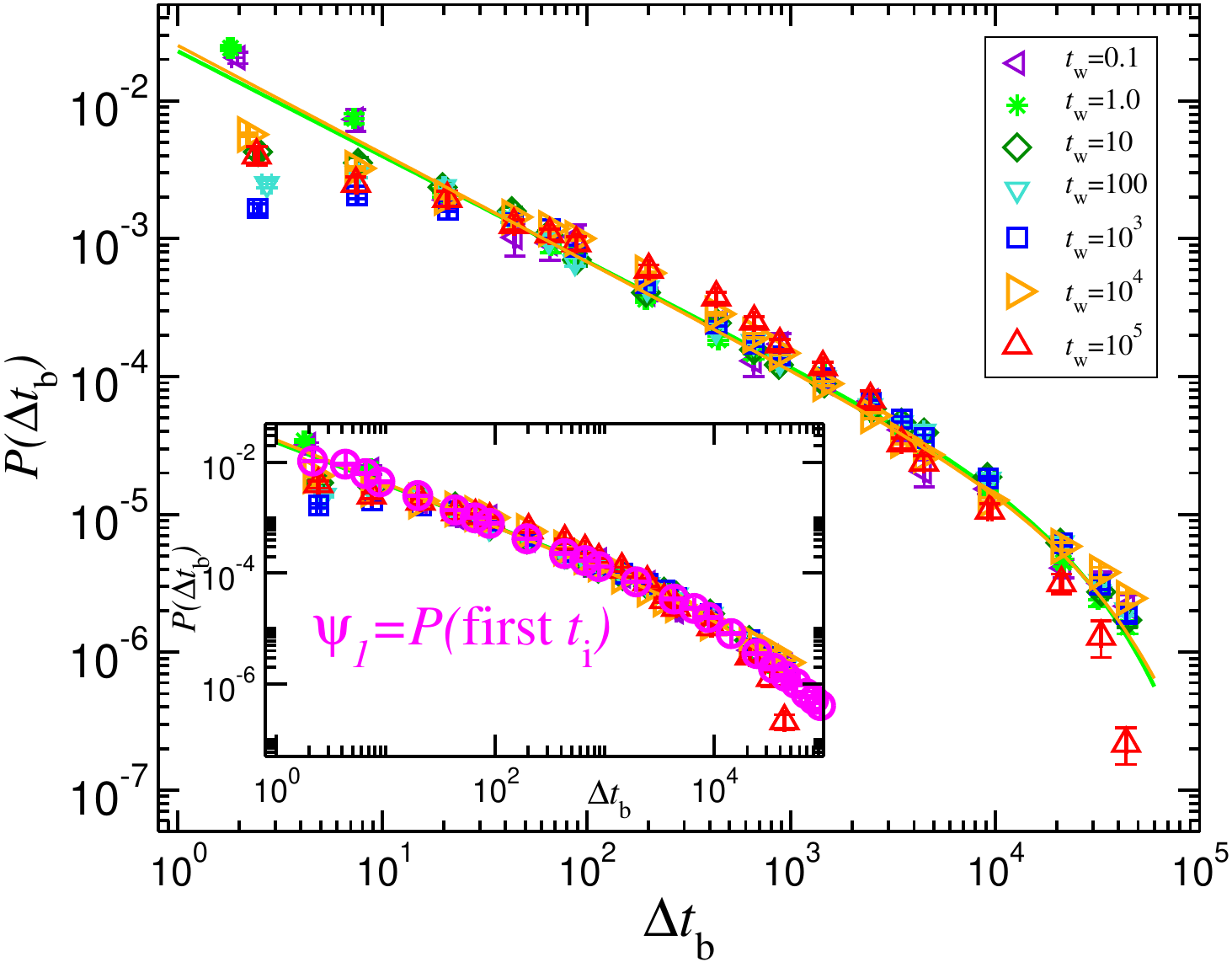}
\caption{Main figure: distribution of quiescent times between jumps, $P(\Delta t_{\rm b})$, where $\Delta t_{\rm b}$ is defined as sketched in Fig.~\ref{fig:Deltatsdef} and described in the main text. We also include (solid lines) fits of the form of Eq.~(\ref{eq:psioft}). For $t_{\rm w}=1.0$ the fit parameters are $\alpha=0.240\pm 0.024$ and 
$\lambda=(3.75 \pm 0.50) \times 10^{-5}$, and for $t_{\rm w}=10^4$ we obtain $\alpha=0.217\pm 0.036$ and 
$\lambda=(3.3 \pm 1.1) \times 10^{-5}$. The inset shows the same data but also includes (magenta symbols) the distribution $\psi_1$ of the first jump time $t_{\rm i}$ across all particles that jump at least once during the whole simulation run. $P(\Delta t_{\rm b})$ is not only $t_{\rm w}$-independent but also approximately equal to $\psi_1$.
}
\label{fig:PoftifirstAndPoftbsortprevtftwrange}
\end{center}
\end{figure}

The $t_{\rm w}$-independence of $\langle \Delta t_{\rm b}\rangle$ is consistent with a renewal process. To further investigate whether the events can indeed be described with a renewal process, we follow Ref.~\cite{helfferichepl2015}, where the jump dynamics of both a polymer system and of SiO$_2$ were analyzed in terms of a  continuous time random walk (CTRW) model. In particular, the authors of Ref.~\cite{helfferichepl2015}
tested whether $P(\Delta t_{\rm b})$ (in their case the distribution of times between successive jumps) is independent of the age $t_{\rm w}$, and whether it is of the form
\begin{equation}
    P(\Delta t_{\rm b}) = A \, \Delta t_{\rm b}^{\alpha - 1} \, \exp{(-\lambda \Delta t_{\rm b})}
    \label{eq:psioft}
\end{equation}
with $A=\frac{\lambda^{\alpha}}{\Gamma(\alpha)}$.
As shown in Fig.~\ref{fig:PoftifirstAndPoftbsortprevtftwrange} we do indeed find that for $\Delta t_{\rm b} \gtrsim 10$ the distributions $P(\Delta t_{\rm b})$ are approximately independent of the age $t_{\rm w}$ (similar to the results for glass formers 
\cite{WarrenRottlerEPL2009,WarrenRottlerPRL2010,helfferichepl2015,KVLPRL2013} and
questioned 
in \cite{SiboniRaabeVarnikEPL2015}) and that Eq.~(\ref{eq:psioft}) is in agreement with our data. Our fit parameter values (see figure caption of Fig.~\ref{fig:PoftifirstAndPoftbsortprevtftwrange}) are of the same order as for the polymer glass former in Helfferich {\it et al.} \cite{helfferichepl2015}. 
 We furthermore determine the persistence time distribution $\psi_1(t)$, which is the distribution of the time of the first ``jump'', {\em i.e.} the start time $t_{\rm i}$ of the first event, across all particles that jump at least once during the simulation run. As argued in \cite{helfferichepl2015} one expects the two distributions $\psi_1(t)$ and $P(\Delta t_{\rm b})$ to be identical, since at time zero we start from random particle positions, {\rm i.e.} at infinite temperature. The inset of Fig.~\ref{fig:PoftifirstAndPoftbsortprevtftwrange} shows that our data are consistent with this expectation.

\subsection{Shape of Space-Time Clusters}
\label{sec:clustershape}
So far we have presented results on the number of new events and clusters per unit time, the space-time cluster size quantified by the number of events or participating particles, and the time scales of event duration, space-time cluster duration, and quiescent time. In this section we investigate the shape of the space-time clusters. We will show that the space-time clusters can be understood as approximately compact plastic cores of the irreversible events happening during the gradient descent dynamics that produces the athermal aging. 

\begin{figure}[h]
\begin{center}
\includegraphics[width=\columnwidth]{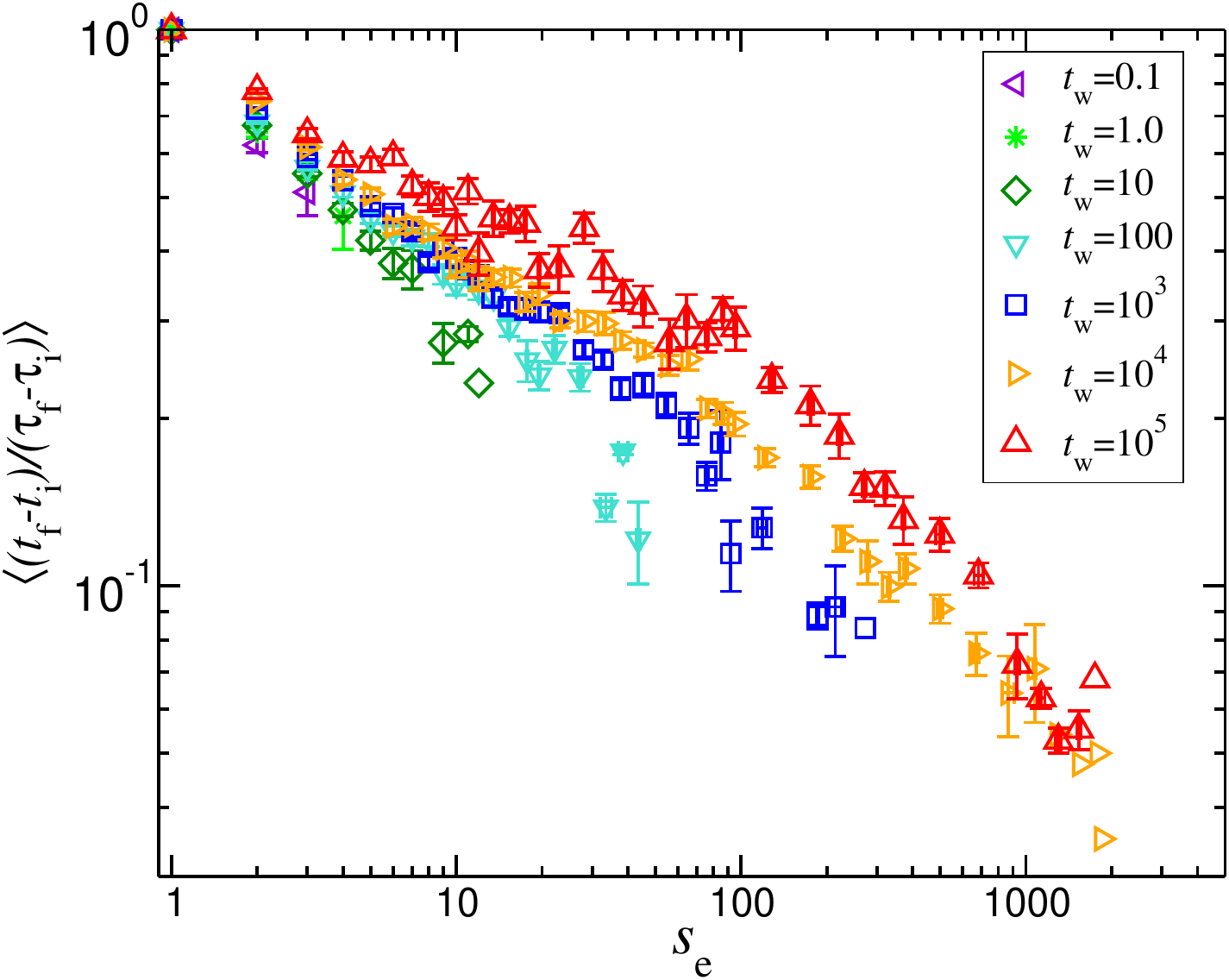}
\caption{ 
    $ \langle (t_{\rm f}-t_{\rm i})/(\tau_{\rm f}-\tau_{\rm i})\rangle$ as function of cluster size $s_{\rm e}$ where the average $\langle \ldots \rangle$ is taken over all events within a cluster and then over all clusters of the given size and starting within the time interval $[t_{\rm w},1.4 t_{\rm w}]$. 
       }
\label{fig:tratioofse}
\end{center}
\end{figure}

Some of the results shown above do already indicate that the space-time clusters are compact. Specifically, in Fig.~\ref{fig:Pofsesptwrange} we showed that the distribution of the number of events in a cluster $P(s_{\rm e})$ is approximately the same as the number of distinct particles undergoing events $P(s_{\rm p})$. From this we conclude that the typical space-time clusters are shaped like those in the middle and bottom of  Fig.~\ref{fig:Deltatsdef}, rather than the cluster at the top of that figure.
We also found that the average event duration $\langle t_{\rm f}-t_{\rm i} \rangle$ and the average cluster duration $\langle \tau_{\rm f} - \tau_{\rm i} \rangle$ are of the same order, see Fig.~\ref{fig:DeltatsoftwOnlytfmtitaufmtaui}. This indicates that the clusters are not typically elongated in time like the black cluster sketched in Fig.~\ref{fig:Deltatsdef} (second row, right), but instead have a shape similar to the blue cluster in the same figure (bottom row, left). To quantify this, we show in Fig.~\ref{fig:tratioofse} the ratio $\langle (t_{\rm f}-t_{\rm i})/(\tau_{\rm f}-\tau_{\rm i}) \rangle$ averaged over all clusters with $t_{\rm w} \leq \tau_i \leq 1.4 t_{\rm w}$. We find that this ratio is indeed of the order of unity for smaller clusters, while even for large clusters it decreases only to values around 0.1. This confirms that the space-time clusters are largely compact in time, {\em i.e.}\ have a duration that is only a small multiple of the duration of individual relaxation events.

\begin{figure}[h]
\begin{center}
\includegraphics[width=\columnwidth]{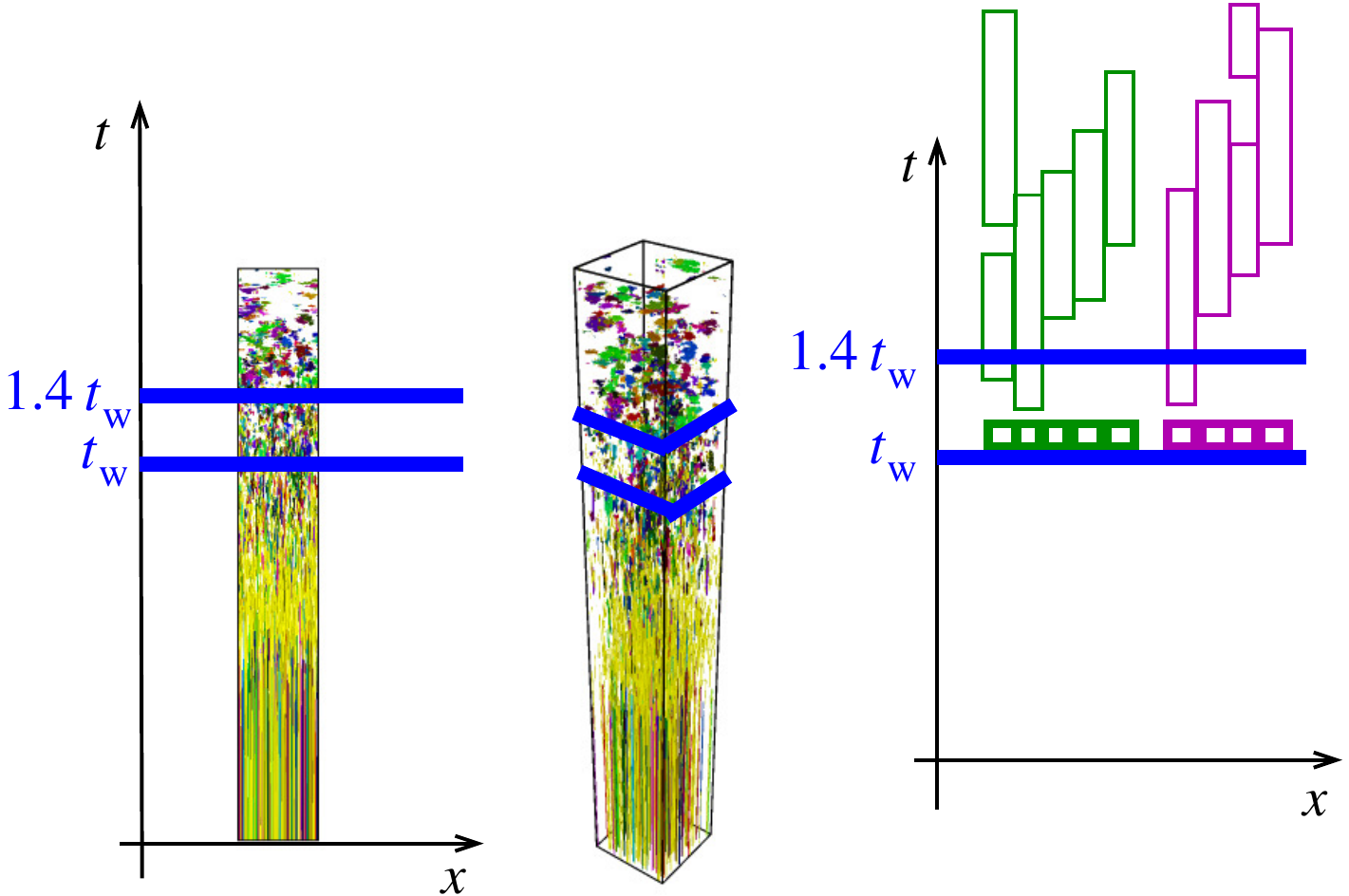}
\caption{Sketch to illustrate the definition of the radius of gyration  in Eq.~(\ref{eq:Rgdef}). We analyze clusters that start in a given $t_{\rm w}$-window, {\em i.e.}\  clusters with $t_{\rm w} \le \tau_i \le 1.4 \, t_{\rm w}$. To quantify the spatial extent of the space-time clusters, we use their projection into the spatial $xy$-plane.
         }
\label{fig:Rg2def}
\end{center}
\end{figure}

Next we show that the clusters are (except for very small clusters) 
also compact in space. To quantify this we measure the radius of gyration $R_{\rm g}$ of clusters and then study the scaling of the number of particles $\langle s_{\rm p}\rangle$ in clusters with $R_{\rm g}$.
We define the radius of gyration for a space-time cluster as 
\begin{equation}
      R_{g} = \sqrt{
                  \frac{1}{s_{\rm p}} \sum \limits_{{\rm distinct}\, \mu} 
                    \left ( \mathbf{r}_{{\rm mid},\mu} 
                          - \langle \mathbf{r}_{\rm mid} \rangle_{\rm cl}
                    \right )^2
                    }
 \label{eq:Rgdef}
\end{equation}
where the center of a cluster is the average position of all distinct particles $\mu$ that are part of the cluster:
\begin{equation}
 \langle \mathbf{r}_{\rm mid} \rangle_{\rm cl} 
          = \frac{1}{s_{\rm p}} \sum \limits_{{\rm distinct}\, \mu} 
            \mathbf{r}_{{\rm mid},\mu}.
 \label{eq:rmidavcldef}
\end{equation}
We assign the particle positions $\mathbf{r}_{{\rm mid},\mu}$ to be used in the above cluster averages  by defining for each event $m$ (within a space-time cluster)
the midpoint of initial and final positions as
\begin{equation}
  \mathbf{r}_{{\rm mid},m}
     =\frac{1}{2} \left (\mathbf{r}_{{\rm i},m} + \mathbf{r}_{{\rm f},m} \right )
 \label{eq:rmidmdef}
\end{equation}
For each distinct particle $\mu$ that is part of the cluster we then define its
average midpoint
$\mathbf{r}_{{\rm mid},\mu}$ as the average of $\mathbf{r}_{{\rm mid},m}$
over all events $m$ for which $\mu$ is the active particle.
Finally, to investigate the dependence on the age $t_{\rm w}$, we analyze those clusters that start in a given temporal window, $t_{\rm w} \le \tau_i \le 1.4 \, t_{\rm w}$ (see Fig.~\ref{fig:Rg2def} for a schematic). 

\begin{figure}[h]
\begin{center}
\includegraphics[width=\columnwidth]{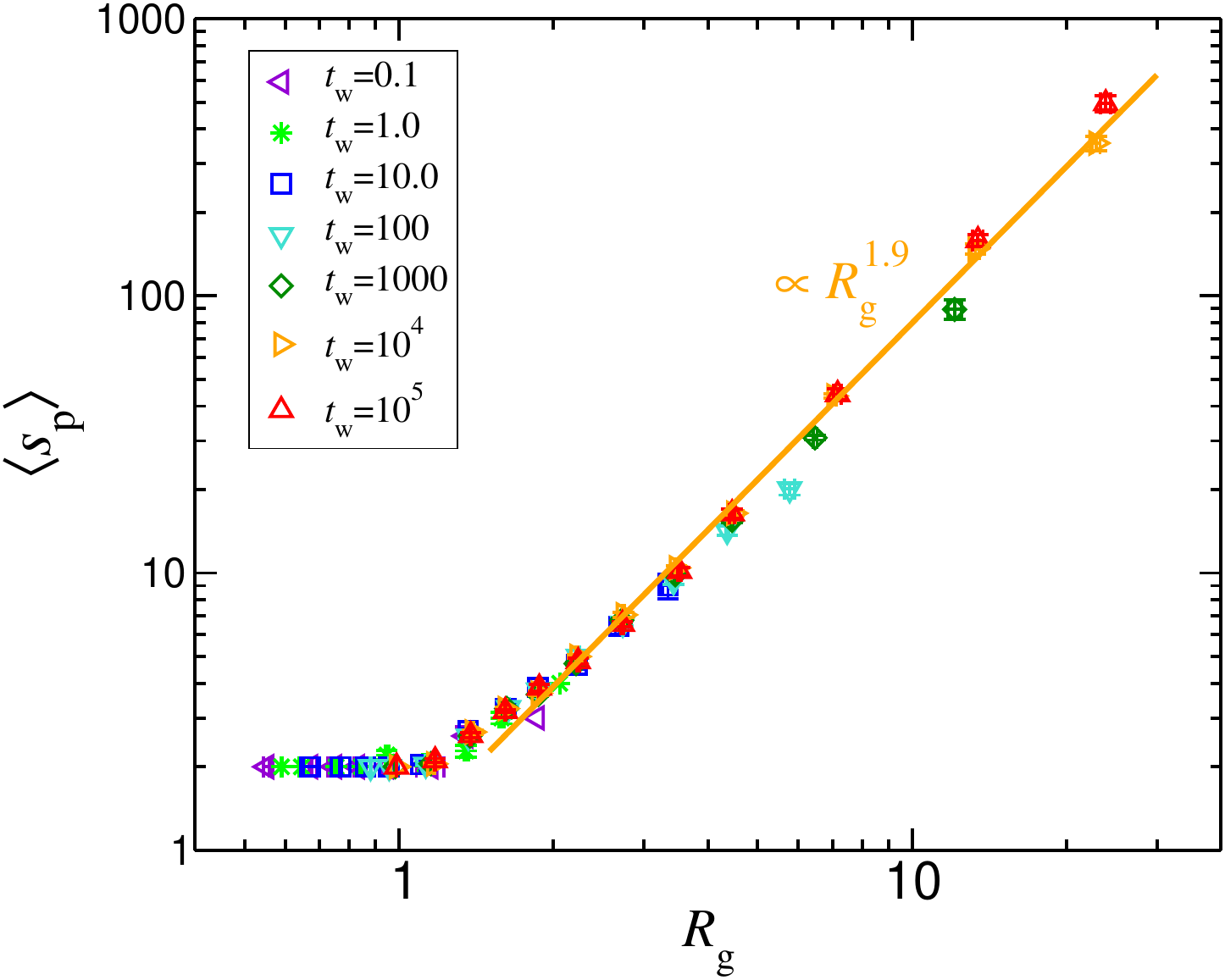}
\caption{For a given $t_{\rm w}$ we analyze all the clusters with $t_{\rm w} \le \tau_i \le 1.4 \, t_{\rm w}$. Here we show the relation between the radius of gyration $R_{\rm g}$ of the space-time cluster and the average number of distinct particles in a cluster, $\langle s_{\rm p} \rangle$. We take averages over the 50 independent simulation runs and determine the corresponding uncertainty. The relationship between $\langle s_{\rm p}\rangle $ and $R_{\rm g}$ indicates that clusters are compact for all $t_{\rm w}$ considered.
}
\label{fig:spofRg2dptwrange}
\end{center}
\end{figure}

In Fig.~\ref{fig:spofRg2dptwrange} we show, for different $t_{\rm w}$, the average number $\langle s_{\rm p}\rangle$ of distinct particles (a proxy for the occupied area of the cluster) in a space-time cluster against the cluster radius of gyration $R_{\rm g}$. 
These data are obtained by binning the range of $R_g$ and then averaging $s_{\rm p}$ and $R_{\rm g}$ within each bin.
We 
see behavior that is independent of $t_{\rm w}$ and consistent with clusters being spatially compact: clusters with 
$0<R_g\lesssim 1$ contain only the minimal number $s_p=2$ of particles, while for larger clusters $\langle s_p \rangle \sim R^2_g$~\footnote{Note that clusters containing only one particle ($s_p=1$) have $R_g=0$ and are not shown in the figure.}. 
The conclusion that clusters are spatially compact is consistent with their visual appearance at long waiting times, {\em cf.}\  Fig.~\ref{fig:jevents_clustcoltw1to12000000_threeViews}(c). 
 
The shape of clusters has also been studied for thermal glass formers, using packing fraction or temperature as control parameters rather than age. 
Nagamanasa \textit{et al.}~\cite{NagamanasaNatPhys2015} find experimentally that the percentage of string-like clusters decreases and the percentage of compact clusters increases with increasing packing fraction, when coming from packing fractions below the mode-coupling theory transition~\cite{NagamanasaNatPhys2015}. Similarly Stevenson 
\textit{et al.}~\cite{StevensonNatPhys2006} show that RFOT predicts that coming from  temperatures below the dynamical transition, the shape of rearranging regions changes with increasing temperature from compact to string-like. Since our results are obtained for a packing fraction well above the jamming transition, the results of Nagamanasa \textit{et al.}~\cite{NagamanasaNatPhys2015} and Stevenson \textit{et al.}~\cite{StevensonNatPhys2006} are consistent with our finding that space-time clusters are compact.

\section{Implications for mesoscopic modelling}
\label{sec:numerical_model}

To gain more physical insight into the athermal aging behavior that we have studied so far in a particle-based model, a coarse-grained description would be desirable. Elastoplastic models 
\cite{ParleyFieldingSollich2020,ParleyMandalPhysRevMat2022,Rodriguez-LopezPRMat2023} 
would be an obvious choice: these conceptually divide the system into local elements, typically arranged on a lattice, and assume that these elements yield plastically beyond some local yield stress, followed by stress redistribution governed by elasticity theory. A previous analysis of athermal aging within this modelling framework~\cite{ParleyFieldingSollich2020} found that the rate at which plastic events occur decays with $\tw$ as a stretched exponential, rather than as a power law as we observe here. Our results on the growth with $\tw$ of cluster sizes point to one possible explanation for this: elastoplastic models implicitly assume that the size of the core of any relaxation event, i.e.\ the region where deformations are plastic rather than elastic, is fixed by the size of the lattice elements. Our particle-based simulations show, on the other hand, that the core sizes actually have a broad distribution, with a cutoff that increases with $\tw$. Extending elastoplastic models to account for these effects would be an interesting direction for future work.

At a more phenomenological level, one could consider minimal models that capture some of our observations. Among the latter, a particularly intriguing result is the fact that the distribution $P(\dtb)$ of quiescent times between events experienced by any chosen particle is largely independent of $\tw$, 
while the rate of events decreases with $\tw$ and their duration increases. At the single particle level one might capture this with a slightly extended renewal process closely related to a CTRW, defined as follows. Starting at $\tw=0$, the time to the first event is drawn from $P(\dtb)$, then the duration of the event is sampled from an exponential distribution with an average dependent on the current time as in Fig.~\ref{fig:DeltatsoftwOnlytfmtitaufmtaui}.
This process of sampling a quiescent time and event duration is then repeated for all further events. This extended CTRW model is straightforward to simulate numerically and does give a good qualitative account of the $\tw$-dependence of the event rate $\rm{d}C_e/\rm{d}t$ that we found in the particle simulations 
(Fig.~\ref{fig:dCdtNclNe}). 
As a consequence, it also captures another interesting aspect: the power law decay of $\rm{d}C_e/\rm{d}t$ closely matches the power law {\em increase} of the average event duration (Fig.~\ref{fig:DeltatsoftwOnlytfmtitaufmtaui}).
This leads to a fraction of particles experiencing an event at any given $\tw$, i.e.\ an event with $t_{\rm i}<\tw<t_{\rm f}$, that is constant across a broad range $1\lesssim \tw\lesssim 10^4$. The value of this fraction is around 2.5\% both in the model and in 
our simulation results. This is consistent with the physical intuition that the cores of plastic events should only cover a small part of the system at any one time.

While the extended CTRW model does have some merits as outlined above, we do not present its predictions in detail here because it does not tackle the important issue of spatiotemporal clustering of events. To capture the latter, one could define a simple ``independent cluster'' model as follows, for $N$ particles at positions ${\bf r}_\mu$. 
At the time-dependent rate ${\rm d}C_{\rm cl}/{\rm d}t\equiv \dot{C}_{\rm cl}(t)$ at which clusters are initiated in our full particle-based simulations 
(Fig.~\ref{fig:dCdtNclNe}),
we initiate clusters of events, each cluster being centered around a randomly chosen particle $\mu$. For each cluster we draw a corresponding cluster size $s_{\rm e}$ from the distribution $P(s_{\rm e})$ for the current time $\tw$, again as taken from our microscopic simulations  
(Fig.~\ref{fig:Pofsesptwrange}). 
Finally we assign particle $\mu$ and its $s_{\rm e}-1$ closest neighbors to the cluster and choose a duration of the cluster from an exponential distribution with average as measured for the current $\tw$  
(Fig.~\ref{fig:DeltatsoftwOnlytfmtitaufmtaui}).
This dynamical model makes several simplifying assumptions motivated by our results from the microscopic simulations: it treats displacements of particles as small so that particle positions can be treated as approximately fixed when determining the neighbors of a given particle $\mu$; it assumes that clusters are fully compact in space; and it also takes clusters as entirely compact in time -- all particles in a cluster are taken as having the same event start time $t_{\rm i}=\tau_{\rm i}$ and end time $t_{\rm f}=\tau_{\rm f}$ as the cluster itself. A rather more drastic assumption is that clusters are taken as independent, i.e.\ each cluster is generated around a randomly chosen particle.

\begin{figure}
\begin{center}
\includegraphics[width=0.3 \textwidth]{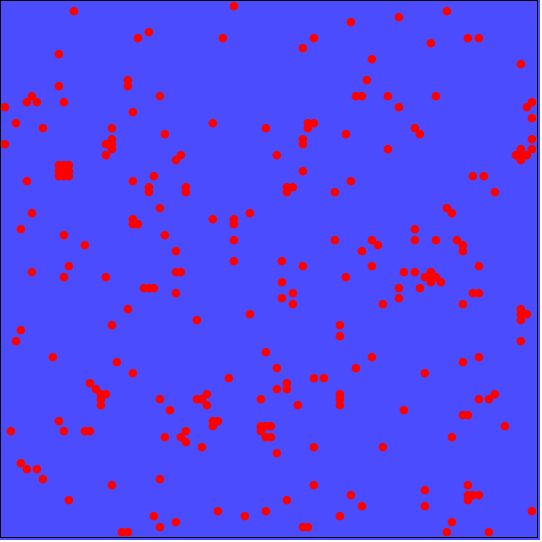}
\includegraphics[width=0.3 \textwidth]{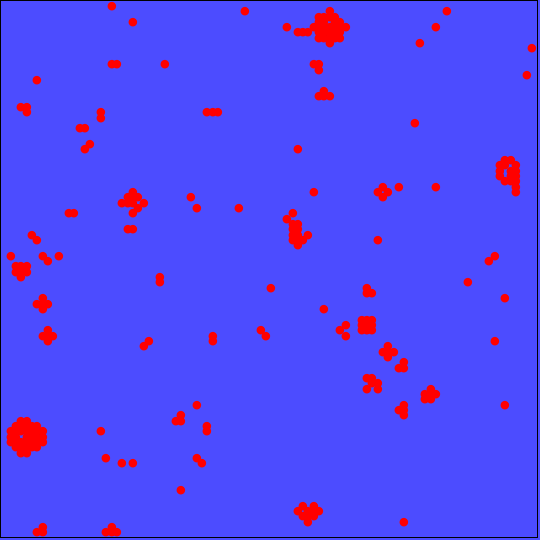}
\includegraphics[width=0.3 \textwidth]{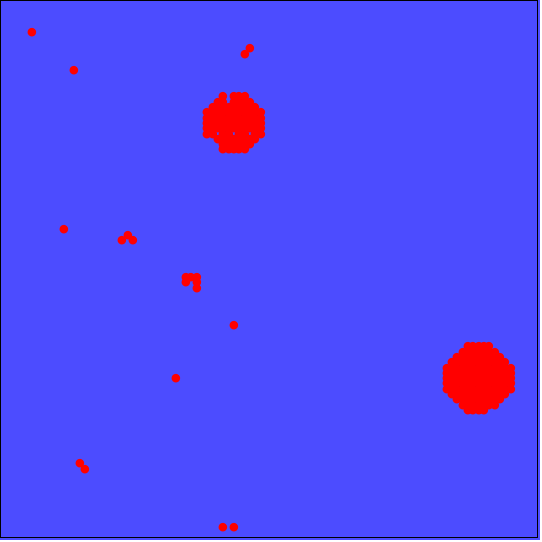}
\end{center}
\caption{Snapshots of the ongoing events (marked in red) from the independent cluster model, at the same ages $\tw$ as in 
Fig.~\ref{fig:snapshotsvdiff} 
and for the same number of particles ($N=10^4$) arranged on a square lattice, shown in its entirety.}
\label{fig:snapshots_independent_clusters}
\end{figure}

\begin{figure}
\begin{center}
\includegraphics[width=\columnwidth]{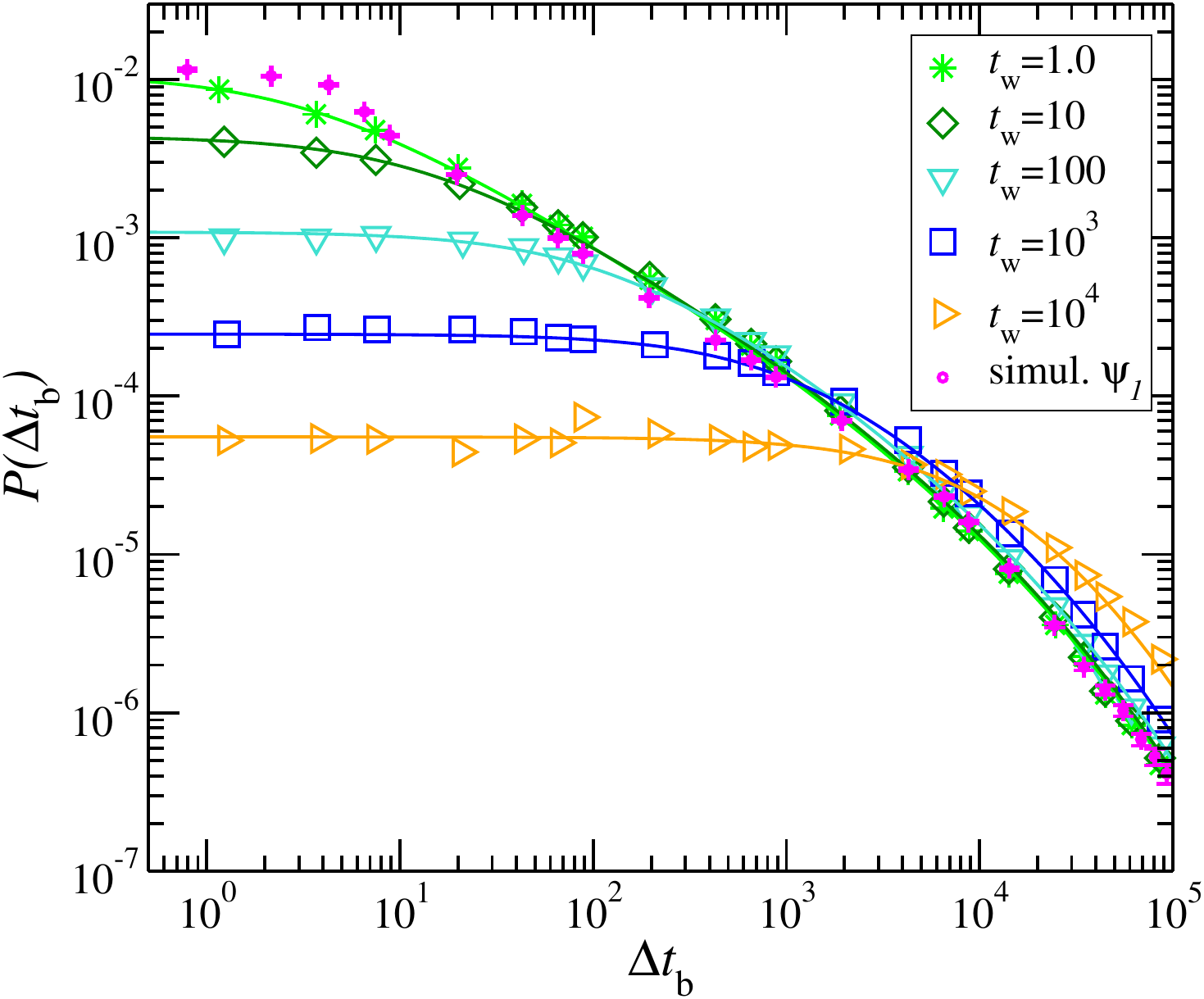}
\end{center}
\caption{Quiescent time distribution $P(\dtb)$ from the independent clusters model, for quiescent times starting in the interval $[\tw,1.4\tw]$ with $\tw=10^0,\ldots,10^4$. Note that the probability of small $\dtb$ decreases with $\tw$, in contrast to the particle-based simulations 
(Fig.~\ref{fig:PoftifirstAndPoftbsortprevtftwrange}) 
but in line with the prediction of a simple survival argument 
(using the numerical approximation $\dot{c}_e(t)=0.014/(1+t/2)^{0.65}$ and  Eq.~(\ref{eq:survivalPofdtb}))
as shown by the solid lines. Also included is $\psi_1$ from the simulation data (see Fig.~\ref{fig:PoftifirstAndPoftbsortprevtftwrange}), which matches the model data for $t_{\rm w}=1.0$. For larger $\tw$, $P(\dtb)$ as predicted by the independent clusters model changes significantly. A comparison with Fig.~\ref{fig:PoftifirstAndPoftbsortprevtftwrange} thus shows that this model does not capture the simulation behavior, indicating that there must be significant correlations between clusters of space-time events.
}
\label{fig:Pdtb_independent_clusters}
\end{figure}

We show some snapshots from the independent clusters model in Fig.~\ref{fig:snapshots_independent_clusters}, with particle positions ${\bf{r}}_\mu$ taken as lying on a square lattice for simplicity. These look encouragingly similar to the snapshots in 
Fig.~\ref{fig:snapshotsvdiff}, 
but this is clearly not a stringent test of the model because it already takes as input the observed cluster rates, cluster size distributions and average cluster durations from the microscopic simulations. In contrast, a quantity that is not fed into the model is the distribution of quiescent times $\dtb$ between events at individual particles. We show data for this from numerical simulations of the independent clusters model in Fig.~\ref{fig:Pdtb_independent_clusters} at several $\tw$, using the same data analysis procedure as for the microscopic simulations. A clear contrast to 
Fig.~\ref{fig:PoftifirstAndPoftbsortprevtftwrange} 
is visible: the distributions vary significantly with age $\tw$, with the probability of small $\dtb$ decreasing as $\tw$ increases. This can in fact be easily understood from a survival argument: consider a particle that has finished an event at $t_{\rm f}=\tw$. In each small time interval $\Delta t$ that follows, it has probability $1-(s_{\rm e}/N)\dot{C}_{\rm cl}(\tw)\Delta t$ of not being picked as part of a new cluster. Multiplying the probabilities for all time intervals until time $t=\tw+\dtb$ and averaging over the independent cluster size draws $s_{\rm e}$ gives the probability that the particle remains quiescent for at least $\dtb$:
\begin{equation}
P(\dtb>t-\tw) = \exp\left(-\int_{\tw}^{t} dt' \dot{c}_e(t')\right)
\end{equation}
where $\dot{c}_{\rm e}(t)=\langle s_{\rm e}(t)\rangle \dot{C}_{\rm cl}(t)/N$. Differentiating then yields
\begin{equation}
P(\dtb) = \dot{c}_{\rm e}(\tw+\dtb)\exp\left(-\int_{\tw}^{\tw+\dtb} dt' \dot{c}_{\rm e}(t')\right)
\label{eq:survivalPofdtb}
\end{equation}
and this $\tw$-dependent distribution of quiescent times is seen in Fig.~\ref{fig:Pdtb_independent_clusters} to give a good account of numerical simulation data for the independent cluster model.

Our conclusion from the above analysis is that in the athermal aging dynamics of the underlying particle system, clusters of events are {\em not} generated independently. Instead there must be some mechanism that favors events being generated repeatedly in the 
same location, thus leading to higher probabilities for small $\dtb$ than expected for independent clusters. This could be caused e.g.\ by differences in the structure of the local packing of particles, which -- given the small particle displacements that occur in athermal aging -- might affect the propensity for local rearrangements even on long timescales. Such a feature could be added to the independent clusters model by assigning to each particle a suitable quenched random variable, as discussed in Appendix~\ref{sec:other_models}.

\section{Discussion and Summary}
\label{sec:DiscussionsSummary}

We have studied an aging athermal solid by simulating a two-dimensional binary particle mixture with  purely repulsive  harmonic interactions at a packing fraction well above the jamming transition. Using the same model as  Chacko \textit{et al.}, \cite{ChackoPRL2019}, 
we initially start with random positions drawn from a spatially uniform distribution (infinite temperature), followed by non-Brownian athermal dynamics assuming that the potential forces are balanced by solvent drag~\cite{ChackoPRL2019}. We explore single particle and collective rearrangement events during this athermal aging process. As the single particle dynamics are smooth rather than exhibiting abrupt jumps, we used a new indicator $v_{\rm diff}$ to identify events, which captures how different the velocity of a given particle 
is compared to 
the average velocity of its neighbors. Using a threshold on this quantity we defined rearrangement events and their duration at the 
single particle scale. 
From these events, using an appropriately defined  neighborhood in both space and time, we defined space-time clusters.

The analysis of the events and clusters revealed several power law dependences on the waiting time $t_{\rm w}$: the rate of new clusters decreases as ${\rm d}C_{\rm cl}/{\rm d}t \propto t_{\rm w}^{-0.9}$, while the cluster size as measured by the number of events or particles in a cluster increases on average as 
$\langle s_{\rm e}\rangle \propto t_{\rm w}^{0.29}$ and $\langle s_{\rm p}\rangle \propto t_{\rm w}^{0.24}$, respectively. The event duration $\langle t_{\rm f}-t_{\rm i}\rangle \propto t_{\rm w}^{0.61}$, space-time cluster duration $\langle \tau_{\rm f}-\tau_{\rm i}\rangle \propto t_{\rm w}^{0.57}$ and the displacement of particles in a cluster
$\langle \sqrt{\langle ({\mathbf r}_{\rm f}-{\mathbf r}_{\rm i})^2\rangle_{\rm cl}} 
\rangle \propto t_{\rm w}^{-0.35}$ likewise increase and decrease, respectively, 
as power laws of the age. We then studied in more detail the distribution of the various quantities: the number of events $s_{\rm e}$ in a cluster follows a power law with exponential tail 
 $P(s)\propto s^{-a} \exp{(-s/s_{\rm c})}$ with a $t_{\rm w}$-independent exponent $a$, and a cutoff scaling as $s_{\rm c} \propto t_{\rm w}$.  The distributions of event duration and space-time cluster duration are exponential to a good approximation and therefore entirely described by the $\tw$-dependent averages stated above.
By comparing event and cluster durations, we found that clusters are essentially compact in time. Similarly, for the radius of gyration of clusters we find a $\tw$-independent dependence on the number of particles in the cluster that indicates a spatially 
compact shape. 
Our interpretation of the spatial and temporal compactness of the clusters is that they can be considered as the cores of plastic rearrangement events that occur during athermal aging. 
This is consistent with the results of Stanifer and Manning \cite{StaniferManningSoftMatter2022} who analyzed avalanches for a two-dimensional Hertzian system under shear. The distributions of their size and duration are, however, log-normal and thus distinct from what we observed during aging without mechanical deformation. 

Nontrivially, we found that the quiescent time $\Delta t_{\rm b}$ between successive events of a particle follows an essentially $t_{\rm w}$-independent distribution 
$P(\Delta t_{\rm b}) \propto \Delta t_{\rm b}^{\alpha - 1} \, \exp{(-\lambda \Delta t_{\rm b})}$. This is also approximately equal to the distribution $\psi_1(t)$ of persistence times $t$, where $t>0$ is the time of the first event each particle undergoes. As we discussed, these features 
have previously also been found for structural glass formers 
\cite{WarrenRottlerEPL2009,WarrenRottlerPRL2010,helfferichepl2015,KVLPRL2013}, 
and suggest a renewal process along the lines of a continuous-time random walk (CTRW). We discussed briefly how such a renewal process could be defined while also accounting for the $\tw$-dependent duration of events. The resulting renewal picture cannot, however, account for the observed clustering. We therefore also introduced and studied an independent clusters model, where compact space-time clusters of events are initiated with the observed rate and size distribution. A survival argument shows that this leads to quiescent time distributions that depend on $\tw$, with $\dtb$ getting longer on average as the event rate decreases with $\tw$. Turning this around, we deduced that there must be some mechanism that favors events
being generated repeatedly in the same location during athermal aging, with variation in local packing structure an obvious candidate. With existing elastoplastic models not being able to account for power-law decay of the rate of plastic events, presumably because they cannot capture the growth in size of plastic event cores, it remains an open challenge to construct coarse-grained models of athermal aging that combine aging features in the overall dynamics with apparent renewal behavior at single particle level.

\section{Acknowledgment}
The data analysis for the work presented here is based on a comprehensive set of analysis scripts (including an efficient cluster finding algorithm) developed by Tessa Cookmeyer, as part of unpublished research into the aging dynamics of an SiO$_2$ glass former.
RM acknowledges funding from the European Union’s Horizon 2020 research and innovation programme under the Marie Skłodowska-Curie grant agreement Nr.~893128.

\appendix

\section{Models with quenched propensity for rearrangements}
\label{sec:other_models}

As discussed in the main text, our results show that clusters of rearrangement events are not generated randomly, but that there must be some mechanism that favours repeated triggering of events in the same location. We discuss here a few options for modeling this.

By way of preparation, consider first a much simpler model: each particle has an event (we ignore event durations for now and treat events as point-like in time) at some rate $z$; when such an event occurs, a cluster size $s_e$ is drawn from a (fixed, for now) distribution $P(s_e)$ and $s_e-1$ other particles are chosen randomly to also have an event. This model could be made more realistic by choosing the other particles among the neighbors on e.g.\ a 2d lattice, but we do not pursue this here. The chance for any given particle to have an event within $dt$ is then
\be 
z\,dt + (N-1)z\,dt\,(s_e-1)/(N-1)
\ee 
where the first term is from events originating at the particle itself and the second term from events originating at any other of the $N$ particles. So the event rate is $z\langle s_e\rangle$, which makes sense intuitively. To understand the distribution of times $\dtb$ between events one can use a survival argument as outlined in the main text. Let $k$ be the number of direct events at other particles within $\dtb$. Every one of these particles produces a Poisson number of events with mean $zt$ within time $t$, so together they produce a Poisson number of events with mean $(N-1)zt$. Thus the cumulative distribution of times between events at a given particle is
\bea 
P(\dtb>t) &=& e^{-zt}\sum_k e^{-(N-1)zt} \frac{
[(N-1)zt]^k}{k!}\nonumber\\
&&\times \prod_{c=1}^k \left(1-\frac{s_{e,c}-1}{N-1}\right)
\eea
where the $s_{e,c}$ are the random cluster sizes for the $k$ direct events and the product in the second line is the probability not to be ``hit'' by any of the $k$ clusters. Averaging over the $s_{e,c}$ gives the average cluster sizes, so with the abbreviation $\pi=1-(\langle s_e\rangle-1)/(N-1)$ one obtains
\bea 
P(\dtb > t) 
&=& 
e^{-zt}\sum_k e^{-(N-1)zt} \frac{
[(N-1)zt]^k}{k!} \pi^k
\\
&=& e^{-zt}e^{\pi(N-1)zt}e^{-(N-1)zt}
\\ &=&
e^{-zt[1+(1-\pi)(N-1)]}
\eea
As this is exponential in $t$, also the probability density $P(\dtb)$ is exponential, with rate $z[1+\langle s_e\rangle-1]=z\langle s_e\rangle$ as expected from the short-time argument above.

This can now be generalized to different (quenched) $z_i$ for each particle, which would be a simple way of encoding structural memory. The survival probability of particle $i$ is then
\bea 
P_i(\dtb>t)
&=& e^{-z_i t}\prod_{j\neq i}\sum_{k_j} \pi^{k_j} e^{-z_j t}\frac{(z_j t)^{k_j}}{k_j!}
\eea
where $k_j$ is number of direct events (clusters) triggered by particle $j$ within time $t$ and $\pi$ is the survival probability for each direct event as before. The sum over $k_j$ can again be done, giving
\bea 
P_i(\dtb>t)
&=& \exp\left(-z_i t-(1-\pi)\sum_{j\neq i}z_j t\right)
\eea
This is again exponential, with rate
\be 
z_i + \frac{\langle s_e\rangle -1}{N-1}\sum_{j\neq i} z_j 
= 
z_i \frac{N-\langle s_e\rangle}{N-1} + \frac{\langle s_e\rangle -1}{N-1}\sum_{j} z_j 
\ee
For $\langle s_e\rangle \ll N$ the coefficient of $z_i$ can be set to unity, so compared to each particle just triggering its own events all rates are sped up, or equivalently the survival probability is reduced (for large $N$), by a factor
\be 
e^{(\langle s_e\rangle -1)\,\bar{z}\,t}
\ee 
where $\bar{z}=N^{-1}\sum_j z_j$ is the average of all $z$.

Now the ``bare'' (without the additional cluster events) quiescent time distribution is 
\be 
P^0(\dtb) = \frac{1}{N}\sum_i z_i e^{-z_i t}
\ee
so $\bar{z}=P^0(\dtb=0)$. From Fig.\ 21, we would estimate this to be around 0.01. With average cluster sizes $\langle s_e\rangle$ increasing up to $\approx 10$ at large $\tw$, the exponential reduction of the survival probability from cluster events would produce a cutoff factor of the order of $\propto e^{-0.1 \dtb}$ in the resulting distribution of $\dtb$, making this distribution much narrower than we observe in simulations. So this model also does not give the correct $P(\dtb)$.

As a further alternative modelling approach one could take clusters as being generated at some rate $r$ independently of the $z_i$. Then pick, $s_e$ times, a random particle to be part of the cluster, with probability $\propto z_i$. For $s_e \ll N$, we can ignore the possibility of a particle being picked more than once; for more realism one could again pick the $s_e$ particles in a spatially compact cluster rather than randomly.

The survival probability of particle $i$ is then
\bea 
P_i(\dtb>t) &=& \sum_k e^{-r t} \frac{
(r t)^k}{k!}\nonumber\\
&&\times \prod_{c=1}^k \left(1-\frac{z_i}{\sum_j z_j}\right)^{s_{e,c}}
\eea
For $s_{e,c}\ll N$ one can linearize the power and average over the $s_{e,c}$ to get
\bea 
P_i(\dtb>t) &=& \sum_k e^{-r t} \frac{
(r t)^k}{k!}\left(1-\frac{\langle s_e\rangle z_i}{N\bar{z}}\right)^k\\
&=& \exp\left(-\frac{rt\langle s_e\rangle z_i}{N\bar{z}} \right)
\eea
One sees from this that each particle will experience an event at a rate proportional to $z_i/\bar{z}$, with the overall event rate having the intuitively transparent form $r\langle s_e\rangle/N$.

For a system with stationary dynamics, the model above could certainly be made to reproduce the form of
\bea 
P(\dtb > t) = \frac{1}{N}P_i(\dtb>t)
\eea
that we observe 
(Fig.~\ref{fig:PoftifirstAndPoftbsortprevtftwrange}) 
in our particle-based simulations, by appropriate choice of the $z_i$; $r$ then corresponds to $\dot{C}_{\rm cl}(\tw)$ so that $r\langle s_e\rangle /N$ is the event rate per particle $\dot{c}_e(\tw)$ as defined in the main text. The difficulty is that the dynamics in the simulations is {\em not} stationary, with $\dot{c}_e(\tw)$ decaying as a power law of $\tw$. If the $z_i$ are quenched as assumed above, the quiescent times $\dtb$ would then have to grow with $\tw$ proportionally to $1/\dot{c}_e(\tw)$, making the model somewhat artificial. We conclude that even when allowing for quenched structural memory, it is not trivial to define coarse-grained models that combine macroscopic aging behavior with renewal dynamics at particle-level.

\newpage
\setcitestyle{numbers}     
\bibliographystyle{apsrev4-1}
\bibliography{athermal_May2020}

\begin{thebibliography}{94}%
\makeatletter
\providecommand \@ifxundefined [1]{%
 \@ifx{#1\undefined}
}%
\providecommand \@ifnum [1]{%
 \ifnum #1\expandafter \@firstoftwo
 \else \expandafter \@secondoftwo
 \fi
}%
\providecommand \@ifx [1]{%
 \ifx #1\expandafter \@firstoftwo
 \else \expandafter \@secondoftwo
 \fi
}%
\providecommand \natexlab [1]{#1}%
\providecommand \enquote  [1]{``#1''}%
\providecommand \bibnamefont  [1]{#1}%
\providecommand \bibfnamefont [1]{#1}%
\providecommand \citenamefont [1]{#1}%
\providecommand \href@noop [0]{\@secondoftwo}%
\providecommand \href [0]{\begingroup \@sanitize@url \@href}%
\providecommand \@href[1]{\@@startlink{#1}\@@href}%
\providecommand \@@href[1]{\endgroup#1\@@endlink}%
\providecommand \@sanitize@url [0]{\catcode `\\12\catcode `\$12\catcode
  `\&12\catcode `\#12\catcode `\^12\catcode `\_12\catcode `\%12\relax}%
\providecommand \@@startlink[1]{}%
\providecommand \@@endlink[0]{}%
\providecommand \url  [0]{\begingroup\@sanitize@url \@url }%
\providecommand \@url [1]{\endgroup\@href {#1}{\urlprefix }}%
\providecommand \urlprefix  [0]{URL }%
\providecommand \Eprint [0]{\href }%
\providecommand \doibase [0]{http://dx.doi.org/}%
\providecommand \selectlanguage [0]{\@gobble}%
\providecommand \bibinfo  [0]{\@secondoftwo}%
\providecommand \bibfield  [0]{\@secondoftwo}%
\providecommand \translation [1]{[#1]}%
\providecommand \BibitemOpen [0]{}%
\providecommand \bibitemStop [0]{}%
\providecommand \bibitemNoStop [0]{.\EOS\space}%
\providecommand \EOS [0]{\spacefactor3000\relax}%
\providecommand \BibitemShut  [1]{\csname bibitem#1\endcsname}%
\let\auto@bib@innerbib\@empty
\bibitem [{\citenamefont {Glotzer}(2000)}]{GlotzerReview}%
  \BibitemOpen
  \bibfield  {author} {\bibinfo {author} {\bibfnamefont {S.~C.}\ \bibnamefont
  {Glotzer}},\ }\href@noop {} {\bibfield  {journal} {\bibinfo  {journal} {J.\
  Non-Cryst.\ Solids}\ }\textbf {\bibinfo {volume} {274}},\ \bibinfo {pages}
  {342} (\bibinfo {year} {2000})}\BibitemShut {NoStop}%
\bibitem [{\citenamefont {B{\"o}hmer}(1998)}]{boehmer}%
  \BibitemOpen
  \bibfield  {author} {\bibinfo {author} {\bibfnamefont {R.}~\bibnamefont
  {B{\"o}hmer}},\ }\href@noop {} {\bibfield  {journal} {\bibinfo  {journal}
  {Curr. Opin. Solid State Mater. Sci.}\ }\textbf {\bibinfo {volume} {3}},\
  \bibinfo {pages} {378} (\bibinfo {year} {1998})}\BibitemShut {NoStop}%
\bibitem [{\citenamefont {Silescu}(1999)}]{silescu}%
  \BibitemOpen
  \bibfield  {author} {\bibinfo {author} {\bibfnamefont {H.}~\bibnamefont
  {Silescu}},\ }\href@noop {} {\bibfield  {journal} {\bibinfo  {journal} {J.
  Non-Cryst. Solids}\ }\textbf {\bibinfo {volume} {243}},\ \bibinfo {pages}
  {81} (\bibinfo {year} {1999})}\BibitemShut {NoStop}%
\bibitem [{\citenamefont {Ediger}(2000)}]{edigerReview}%
  \BibitemOpen
  \bibfield  {author} {\bibinfo {author} {\bibfnamefont {M.~D.}\ \bibnamefont
  {Ediger}},\ }\href@noop {} {\bibfield  {journal} {\bibinfo  {journal} {Annu.
  Rev. Phys. Chem.}\ }\textbf {\bibinfo {volume} {51}},\ \bibinfo {pages} {99}
  (\bibinfo {year} {2000})}\BibitemShut {NoStop}%
\bibitem [{\citenamefont {Berthier}\ \emph {et~al.}(2011)\citenamefont
  {Berthier}, \citenamefont {Biroli}, \citenamefont {Bouchaud}, \citenamefont
  {Cipelleti},\ and\ \citenamefont {van Saarloos}}]{berthierdynhetbook}%
  \BibitemOpen
  \bibinfo {editor} {\bibfnamefont {L.}~\bibnamefont {Berthier}}, \bibinfo
  {editor} {\bibfnamefont {G.}~\bibnamefont {Biroli}}, \bibinfo {editor}
  {\bibfnamefont {J.-P.}\ \bibnamefont {Bouchaud}}, \bibinfo {editor}
  {\bibfnamefont {L.}~\bibnamefont {Cipelleti}}, \ and\ \bibinfo {editor}
  {\bibfnamefont {W.}~\bibnamefont {van Saarloos}},\ eds.,\ \href@noop {}
  {\emph {\bibinfo {title} {Dynamical Heterogeneities in Glasses, Colloids and
  Granular Media}}}\ (\bibinfo  {publisher} {Oxford University Press},\
  \bibinfo {year} {2011})\BibitemShut {NoStop}%
\bibitem [{\citenamefont {Sibani}\ and\ \citenamefont
  {Svaneborg}(2019)}]{Sibani2019}%
  \BibitemOpen
  \bibfield  {author} {\bibinfo {author} {\bibfnamefont {P.}~\bibnamefont
  {Sibani}}\ and\ \bibinfo {author} {\bibfnamefont {C.}~\bibnamefont
  {Svaneborg}},\ }\href@noop {} {\bibfield  {journal} {\bibinfo  {journal}
  {Phys. Rev. E}\ }\textbf {\bibinfo {volume} {99}},\ \bibinfo {pages} {142607}
  (\bibinfo {year} {2019})}\BibitemShut {NoStop}%
\bibitem [{\citenamefont {Mandal}\ and\ \citenamefont
  {Sollich}(2021)}]{MandalSollich2021}%
  \BibitemOpen
  \bibfield  {author} {\bibinfo {author} {\bibfnamefont {R.}~\bibnamefont
  {Mandal}}\ and\ \bibinfo {author} {\bibfnamefont {P.}~\bibnamefont
  {Sollich}},\ }\href@noop {} {\bibfield  {journal} {\bibinfo  {journal} {J.\
  Phys.\ Condens.\ Matter}\ }\textbf {\bibinfo {volume} {33}},\ \bibinfo
  {pages} {184001} (\bibinfo {year} {2021})}\BibitemShut {NoStop}%
\bibitem [{\citenamefont {Heuer}(2008)}]{HeuerJPC2008}%
  \BibitemOpen
  \bibfield  {author} {\bibinfo {author} {\bibfnamefont {A.}~\bibnamefont
  {Heuer}},\ }\href@noop {} {\bibfield  {journal} {\bibinfo  {journal}
  {J.~Phys.~Condens.~Matter}\ }\textbf {\bibinfo {volume} {20}},\ \bibinfo
  {pages} {373101} (\bibinfo {year} {2008})}\BibitemShut {NoStop}%
\bibitem [{\citenamefont {Appignanesi}\ \emph {et~al.}(2006)\citenamefont
  {Appignanesi}, \citenamefont {Fris}, \citenamefont {Montani},\ and\
  \citenamefont {Kob}}]{Appignanesi2006}%
  \BibitemOpen
  \bibfield  {author} {\bibinfo {author} {\bibfnamefont {G.}~\bibnamefont
  {Appignanesi}}, \bibinfo {author} {\bibfnamefont {J.}~\bibnamefont {Fris}},
  \bibinfo {author} {\bibfnamefont {R.}~\bibnamefont {Montani}}, \ and\
  \bibinfo {author} {\bibfnamefont {W.}~\bibnamefont {Kob}},\ }\href@noop {}
  {\bibfield  {journal} {\bibinfo  {journal} {Phys.~Rev.~Lett.}\ }\textbf
  {\bibinfo {volume} {96}},\ \bibinfo {pages} {057801} (\bibinfo {year}
  {2006})}\BibitemShut {NoStop}%
\bibitem [{\citenamefont {Candelier}\ \emph {et~al.}(2009)\citenamefont
  {Candelier}, \citenamefont {Dauchot},\ and\ \citenamefont
  {Biroli}}]{CandelierPRL2009}%
  \BibitemOpen
  \bibfield  {author} {\bibinfo {author} {\bibfnamefont {R.}~\bibnamefont
  {Candelier}}, \bibinfo {author} {\bibfnamefont {O.}~\bibnamefont {Dauchot}},
  \ and\ \bibinfo {author} {\bibfnamefont {G.}~\bibnamefont {Biroli}},\
  }\href@noop {} {\bibfield  {journal} {\bibinfo  {journal} {Phys.~Rev.~Lett.}\
  }\textbf {\bibinfo {volume} {102}},\ \bibinfo {pages} {088001} (\bibinfo
  {year} {2009})}\BibitemShut {NoStop}%
\bibitem [{\citenamefont {Candelier}\ \emph {et~al.}(2010)\citenamefont
  {Candelier}, \citenamefont {Widmer-Cooper}, \citenamefont {Kummerfeld},
  \citenamefont {Dauchot}, \citenamefont {Biroli}, \citenamefont {Harrowell},\
  and\ \citenamefont {Reichman}}]{CandelierEtAlPRL2010}%
  \BibitemOpen
  \bibfield  {author} {\bibinfo {author} {\bibfnamefont {R.}~\bibnamefont
  {Candelier}}, \bibinfo {author} {\bibfnamefont {A.}~\bibnamefont
  {Widmer-Cooper}}, \bibinfo {author} {\bibfnamefont {J.~K.}\ \bibnamefont
  {Kummerfeld}}, \bibinfo {author} {\bibfnamefont {O.}~\bibnamefont {Dauchot}},
  \bibinfo {author} {\bibfnamefont {G.}~\bibnamefont {Biroli}}, \bibinfo
  {author} {\bibfnamefont {P.}~\bibnamefont {Harrowell}}, \ and\ \bibinfo
  {author} {\bibfnamefont {D.~R.}\ \bibnamefont {Reichman}},\ }\href@noop {}
  {\bibfield  {journal} {\bibinfo  {journal} {Phys.~Rev.~Lett.}\ }\textbf
  {\bibinfo {volume} {105}},\ \bibinfo {pages} {135702} (\bibinfo {year}
  {2010})}\BibitemShut {NoStop}%
\bibitem [{\citenamefont {Evenson}\ \emph {et~al.}(2015)\citenamefont
  {Evenson}, \citenamefont {Ruta}, \citenamefont {Hechler}, \citenamefont
  {Stolpe}, \citenamefont {Pineda}, \citenamefont {Gallino},\ and\
  \citenamefont {Busch}}]{EvensonRuta2015}%
  \BibitemOpen
  \bibfield  {author} {\bibinfo {author} {\bibfnamefont {Z.}~\bibnamefont
  {Evenson}}, \bibinfo {author} {\bibfnamefont {B.}~\bibnamefont {Ruta}},
  \bibinfo {author} {\bibfnamefont {S.}~\bibnamefont {Hechler}}, \bibinfo
  {author} {\bibfnamefont {M.}~\bibnamefont {Stolpe}}, \bibinfo {author}
  {\bibfnamefont {E.}~\bibnamefont {Pineda}}, \bibinfo {author} {\bibfnamefont
  {I.}~\bibnamefont {Gallino}}, \ and\ \bibinfo {author} {\bibfnamefont
  {R.}~\bibnamefont {Busch}},\ }\href@noop {} {\bibfield  {journal} {\bibinfo
  {journal} {Phys.~Rev.~Lett.}\ }\textbf {\bibinfo {volume} {115}},\ \bibinfo
  {pages} {175701} (\bibinfo {year} {2015})}\BibitemShut {NoStop}%
\bibitem [{\citenamefont {Vasisht}\ \emph {et~al.}(2018)\citenamefont
  {Vasisht}, \citenamefont {Dutta}, \citenamefont {Del~Gado},\ and\
  \citenamefont {Blair}}]{VasishtEtAlDelGadoPRL2018}%
  \BibitemOpen
  \bibfield  {author} {\bibinfo {author} {\bibfnamefont {V.~V.}\ \bibnamefont
  {Vasisht}}, \bibinfo {author} {\bibfnamefont {S.~K.}\ \bibnamefont {Dutta}},
  \bibinfo {author} {\bibfnamefont {E.}~\bibnamefont {Del~Gado}}, \ and\
  \bibinfo {author} {\bibfnamefont {D.~L.}\ \bibnamefont {Blair}},\ }\href@noop
  {} {\bibfield  {journal} {\bibinfo  {journal} {Phys.~Rev.~Lett.}\ }\textbf
  {\bibinfo {volume} {120}},\ \bibinfo {pages} {018001} (\bibinfo {year}
  {2018})}\BibitemShut {NoStop}%
\bibitem [{\citenamefont {Bouzid}\ \emph {et~al.}(2017)\citenamefont {Bouzid},
  \citenamefont {Colombo}, \citenamefont {Barbosa},\ and\ \citenamefont
  {Del~Gado}}]{BouzidEtAlDelGadoNatCom2017}%
  \BibitemOpen
  \bibfield  {author} {\bibinfo {author} {\bibfnamefont {M.}~\bibnamefont
  {Bouzid}}, \bibinfo {author} {\bibfnamefont {J.}~\bibnamefont {Colombo}},
  \bibinfo {author} {\bibfnamefont {L.~V.}\ \bibnamefont {Barbosa}}, \ and\
  \bibinfo {author} {\bibfnamefont {E.}~\bibnamefont {Del~Gado}},\ }\href@noop
  {} {\bibfield  {journal} {\bibinfo  {journal} {Nat.~Commun.}\ }\textbf
  {\bibinfo {volume} {8}},\ \bibinfo {pages} {15846} (\bibinfo {year}
  {2017})}\BibitemShut {NoStop}%
\bibitem [{\citenamefont {Vogel}\ \emph {et~al.}(2004)\citenamefont {Vogel},
  \citenamefont {Doliwa}, \citenamefont {Heuer},\ and\ \citenamefont
  {Glotzer}}]{VogelDoliwaHeuerGlotzerJCP2004}%
  \BibitemOpen
  \bibfield  {author} {\bibinfo {author} {\bibfnamefont {M.}~\bibnamefont
  {Vogel}}, \bibinfo {author} {\bibfnamefont {B.}~\bibnamefont {Doliwa}},
  \bibinfo {author} {\bibfnamefont {A.}~\bibnamefont {Heuer}}, \ and\ \bibinfo
  {author} {\bibfnamefont {S.}~\bibnamefont {Glotzer}},\ }\href@noop {}
  {\bibfield  {journal} {\bibinfo  {journal} {J.~Chem.~Phys.}\ }\textbf
  {\bibinfo {volume} {120}},\ \bibinfo {pages} {4404} (\bibinfo {year}
  {2004})}\BibitemShut {NoStop}%
\bibitem [{\citenamefont {Vollmayr-Lee}\ and\ \citenamefont
  {Baker}(2006)}]{KVLBakerEPL2006}%
  \BibitemOpen
  \bibfield  {author} {\bibinfo {author} {\bibfnamefont {K.}~\bibnamefont
  {Vollmayr-Lee}}\ and\ \bibinfo {author} {\bibfnamefont {E.~A.}\ \bibnamefont
  {Baker}},\ }\href@noop {} {\bibfield  {journal} {\bibinfo  {journal}
  {Europhys.~Lett.}\ }\textbf {\bibinfo {volume} {76}},\ \bibinfo {pages}
  {1130} (\bibinfo {year} {2006})}\BibitemShut {NoStop}%
\bibitem [{\citenamefont {Vollmayr-Lee}\ and\ \citenamefont
  {Zippelius}(2005)}]{KVLZippeliusPRE2005}%
  \BibitemOpen
  \bibfield  {author} {\bibinfo {author} {\bibfnamefont {K.}~\bibnamefont
  {Vollmayr-Lee}}\ and\ \bibinfo {author} {\bibfnamefont {A.}~\bibnamefont
  {Zippelius}},\ }\href@noop {} {\bibfield  {journal} {\bibinfo  {journal}
  {Phys.~Rev. E}\ }\textbf {\bibinfo {volume} {72}},\ \bibinfo {pages} {041507}
  (\bibinfo {year} {2005})}\BibitemShut {NoStop}%
\bibitem [{\citenamefont {Vollmayr-Lee}(2004)}]{KVLJCP2004}%
  \BibitemOpen
  \bibfield  {author} {\bibinfo {author} {\bibfnamefont {K.}~\bibnamefont
  {Vollmayr-Lee}},\ }\href@noop {} {\bibfield  {journal} {\bibinfo  {journal}
  {J.~Chem.~Phys.}\ }\textbf {\bibinfo {volume} {121}},\ \bibinfo {pages}
  {4781} (\bibinfo {year} {2004})}\BibitemShut {NoStop}%
\bibitem [{\citenamefont {Vollmayr-Lee}\ \emph {et~al.}(2002)\citenamefont
  {Vollmayr-Lee}, \citenamefont {Kob}, \citenamefont {Binder},\ and\
  \citenamefont {Zippelius}}]{KVLKobBinderZippeliusJCP2002}%
  \BibitemOpen
  \bibfield  {author} {\bibinfo {author} {\bibfnamefont {K.}~\bibnamefont
  {Vollmayr-Lee}}, \bibinfo {author} {\bibfnamefont {W.}~\bibnamefont {Kob}},
  \bibinfo {author} {\bibfnamefont {K.}~\bibnamefont {Binder}}, \ and\ \bibinfo
  {author} {\bibfnamefont {A.}~\bibnamefont {Zippelius}},\ }\href {\doibase
  10.1063/1.1453962} {\bibfield  {journal} {\bibinfo  {journal}
  {J.~Chem.~Phys.}\ }\textbf {\bibinfo {volume} {116}},\ \bibinfo {pages}
  {5158} (\bibinfo {year} {2002})}\BibitemShut {NoStop}%
\bibitem [{\citenamefont {Falk}\ and\ \citenamefont
  {Langer}(1998)}]{FalkLangerPRE1998}%
  \BibitemOpen
  \bibfield  {author} {\bibinfo {author} {\bibfnamefont {M.}~\bibnamefont
  {Falk}}\ and\ \bibinfo {author} {\bibfnamefont {J.}~\bibnamefont {Langer}},\
  }\href {\doibase 10.1103/PhysRevE.57.7192} {\bibfield  {journal} {\bibinfo
  {journal} {Phys.~Rev. E}\ }\textbf {\bibinfo {volume} {57}},\ \bibinfo
  {pages} {7192} (\bibinfo {year} {1998})}\BibitemShut {NoStop}%
\bibitem [{\citenamefont {Ciamarra}\ \emph {et~al.}(2016)\citenamefont
  {Ciamarra}, \citenamefont {Pastore},\ and\ \citenamefont
  {Coniglio}}]{CiamarraPastoreConiglioSoftMat2016}%
  \BibitemOpen
  \bibfield  {author} {\bibinfo {author} {\bibfnamefont {M.~P.}\ \bibnamefont
  {Ciamarra}}, \bibinfo {author} {\bibfnamefont {R.}~\bibnamefont {Pastore}}, \
  and\ \bibinfo {author} {\bibfnamefont {A.}~\bibnamefont {Coniglio}},\
  }\href@noop {} {\bibfield  {journal} {\bibinfo  {journal} {Soft Matter}\
  }\textbf {\bibinfo {volume} {12}},\ \bibinfo {pages} {358} (\bibinfo {year}
  {2016})}\BibitemShut {NoStop}%
\bibitem [{\citenamefont {Parsaeian}\ and\ \citenamefont
  {Castillo}(2008)}]{parsaeian08}%
  \BibitemOpen
  \bibfield  {author} {\bibinfo {author} {\bibfnamefont {A.}~\bibnamefont
  {Parsaeian}}\ and\ \bibinfo {author} {\bibfnamefont {H.~E.}\ \bibnamefont
  {Castillo}},\ }\href@noop {} {\bibfield  {journal} {\bibinfo  {journal}
  {Phys. Rev. E}\ }\textbf {\bibinfo {volume} {78}},\ \bibinfo {pages}
  {060105(R)} (\bibinfo {year} {2008})}\BibitemShut {NoStop}%
\bibitem [{\citenamefont {Castillo}\ and\ \citenamefont
  {Parsaeian}(2007)}]{castilloNatPhys2007}%
  \BibitemOpen
  \bibfield  {author} {\bibinfo {author} {\bibfnamefont {H.~E.}\ \bibnamefont
  {Castillo}}\ and\ \bibinfo {author} {\bibfnamefont {A.}~\bibnamefont
  {Parsaeian}},\ }\href@noop {} {\bibfield  {journal} {\bibinfo  {journal}
  {Nature Phys.}\ }\textbf {\bibinfo {volume} {3}},\ \bibinfo {pages} {26}
  (\bibinfo {year} {2007})}\BibitemShut {NoStop}%
\bibitem [{\citenamefont {Ruscher}\ and\ \citenamefont
  {Rottler}(2020)}]{RuscherRottlerSoftMat2020}%
  \BibitemOpen
  \bibfield  {author} {\bibinfo {author} {\bibfnamefont {C.}~\bibnamefont
  {Ruscher}}\ and\ \bibinfo {author} {\bibfnamefont {J.}~\bibnamefont
  {Rottler}},\ }\href@noop {} {\bibfield  {journal} {\bibinfo  {journal} {Soft
  Matter}\ }\textbf {\bibinfo {volume} {16}},\ \bibinfo {pages} {8940}
  (\bibinfo {year} {2020})}\BibitemShut {NoStop}%
\bibitem [{\citenamefont {Ruscher}\ and\ \citenamefont
  {Rottler}(2021)}]{RuscherRottlerTribLet2021}%
  \BibitemOpen
  \bibfield  {author} {\bibinfo {author} {\bibfnamefont {C.}~\bibnamefont
  {Ruscher}}\ and\ \bibinfo {author} {\bibfnamefont {J.}~\bibnamefont
  {Rottler}},\ }\href {\doibase 10.1007/s11249-021-01439-5} {\bibfield
  {journal} {\bibinfo  {journal} {Trib.~Lett.}\ }\textbf {\bibinfo {volume}
  {69}},\ \bibinfo {pages} {64} (\bibinfo {year} {2021})}\BibitemShut {NoStop}%
\bibitem [{\citenamefont {Siboni}\ \emph {et~al.}(2015)\citenamefont {Siboni},
  \citenamefont {Raabe},\ and\ \citenamefont
  {Varnik}}]{SiboniRaabeVarnikEPL2015}%
  \BibitemOpen
  \bibfield  {author} {\bibinfo {author} {\bibfnamefont {N.~H.}\ \bibnamefont
  {Siboni}}, \bibinfo {author} {\bibfnamefont {D.}~\bibnamefont {Raabe}}, \
  and\ \bibinfo {author} {\bibfnamefont {F.}~\bibnamefont {Varnik}},\ }\href
  {\doibase 10.1209/0295-5075/111/48004} {\bibfield  {journal} {\bibinfo
  {journal} {Europhys.~Lett.}\ }\textbf {\bibinfo {volume} {111}},\ \bibinfo
  {pages} {48004} (\bibinfo {year} {2015})}\BibitemShut {NoStop}%
\bibitem [{\citenamefont {Shimada}\ \emph {et~al.}(2024)\citenamefont
  {Shimada}, \citenamefont {Shiraishi}, \citenamefont {Mizuno},\ and\
  \citenamefont {Ikeda}}]{Shimada2024}%
  \BibitemOpen
  \bibfield  {author} {\bibinfo {author} {\bibfnamefont {M.}~\bibnamefont
  {Shimada}}, \bibinfo {author} {\bibfnamefont {K.}~\bibnamefont {Shiraishi}},
  \bibinfo {author} {\bibfnamefont {H.}~\bibnamefont {Mizuno}}, \ and\ \bibinfo
  {author} {\bibfnamefont {A.}~\bibnamefont {Ikeda}},\ }\href {\doibase
  10.1039/d3sm01104f} {\bibfield  {journal} {\bibinfo  {journal} {Soft Matter}\
  }\textbf {\bibinfo {volume} {20}},\ \bibinfo {pages} {1583} (\bibinfo {year}
  {2024})}\BibitemShut {NoStop}%
\bibitem [{\citenamefont {Oligschleger}\ and\ \citenamefont
  {Schober}(1999)}]{OligschlegerPRB1999}%
  \BibitemOpen
  \bibfield  {author} {\bibinfo {author} {\bibfnamefont {C.}~\bibnamefont
  {Oligschleger}}\ and\ \bibinfo {author} {\bibfnamefont {H.}~\bibnamefont
  {Schober}},\ }\href@noop {} {\bibfield  {journal} {\bibinfo  {journal}
  {Phys.~Rev. B}\ }\textbf {\bibinfo {volume} {59}},\ \bibinfo {pages} {811}
  (\bibinfo {year} {1999})}\BibitemShut {NoStop}%
\bibitem [{\citenamefont {Parsaeian}\ and\ \citenamefont
  {Castillo}(2009)}]{ParsaeianCastilloPRL2009}%
  \BibitemOpen
  \bibfield  {author} {\bibinfo {author} {\bibfnamefont {A.}~\bibnamefont
  {Parsaeian}}\ and\ \bibinfo {author} {\bibfnamefont {H.~E.}\ \bibnamefont
  {Castillo}},\ }\href@noop {} {\bibfield  {journal} {\bibinfo  {journal}
  {Phys.~Rev.~Lett.}\ }\textbf {\bibinfo {volume} {102}},\ \bibinfo {pages}
  {055704} (\bibinfo {year} {2009})}\BibitemShut {NoStop}%
\bibitem [{\citenamefont {Mavimbela}\ \emph {et~al.}(2019)\citenamefont
  {Mavimbela}, \citenamefont {Parsaeian},\ and\ \citenamefont
  {Castillo}}]{MavimbelaParsaeianCastillo2019}%
  \BibitemOpen
  \bibfield  {author} {\bibinfo {author} {\bibfnamefont {G.~A.}\ \bibnamefont
  {Mavimbela}}, \bibinfo {author} {\bibfnamefont {A.}~\bibnamefont
  {Parsaeian}}, \ and\ \bibinfo {author} {\bibfnamefont {H.~E.}\ \bibnamefont
  {Castillo}},\ }\href@noop {} {\bibfield  {journal} {\bibinfo  {journal} {AIP
  Adv.}\ }\textbf {\bibinfo {volume} {9}},\ \bibinfo {pages} {015210} (\bibinfo
  {year} {2019})}\BibitemShut {NoStop}%
\bibitem [{\citenamefont {Mosayebi}\ \emph {et~al.}(2014)\citenamefont
  {Mosayebi}, \citenamefont {Ilg}, \citenamefont {Widmer-Cooper},\ and\
  \citenamefont {Del~Gado}}]{MosayebiIlgWidmerCooperDelGadoPRL2014}%
  \BibitemOpen
  \bibfield  {author} {\bibinfo {author} {\bibfnamefont {M.}~\bibnamefont
  {Mosayebi}}, \bibinfo {author} {\bibfnamefont {P.}~\bibnamefont {Ilg}},
  \bibinfo {author} {\bibfnamefont {A.}~\bibnamefont {Widmer-Cooper}}, \ and\
  \bibinfo {author} {\bibfnamefont {E.}~\bibnamefont {Del~Gado}},\ }\href@noop
  {} {\bibfield  {journal} {\bibinfo  {journal} {Phys.~Rev.~Lett.}\ }\textbf
  {\bibinfo {volume} {112}},\ \bibinfo {pages} {105503} (\bibinfo {year}
  {2014})}\BibitemShut {NoStop}%
\bibitem [{\citenamefont {Widmer-Cooper}\ \emph {et~al.}(2009)\citenamefont
  {Widmer-Cooper}, \citenamefont {Perry}, \citenamefont {Harrowell},\ and\
  \citenamefont {Reichman}}]{WidmerCooperPerryHarrowellReichmanJCP2009}%
  \BibitemOpen
  \bibfield  {author} {\bibinfo {author} {\bibfnamefont {A.}~\bibnamefont
  {Widmer-Cooper}}, \bibinfo {author} {\bibfnamefont {H.}~\bibnamefont
  {Perry}}, \bibinfo {author} {\bibfnamefont {P.}~\bibnamefont {Harrowell}}, \
  and\ \bibinfo {author} {\bibfnamefont {D.~R.}\ \bibnamefont {Reichman}},\
  }\href@noop {} {\bibfield  {journal} {\bibinfo  {journal} {J.~Chem.~Phys.}\
  }\textbf {\bibinfo {volume} {131}},\ \bibinfo {pages} {194508} (\bibinfo
  {year} {2009})}\BibitemShut {NoStop}%
\bibitem [{\citenamefont {Widmer-Cooper}\ \emph {et~al.}(2008)\citenamefont
  {Widmer-Cooper}, \citenamefont {Perry}, \citenamefont {Harrowell},\ and\
  \citenamefont {Reichman}}]{WidmerCooperPerryHarrowellReichmanNatPhy2008}%
  \BibitemOpen
  \bibfield  {author} {\bibinfo {author} {\bibfnamefont {A.}~\bibnamefont
  {Widmer-Cooper}}, \bibinfo {author} {\bibfnamefont {H.}~\bibnamefont
  {Perry}}, \bibinfo {author} {\bibfnamefont {P.}~\bibnamefont {Harrowell}}, \
  and\ \bibinfo {author} {\bibfnamefont {D.~R.}\ \bibnamefont {Reichman}},\
  }\href@noop {} {\bibfield  {journal} {\bibinfo  {journal} {Nat.~Phys.}\
  }\textbf {\bibinfo {volume} {4}},\ \bibinfo {pages} {711} (\bibinfo {year}
  {2008})}\BibitemShut {NoStop}%
\bibitem [{\citenamefont {Keim}\ and\ \citenamefont
  {Arratia}(2014)}]{KeimEtAlPRL2014}%
  \BibitemOpen
  \bibfield  {author} {\bibinfo {author} {\bibfnamefont {N.~C.}\ \bibnamefont
  {Keim}}\ and\ \bibinfo {author} {\bibfnamefont {P.~E.}\ \bibnamefont
  {Arratia}},\ }\href@noop {} {\bibfield  {journal} {\bibinfo  {journal}
  {Phys.~Rev.~Lett.}\ }\textbf {\bibinfo {volume} {112}},\ \bibinfo {pages}
  {028302} (\bibinfo {year} {2014})}\BibitemShut {NoStop}%
\bibitem [{\citenamefont {Speck}\ and\ \citenamefont
  {Chandler}(2012)}]{SpeckChandlerJCP2012}%
  \BibitemOpen
  \bibfield  {author} {\bibinfo {author} {\bibfnamefont {T.}~\bibnamefont
  {Speck}}\ and\ \bibinfo {author} {\bibfnamefont {D.}~\bibnamefont
  {Chandler}},\ }\href@noop {} {\bibfield  {journal} {\bibinfo  {journal}
  {J.~Chem.~Phys.}\ }\textbf {\bibinfo {volume} {136}},\ \bibinfo {pages}
  {184509} (\bibinfo {year} {2012})}\BibitemShut {NoStop}%
\bibitem [{\citenamefont {Chacko}\ \emph {et~al.}(2021)\citenamefont {Chacko},
  \citenamefont {Landes}, \citenamefont {Biroli}, \citenamefont {Dauchot},
  \citenamefont {Liu},\ and\ \citenamefont
  {Reichman}}]{ChackoEtalReichmanPRL2021}%
  \BibitemOpen
  \bibfield  {author} {\bibinfo {author} {\bibfnamefont {R.~N.}\ \bibnamefont
  {Chacko}}, \bibinfo {author} {\bibfnamefont {F.~P.}\ \bibnamefont {Landes}},
  \bibinfo {author} {\bibfnamefont {G.}~\bibnamefont {Biroli}}, \bibinfo
  {author} {\bibfnamefont {O.}~\bibnamefont {Dauchot}}, \bibinfo {author}
  {\bibfnamefont {A.~J.}\ \bibnamefont {Liu}}, \ and\ \bibinfo {author}
  {\bibfnamefont {D.~R.}\ \bibnamefont {Reichman}},\ }\href {\doibase
  10.1103/PhysRevLett.127.048002} {\bibfield  {journal} {\bibinfo  {journal}
  {Phys.~Rev.~Lett.}\ }\textbf {\bibinfo {volume} {127}},\ \bibinfo {pages}
  {048002} (\bibinfo {year} {2021})}\BibitemShut {NoStop}%
\bibitem [{\citenamefont {Vollmayr-Lee}\ \emph {et~al.}(2016)\citenamefont
  {Vollmayr-Lee}, \citenamefont {Gorman},\ and\ \citenamefont
  {Castillo}}]{KVLCastilloJCP2016}%
  \BibitemOpen
  \bibfield  {author} {\bibinfo {author} {\bibfnamefont {K.}~\bibnamefont
  {Vollmayr-Lee}}, \bibinfo {author} {\bibfnamefont {C.~H.}\ \bibnamefont
  {Gorman}}, \ and\ \bibinfo {author} {\bibfnamefont {H.~E.}\ \bibnamefont
  {Castillo}},\ }\href@noop {} {\bibfield  {journal} {\bibinfo  {journal}
  {J.~Chem.~Phys.}\ }\textbf {\bibinfo {volume} {144}},\ \bibinfo {pages}
  {234510} (\bibinfo {year} {2016})}\BibitemShut {NoStop}%
\bibitem [{\citenamefont {Helfferich}\ \emph {et~al.}(2015)\citenamefont
  {Helfferich}, \citenamefont {Vollmayr-Lee}, \citenamefont {Ziebert},
  \citenamefont {Meyer},\ and\ \citenamefont {Baschnagel}}]{helfferichepl2015}%
  \BibitemOpen
  \bibfield  {author} {\bibinfo {author} {\bibfnamefont {J.}~\bibnamefont
  {Helfferich}}, \bibinfo {author} {\bibfnamefont {K.}~\bibnamefont
  {Vollmayr-Lee}}, \bibinfo {author} {\bibfnamefont {F.}~\bibnamefont
  {Ziebert}}, \bibinfo {author} {\bibfnamefont {H.}~\bibnamefont {Meyer}}, \
  and\ \bibinfo {author} {\bibfnamefont {J.}~\bibnamefont {Baschnagel}},\
  }\href@noop {} {\bibfield  {journal} {\bibinfo  {journal} {Europhys.\ Lett.}\
  }\textbf {\bibinfo {volume} {109}},\ \bibinfo {pages} {36004} (\bibinfo
  {year} {2015})}\BibitemShut {NoStop}%
\bibitem [{\citenamefont {Vollmayr-Lee}\ and\ \citenamefont
  {Zippelius}(2013)}]{KVLZippeliusDefects}%
  \BibitemOpen
  \bibfield  {author} {\bibinfo {author} {\bibfnamefont {K.}~\bibnamefont
  {Vollmayr-Lee}}\ and\ \bibinfo {author} {\bibfnamefont {A.}~\bibnamefont
  {Zippelius}},\ }\href@noop {} {\bibfield  {journal} {\bibinfo  {journal}
  {Phys.~Rev. E}\ }\textbf {\bibinfo {volume} {88}},\ \bibinfo {pages} {052145}
  (\bibinfo {year} {2013})}\BibitemShut {NoStop}%
\bibitem [{\citenamefont {Vollmayr-Lee}\ \emph {et~al.}(2013)\citenamefont
  {Vollmayr-Lee}, \citenamefont {Bjorkquist},\ and\ \citenamefont
  {Chambers}}]{KVLPRL2013}%
  \BibitemOpen
  \bibfield  {author} {\bibinfo {author} {\bibfnamefont {K.}~\bibnamefont
  {Vollmayr-Lee}}, \bibinfo {author} {\bibfnamefont {R.}~\bibnamefont
  {Bjorkquist}}, \ and\ \bibinfo {author} {\bibfnamefont {L.~M.}\ \bibnamefont
  {Chambers}},\ }\href@noop {} {\bibfield  {journal} {\bibinfo  {journal}
  {Phys.~Rev.~Lett.}\ }\textbf {\bibinfo {volume} {110}},\ \bibinfo {pages}
  {017801} (\bibinfo {year} {2013})}\BibitemShut {NoStop}%
\bibitem [{\citenamefont {Vogel}\ and\ \citenamefont
  {Glotzer}(2004{\natexlab{a}})}]{Vogelpre2004}%
  \BibitemOpen
  \bibfield  {author} {\bibinfo {author} {\bibfnamefont {M.}~\bibnamefont
  {Vogel}}\ and\ \bibinfo {author} {\bibfnamefont {S.~C.}\ \bibnamefont
  {Glotzer}},\ }\href@noop {} {\bibfield  {journal} {\bibinfo  {journal}
  {Phys.~Rev.~E}\ }\textbf {\bibinfo {volume} {70}},\ \bibinfo {pages} {061504}
  (\bibinfo {year} {2004}{\natexlab{a}})}\BibitemShut {NoStop}%
\bibitem [{\citenamefont {Vogel}\ and\ \citenamefont
  {Glotzer}(2004{\natexlab{b}})}]{Vogelprl2004}%
  \BibitemOpen
  \bibfield  {author} {\bibinfo {author} {\bibfnamefont {M.}~\bibnamefont
  {Vogel}}\ and\ \bibinfo {author} {\bibfnamefont {S.~C.}\ \bibnamefont
  {Glotzer}},\ }\href@noop {} {\bibfield  {journal} {\bibinfo  {journal}
  {Phys.~Rev.~Lett.}\ }\textbf {\bibinfo {volume} {92}},\ \bibinfo {pages}
  {255901} (\bibinfo {year} {2004}{\natexlab{b}})}\BibitemShut {NoStop}%
\bibitem [{\citenamefont {Shen}\ \emph {et~al.}(2026)\citenamefont {Shen},
  \citenamefont {Yang}, \citenamefont {Cornet}, \citenamefont {Pineda},
  \citenamefont {Martens}, \citenamefont {Chushkin}, \citenamefont {Zontone},
  \citenamefont {Festi}, \citenamefont {Ronca}, \citenamefont {Neuber},
  \citenamefont {Frey}, \citenamefont {Busch}, \citenamefont {Cammarata},
  \citenamefont {di~Michiel}, \citenamefont {Vaughan}, \citenamefont {Sprung},\
  and\ \citenamefont {Ruta}}]{ShenEtalRuta2026}%
  \BibitemOpen
  \bibfield  {author} {\bibinfo {author} {\bibfnamefont {J.}~\bibnamefont
  {Shen}}, \bibinfo {author} {\bibfnamefont {F.}~\bibnamefont {Yang}}, \bibinfo
  {author} {\bibfnamefont {A.}~\bibnamefont {Cornet}}, \bibinfo {author}
  {\bibfnamefont {E.}~\bibnamefont {Pineda}}, \bibinfo {author} {\bibfnamefont
  {K.}~\bibnamefont {Martens}}, \bibinfo {author} {\bibfnamefont
  {Y.}~\bibnamefont {Chushkin}}, \bibinfo {author} {\bibfnamefont
  {F.}~\bibnamefont {Zontone}}, \bibinfo {author} {\bibfnamefont
  {I.}~\bibnamefont {Festi}}, \bibinfo {author} {\bibfnamefont
  {A.}~\bibnamefont {Ronca}}, \bibinfo {author} {\bibfnamefont
  {N.}~\bibnamefont {Neuber}}, \bibinfo {author} {\bibfnamefont
  {M.}~\bibnamefont {Frey}}, \bibinfo {author} {\bibfnamefont {R.}~\bibnamefont
  {Busch}}, \bibinfo {author} {\bibfnamefont {M.}~\bibnamefont {Cammarata}},
  \bibinfo {author} {\bibfnamefont {M.}~\bibnamefont {di~Michiel}}, \bibinfo
  {author} {\bibfnamefont {G.}~\bibnamefont {Vaughan}}, \bibinfo {author}
  {\bibfnamefont {M.}~\bibnamefont {Sprung}}, \ and\ \bibinfo {author}
  {\bibfnamefont {B.}~\bibnamefont {Ruta}},\ }\href {\doibase
  10.1038/s41567-026-03228-0} {\bibfield  {journal} {\bibinfo  {journal}
  {Nat.~Phys.}\ }\textbf {\bibinfo {volume} {22}} (\bibinfo {year} {2026}),\
  10.1038/s41567-026-03228-0}\BibitemShut {NoStop}%
\bibitem [{\citenamefont {Ruta}\ \emph {et~al.}(2013)\citenamefont {Ruta},
  \citenamefont {Baldi}, \citenamefont {Monaco},\ and\ \citenamefont
  {Chushkin}}]{ruta2013}%
  \BibitemOpen
  \bibfield  {author} {\bibinfo {author} {\bibfnamefont {B.}~\bibnamefont
  {Ruta}}, \bibinfo {author} {\bibfnamefont {G.}~\bibnamefont {Baldi}},
  \bibinfo {author} {\bibfnamefont {G.}~\bibnamefont {Monaco}}, \ and\ \bibinfo
  {author} {\bibfnamefont {Y.}~\bibnamefont {Chushkin}},\ }\href@noop {}
  {\bibfield  {journal} {\bibinfo  {journal} {J.\ Chem.\ Phys.}\ }\textbf
  {\bibinfo {volume} {138}},\ \bibinfo {pages} {054508} (\bibinfo {year}
  {2013})}\BibitemShut {NoStop}%
\bibitem [{\citenamefont {Kluge}\ and\ \citenamefont
  {Schober}(2004)}]{KlugeSchoberPRB2004}%
  \BibitemOpen
  \bibfield  {author} {\bibinfo {author} {\bibfnamefont {M.}~\bibnamefont
  {Kluge}}\ and\ \bibinfo {author} {\bibfnamefont {H.}~\bibnamefont
  {Schober}},\ }\href@noop {} {\bibfield  {journal} {\bibinfo  {journal}
  {Phys.~Rev. B}\ }\textbf {\bibinfo {volume} {70}},\ \bibinfo {pages} {224209}
  (\bibinfo {year} {2004})}\BibitemShut {NoStop}%
\bibitem [{\citenamefont {Teichler}(1997)}]{TeichlerDefectDiffForum1997}%
  \BibitemOpen
  \bibfield  {author} {\bibinfo {author} {\bibfnamefont {H.}~\bibnamefont
  {Teichler}},\ }\href@noop {} {\bibfield  {journal} {\bibinfo  {journal}
  {Defect Diffus.~Forum}\ }\textbf {\bibinfo {volume} {143}},\ \bibinfo {pages}
  {717} (\bibinfo {year} {1997})},\ \bibinfo {note} {international Conference
  on Diffusion in Materials (DIMAT 96), Nordkirchen, Germany, Aug 05-09,
  1996}\BibitemShut {NoStop}%
\bibitem [{\citenamefont {Warren}\ and\ \citenamefont
  {Rottler}(2009)}]{WarrenRottlerEPL2009}%
  \BibitemOpen
  \bibfield  {author} {\bibinfo {author} {\bibfnamefont {M.}~\bibnamefont
  {Warren}}\ and\ \bibinfo {author} {\bibfnamefont {J.}~\bibnamefont
  {Rottler}},\ }\href@noop {} {\bibfield  {journal} {\bibinfo  {journal}
  {Europhys.~Lett.}\ }\textbf {\bibinfo {volume} {88}},\ \bibinfo {pages}
  {58005} (\bibinfo {year} {2009})}\BibitemShut {NoStop}%
\bibitem [{\citenamefont {Warren}\ and\ \citenamefont
  {Rottler}(2010)}]{WarrenRottlerPRL2010}%
  \BibitemOpen
  \bibfield  {author} {\bibinfo {author} {\bibfnamefont {M.}~\bibnamefont
  {Warren}}\ and\ \bibinfo {author} {\bibfnamefont {J.}~\bibnamefont
  {Rottler}},\ }\href@noop {} {\bibfield  {journal} {\bibinfo  {journal}
  {Phys.~Rev.~Lett.}\ }\textbf {\bibinfo {volume} {104}},\ \bibinfo {pages}
  {205501} (\bibinfo {year} {2010})}\BibitemShut {NoStop}%
\bibitem [{\citenamefont {Smessaert}\ and\ \citenamefont
  {Rottler}(2013)}]{SmessaertRottlerPRE2013}%
  \BibitemOpen
  \bibfield  {author} {\bibinfo {author} {\bibfnamefont {A.}~\bibnamefont
  {Smessaert}}\ and\ \bibinfo {author} {\bibfnamefont {J.}~\bibnamefont
  {Rottler}},\ }\href@noop {} {\bibfield  {journal} {\bibinfo  {journal}
  {Phys.~Rev. E}\ }\textbf {\bibinfo {volume} {88}},\ \bibinfo {pages} {022314}
  (\bibinfo {year} {2013})}\BibitemShut {NoStop}%
\bibitem [{\citenamefont {Helfferich}\ \emph
  {et~al.}(2014{\natexlab{a}})\citenamefont {Helfferich}, \citenamefont
  {Ziebert}, \citenamefont {Frey}, \citenamefont {Meyer}, \citenamefont
  {Farago}, \citenamefont {Blumen},\ and\ \citenamefont
  {Baschnagel}}]{HelfferichEtAlPRE89partI}%
  \BibitemOpen
  \bibfield  {author} {\bibinfo {author} {\bibfnamefont {J.}~\bibnamefont
  {Helfferich}}, \bibinfo {author} {\bibfnamefont {F.}~\bibnamefont {Ziebert}},
  \bibinfo {author} {\bibfnamefont {S.}~\bibnamefont {Frey}}, \bibinfo {author}
  {\bibfnamefont {H.}~\bibnamefont {Meyer}}, \bibinfo {author} {\bibfnamefont
  {J.}~\bibnamefont {Farago}}, \bibinfo {author} {\bibfnamefont
  {A.}~\bibnamefont {Blumen}}, \ and\ \bibinfo {author} {\bibfnamefont
  {J.}~\bibnamefont {Baschnagel}},\ }\href {\doibase
  10.1103/PhysRevE.89.042603} {\bibfield  {journal} {\bibinfo  {journal}
  {Phys.~Rev. E}\ }\textbf {\bibinfo {volume} {89}},\ \bibinfo {pages} {042603}
  (\bibinfo {year} {2014}{\natexlab{a}})}\BibitemShut {NoStop}%
\bibitem [{\citenamefont {Helfferich}\ \emph
  {et~al.}(2014{\natexlab{b}})\citenamefont {Helfferich}, \citenamefont
  {Ziebert}, \citenamefont {Frey}, \citenamefont {Meyer}, \citenamefont
  {Farago}, \citenamefont {Blumen},\ and\ \citenamefont
  {Baschnagel}}]{HelfferichEtAlPRE89partII}%
  \BibitemOpen
  \bibfield  {author} {\bibinfo {author} {\bibfnamefont {J.}~\bibnamefont
  {Helfferich}}, \bibinfo {author} {\bibfnamefont {F.}~\bibnamefont {Ziebert}},
  \bibinfo {author} {\bibfnamefont {S.}~\bibnamefont {Frey}}, \bibinfo {author}
  {\bibfnamefont {H.}~\bibnamefont {Meyer}}, \bibinfo {author} {\bibfnamefont
  {J.}~\bibnamefont {Farago}}, \bibinfo {author} {\bibfnamefont
  {A.}~\bibnamefont {Blumen}}, \ and\ \bibinfo {author} {\bibfnamefont
  {J.}~\bibnamefont {Baschnagel}},\ }\href@noop {} {\bibfield  {journal}
  {\bibinfo  {journal} {Phys.~Rev. E}\ }\textbf {\bibinfo {volume} {89}},\
  \bibinfo {pages} {042604} (\bibinfo {year} {2014}{\natexlab{b}})}\BibitemShut
  {NoStop}%
\bibitem [{\citenamefont {Helfferich}(2014)}]{HelfferichEPJE2014}%
  \BibitemOpen
  \bibfield  {author} {\bibinfo {author} {\bibfnamefont {J.}~\bibnamefont
  {Helfferich}},\ }\href@noop {} {\bibfield  {journal} {\bibinfo  {journal}
  {Eur.~Phys.~J. E}\ }\textbf {\bibinfo {volume} {37}},\ \bibinfo {pages} {73}
  (\bibinfo {year} {2014})}\BibitemShut {NoStop}%
\bibitem [{\citenamefont {Colombo}\ \emph {et~al.}(2013)\citenamefont
  {Colombo}, \citenamefont {Widmer-Cooper},\ and\ \citenamefont
  {Del~Gado}}]{ColomboWidmerCooperDelGadoPRL2013}%
  \BibitemOpen
  \bibfield  {author} {\bibinfo {author} {\bibfnamefont {J.}~\bibnamefont
  {Colombo}}, \bibinfo {author} {\bibfnamefont {A.}~\bibnamefont
  {Widmer-Cooper}}, \ and\ \bibinfo {author} {\bibfnamefont {E.}~\bibnamefont
  {Del~Gado}},\ }\href@noop {} {\bibfield  {journal} {\bibinfo  {journal}
  {Phys.~Rev.~Lett.}\ }\textbf {\bibinfo {volume} {110}},\ \bibinfo {pages}
  {198301} (\bibinfo {year} {2013})}\BibitemShut {NoStop}%
\bibitem [{\citenamefont {Mandal}\ and\ \citenamefont
  {Sollich}(2020)}]{MandalSollichPRL2020}%
  \BibitemOpen
  \bibfield  {author} {\bibinfo {author} {\bibfnamefont {R.}~\bibnamefont
  {Mandal}}\ and\ \bibinfo {author} {\bibfnamefont {P.}~\bibnamefont
  {Sollich}},\ }\href {\doibase 10.1103/PhysRevLett.125.218001} {\bibfield
  {journal} {\bibinfo  {journal} {Phys.~Rev.~Lett.}\ }\textbf {\bibinfo
  {volume} {125}},\ \bibinfo {pages} {218001} (\bibinfo {year}
  {2020})}\BibitemShut {NoStop}%
\bibitem [{\citenamefont {Mandal}\ \emph {et~al.}(2020)\citenamefont {Mandal},
  \citenamefont {Bhuyan}, \citenamefont {Chaudhuri}, \citenamefont {Dasgupta},\
  and\ \citenamefont {Rao}}]{MandalEtAlNatCom2020}%
  \BibitemOpen
  \bibfield  {author} {\bibinfo {author} {\bibfnamefont {R.}~\bibnamefont
  {Mandal}}, \bibinfo {author} {\bibfnamefont {P.~J.}\ \bibnamefont {Bhuyan}},
  \bibinfo {author} {\bibfnamefont {P.}~\bibnamefont {Chaudhuri}}, \bibinfo
  {author} {\bibfnamefont {C.}~\bibnamefont {Dasgupta}}, \ and\ \bibinfo
  {author} {\bibfnamefont {M.}~\bibnamefont {Rao}},\ }\href@noop {} {\bibfield
  {journal} {\bibinfo  {journal} {Nat.~Commun.}\ }\textbf {\bibinfo {volume}
  {11}},\ \bibinfo {pages} {2581} (\bibinfo {year} {2020})}\BibitemShut
  {NoStop}%
\bibitem [{\citenamefont {Reichhardt}\ and\ \citenamefont
  {Reichhardt}(2018)}]{ReichhardtReichhardtNewJPhys2018}%
  \BibitemOpen
  \bibfield  {author} {\bibinfo {author} {\bibfnamefont {C.~J.~O.}\
  \bibnamefont {Reichhardt}}\ and\ \bibinfo {author} {\bibfnamefont
  {C.}~\bibnamefont {Reichhardt}},\ }\href@noop {} {\bibfield  {journal}
  {\bibinfo  {journal} {New J.~Phys.}\ }\textbf {\bibinfo {volume} {20}},\
  \bibinfo {pages} {025002} (\bibinfo {year} {2018})}\BibitemShut {NoStop}%
\bibitem [{\citenamefont {Mandal}\ \emph {et~al.}(2025)\citenamefont {Mandal},
  \citenamefont {Ghadai}, \citenamefont {Mandal},\ and\ \citenamefont
  {Majumdar}}]{MandalEtAlSoftMat2025}%
  \BibitemOpen
  \bibfield  {author} {\bibinfo {author} {\bibfnamefont {M.}~\bibnamefont
  {Mandal}}, \bibinfo {author} {\bibfnamefont {A.}~\bibnamefont {Ghadai}},
  \bibinfo {author} {\bibfnamefont {R.}~\bibnamefont {Mandal}}, \ and\ \bibinfo
  {author} {\bibfnamefont {S.}~\bibnamefont {Majumdar}},\ }\href {\doibase
  10.1039/d4sm01514b} {\bibfield  {journal} {\bibinfo  {journal} {Soft Matter}\
  }\textbf {\bibinfo {volume} {21}},\ \bibinfo {pages} {2958} (\bibinfo {year}
  {2025})}\BibitemShut {NoStop}%
\bibitem [{\citenamefont {Brown}\ \emph {et~al.}(2016)\citenamefont {Brown},
  \citenamefont {Iwanicki}, \citenamefont {Gratale}, \citenamefont {Ma},
  \citenamefont {Yodh},\ and\ \citenamefont
  {Habdas}}]{BrownEtAlYodhHabdasEPL2016}%
  \BibitemOpen
  \bibfield  {author} {\bibinfo {author} {\bibfnamefont {Z.}~\bibnamefont
  {Brown}}, \bibinfo {author} {\bibfnamefont {M.~J.}\ \bibnamefont {Iwanicki}},
  \bibinfo {author} {\bibfnamefont {M.~D.}\ \bibnamefont {Gratale}}, \bibinfo
  {author} {\bibfnamefont {X.}~\bibnamefont {Ma}}, \bibinfo {author}
  {\bibfnamefont {A.~G.}\ \bibnamefont {Yodh}}, \ and\ \bibinfo {author}
  {\bibfnamefont {P.}~\bibnamefont {Habdas}},\ }\href@noop {} {\bibfield
  {journal} {\bibinfo  {journal} {Europhys.~Lett.}\ }\textbf {\bibinfo {volume}
  {115}},\ \bibinfo {pages} {68003} (\bibinfo {year} {2016})}\BibitemShut
  {NoStop}%
\bibitem [{\citenamefont {Zhang}\ \emph {et~al.}(2011)\citenamefont {Zhang},
  \citenamefont {Yunker}, \citenamefont {Habdas},\ and\ \citenamefont
  {Yodh}}]{ZhangYunkerHabdasYodhPRL2011}%
  \BibitemOpen
  \bibfield  {author} {\bibinfo {author} {\bibfnamefont {Z.}~\bibnamefont
  {Zhang}}, \bibinfo {author} {\bibfnamefont {P.~J.}\ \bibnamefont {Yunker}},
  \bibinfo {author} {\bibfnamefont {P.}~\bibnamefont {Habdas}}, \ and\ \bibinfo
  {author} {\bibfnamefont {A.~G.}\ \bibnamefont {Yodh}},\ }\href@noop {}
  {\bibfield  {journal} {\bibinfo  {journal} {Phys.~Rev.~Lett.}\ }\textbf
  {\bibinfo {volume} {107}},\ \bibinfo {pages} {208303} (\bibinfo {year}
  {2011})}\BibitemShut {NoStop}%
\bibitem [{\citenamefont {Mishra}\ \emph
  {et~al.}(2019{\natexlab{a}})\citenamefont {Mishra}, \citenamefont {Ma},
  \citenamefont {Habdas}, \citenamefont {Aptowicz},\ and\ \citenamefont
  {Yodh}}]{MishraEtAlYodhPRE2019}%
  \BibitemOpen
  \bibfield  {author} {\bibinfo {author} {\bibfnamefont {C.~K.}\ \bibnamefont
  {Mishra}}, \bibinfo {author} {\bibfnamefont {X.}~\bibnamefont {Ma}}, \bibinfo
  {author} {\bibfnamefont {P.}~\bibnamefont {Habdas}}, \bibinfo {author}
  {\bibfnamefont {K.~B.}\ \bibnamefont {Aptowicz}}, \ and\ \bibinfo {author}
  {\bibfnamefont {A.~G.}\ \bibnamefont {Yodh}},\ }\href@noop {} {\bibfield
  {journal} {\bibinfo  {journal} {Phys.~Rev. E}\ }\textbf {\bibinfo {volume}
  {100}},\ \bibinfo {pages} {020603} (\bibinfo {year}
  {2019}{\natexlab{a}})}\BibitemShut {NoStop}%
\bibitem [{\citenamefont {Mishra}\ \emph
  {et~al.}(2019{\natexlab{b}})\citenamefont {Mishra}, \citenamefont {Habdas},\
  and\ \citenamefont {Yodh}}]{MishraEtAlYodhJPCB2019}%
  \BibitemOpen
  \bibfield  {author} {\bibinfo {author} {\bibfnamefont {C.~K.}\ \bibnamefont
  {Mishra}}, \bibinfo {author} {\bibfnamefont {P.}~\bibnamefont {Habdas}}, \
  and\ \bibinfo {author} {\bibfnamefont {A.~G.}\ \bibnamefont {Yodh}},\
  }\href@noop {} {\bibfield  {journal} {\bibinfo  {journal} {J.~Phys.~Chem. B}\
  }\textbf {\bibinfo {volume} {123}},\ \bibinfo {pages} {5181} (\bibinfo {year}
  {2019}{\natexlab{b}})}\BibitemShut {NoStop}%
\bibitem [{\citenamefont {Latka}\ \emph {et~al.}(2009)\citenamefont {Latka},
  \citenamefont {Han}, \citenamefont {Alsayed}, \citenamefont {Schofield},
  \citenamefont {Yodh},\ and\ \citenamefont
  {Habdas}}]{LatkaEtAlYodhHabdasEPL2009}%
  \BibitemOpen
  \bibfield  {author} {\bibinfo {author} {\bibfnamefont {A.}~\bibnamefont
  {Latka}}, \bibinfo {author} {\bibfnamefont {Y.}~\bibnamefont {Han}}, \bibinfo
  {author} {\bibfnamefont {A.~M.}\ \bibnamefont {Alsayed}}, \bibinfo {author}
  {\bibfnamefont {A.~B.}\ \bibnamefont {Schofield}}, \bibinfo {author}
  {\bibfnamefont {A.~G.}\ \bibnamefont {Yodh}}, \ and\ \bibinfo {author}
  {\bibfnamefont {P.}~\bibnamefont {Habdas}},\ }\href@noop {} {\bibfield
  {journal} {\bibinfo  {journal} {Europhys.~Lett.}\ }\textbf {\bibinfo {volume}
  {86}},\ \bibinfo {pages} {58001} (\bibinfo {year} {2009})}\BibitemShut
  {NoStop}%
\bibitem [{\citenamefont {Yunker}\ \emph {et~al.}(2014)\citenamefont {Yunker},
  \citenamefont {Chen}, \citenamefont {Gratale}, \citenamefont {Lohr},
  \citenamefont {Still},\ and\ \citenamefont
  {Yodh}}]{YunkerEtAlYodhRepProgPhys2014}%
  \BibitemOpen
  \bibfield  {author} {\bibinfo {author} {\bibfnamefont {P.~J.}\ \bibnamefont
  {Yunker}}, \bibinfo {author} {\bibfnamefont {K.}~\bibnamefont {Chen}},
  \bibinfo {author} {\bibfnamefont {M.~D.}\ \bibnamefont {Gratale}}, \bibinfo
  {author} {\bibfnamefont {M.~A.}\ \bibnamefont {Lohr}}, \bibinfo {author}
  {\bibfnamefont {T.}~\bibnamefont {Still}}, \ and\ \bibinfo {author}
  {\bibfnamefont {A.~G.}\ \bibnamefont {Yodh}},\ }\href@noop {} {\bibfield
  {journal} {\bibinfo  {journal} {Rep.~Prog.~Phys.}\ }\textbf {\bibinfo
  {volume} {77}},\ \bibinfo {pages} {056601} (\bibinfo {year}
  {2014})}\BibitemShut {NoStop}%
\bibitem [{\citenamefont {Weeks}\ and\ \citenamefont
  {Weitz}(2002)}]{WeeksWeitzPRL2002}%
  \BibitemOpen
  \bibfield  {author} {\bibinfo {author} {\bibfnamefont {E.}~\bibnamefont
  {Weeks}}\ and\ \bibinfo {author} {\bibfnamefont {D.}~\bibnamefont {Weitz}},\
  }\href@noop {} {\bibfield  {journal} {\bibinfo  {journal} {Phys.~Rev.~Lett.}\
  }\textbf {\bibinfo {volume} {89}},\ \bibinfo {pages} {095704} (\bibinfo
  {year} {2002})}\BibitemShut {NoStop}%
\bibitem [{\citenamefont {Chen}\ \emph {et~al.}(2010)\citenamefont {Chen},
  \citenamefont {Semwogerere}, \citenamefont {Sato}, \citenamefont
  {Breedveld},\ and\ \citenamefont {Weeks}}]{ChenEtAlWeeksPRE2010}%
  \BibitemOpen
  \bibfield  {author} {\bibinfo {author} {\bibfnamefont {D.}~\bibnamefont
  {Chen}}, \bibinfo {author} {\bibfnamefont {D.}~\bibnamefont {Semwogerere}},
  \bibinfo {author} {\bibfnamefont {J.}~\bibnamefont {Sato}}, \bibinfo {author}
  {\bibfnamefont {V.}~\bibnamefont {Breedveld}}, \ and\ \bibinfo {author}
  {\bibfnamefont {E.~R.}\ \bibnamefont {Weeks}},\ }\href@noop {} {\bibfield
  {journal} {\bibinfo  {journal} {Phys.~Rev. E}\ }\textbf {\bibinfo {volume}
  {81}},\ \bibinfo {pages} {011403} (\bibinfo {year} {2010})}\BibitemShut
  {NoStop}%
\bibitem [{\citenamefont {Narumi}\ \emph {et~al.}(2011)\citenamefont {Narumi},
  \citenamefont {Franklin}, \citenamefont {Desmond}, \citenamefont {Tokuyama},\
  and\ \citenamefont {Weeks}}]{NarumiEtAlWeeksSoftMat2011}%
  \BibitemOpen
  \bibfield  {author} {\bibinfo {author} {\bibfnamefont {T.}~\bibnamefont
  {Narumi}}, \bibinfo {author} {\bibfnamefont {S.~V.}\ \bibnamefont
  {Franklin}}, \bibinfo {author} {\bibfnamefont {K.~W.}\ \bibnamefont
  {Desmond}}, \bibinfo {author} {\bibfnamefont {M.}~\bibnamefont {Tokuyama}}, \
  and\ \bibinfo {author} {\bibfnamefont {E.~R.}\ \bibnamefont {Weeks}},\
  }\href@noop {} {\bibfield  {journal} {\bibinfo  {journal} {Soft Matter}\
  }\textbf {\bibinfo {volume} {7}},\ \bibinfo {pages} {1472} (\bibinfo {year}
  {2011})}\BibitemShut {NoStop}%
\bibitem [{\citenamefont {Weeks}\ \emph {et~al.}(2000)\citenamefont {Weeks},
  \citenamefont {Crocker}, \citenamefont {Levitt}, \citenamefont {Schofield},\
  and\ \citenamefont {Weitz}}]{WeeksEtAlScience2000}%
  \BibitemOpen
  \bibfield  {author} {\bibinfo {author} {\bibfnamefont {E.}~\bibnamefont
  {Weeks}}, \bibinfo {author} {\bibfnamefont {J.}~\bibnamefont {Crocker}},
  \bibinfo {author} {\bibfnamefont {A.}~\bibnamefont {Levitt}}, \bibinfo
  {author} {\bibfnamefont {A.}~\bibnamefont {Schofield}}, \ and\ \bibinfo
  {author} {\bibfnamefont {D.}~\bibnamefont {Weitz}},\ }\href@noop {}
  {\bibfield  {journal} {\bibinfo  {journal} {Science}\ }\textbf {\bibinfo
  {volume} {287}},\ \bibinfo {pages} {627} (\bibinfo {year}
  {2000})}\BibitemShut {NoStop}%
\bibitem [{\citenamefont {Avila}\ \emph {et~al.}(2016)\citenamefont {Avila},
  \citenamefont {Castillo}, \citenamefont {Vollmayr-Lee},\ and\ \citenamefont
  {Zippelius}}]{AvilaSoftMat2016}%
  \BibitemOpen
  \bibfield  {author} {\bibinfo {author} {\bibfnamefont {K.~E.}\ \bibnamefont
  {Avila}}, \bibinfo {author} {\bibfnamefont {H.~E.}\ \bibnamefont {Castillo}},
  \bibinfo {author} {\bibfnamefont {K.}~\bibnamefont {Vollmayr-Lee}}, \ and\
  \bibinfo {author} {\bibfnamefont {A.}~\bibnamefont {Zippelius}},\ }\href@noop
  {} {\bibfield  {journal} {\bibinfo  {journal} {Soft Matter}\ }\textbf
  {\bibinfo {volume} {12}},\ \bibinfo {pages} {5461} (\bibinfo {year}
  {2016})}\BibitemShut {NoStop}%
\bibitem [{\citenamefont {Dauchot}\ \emph {et~al.}(2005)\citenamefont
  {Dauchot}, \citenamefont {Marty},\ and\ \citenamefont
  {Biroli}}]{DauchotMartyBiroliPRL2005}%
  \BibitemOpen
  \bibfield  {author} {\bibinfo {author} {\bibfnamefont {O.}~\bibnamefont
  {Dauchot}}, \bibinfo {author} {\bibfnamefont {G.}~\bibnamefont {Marty}}, \
  and\ \bibinfo {author} {\bibfnamefont {G.}~\bibnamefont {Biroli}},\
  }\href@noop {} {\bibfield  {journal} {\bibinfo  {journal} {Phys.~Rev.~Lett.}\
  }\textbf {\bibinfo {volume} {95}},\ \bibinfo {pages} {265701} (\bibinfo
  {year} {2005})}\BibitemShut {NoStop}%
\bibitem [{\citenamefont {Lechenault}\ \emph {et~al.}(2008)\citenamefont
  {Lechenault}, \citenamefont {Dauchot}, \citenamefont {Biroli},\ and\
  \citenamefont {Bouchaud}}]{LechenaultDauchotEtAlEPL2008}%
  \BibitemOpen
  \bibfield  {author} {\bibinfo {author} {\bibfnamefont {F.}~\bibnamefont
  {Lechenault}}, \bibinfo {author} {\bibfnamefont {O.}~\bibnamefont {Dauchot}},
  \bibinfo {author} {\bibfnamefont {G.}~\bibnamefont {Biroli}}, \ and\ \bibinfo
  {author} {\bibfnamefont {J.~P.}\ \bibnamefont {Bouchaud}},\ }\href@noop {}
  {\bibfield  {journal} {\bibinfo  {journal} {Europhys.~Lett.}\ }\textbf
  {\bibinfo {volume} {83}},\ \bibinfo {pages} {46003} (\bibinfo {year}
  {2008})}\BibitemShut {NoStop}%
\bibitem [{\citenamefont {Brito}\ \emph {et~al.}(2010)\citenamefont {Brito},
  \citenamefont {Dauchot}, \citenamefont {Biroli},\ and\ \citenamefont
  {Bouchaud}}]{BritoEtAlSoftMat2010}%
  \BibitemOpen
  \bibfield  {author} {\bibinfo {author} {\bibfnamefont {C.}~\bibnamefont
  {Brito}}, \bibinfo {author} {\bibfnamefont {O.}~\bibnamefont {Dauchot}},
  \bibinfo {author} {\bibfnamefont {G.}~\bibnamefont {Biroli}}, \ and\ \bibinfo
  {author} {\bibfnamefont {J.-P.}\ \bibnamefont {Bouchaud}},\ }\href@noop {}
  {\bibfield  {journal} {\bibinfo  {journal} {Soft Matter}\ }\textbf {\bibinfo
  {volume} {6}},\ \bibinfo {pages} {3013} (\bibinfo {year} {2010})}\BibitemShut
  {NoStop}%
\bibitem [{\citenamefont {Stanifer}\ and\ \citenamefont
  {Manning}(2022)}]{StaniferManningSoftMatter2022}%
  \BibitemOpen
  \bibfield  {author} {\bibinfo {author} {\bibfnamefont {E.}~\bibnamefont
  {Stanifer}}\ and\ \bibinfo {author} {\bibfnamefont {M.~L.}\ \bibnamefont
  {Manning}},\ }\href {\doibase 10.1039/d1sm01451j} {\bibfield  {journal}
  {\bibinfo  {journal} {Soft Matter}\ }\textbf {\bibinfo {volume} {18}},\
  \bibinfo {pages} {2394} (\bibinfo {year} {2022})}\BibitemShut {NoStop}%
\bibitem [{\citenamefont {Ridout}\ \emph {et~al.}(2022)\citenamefont {Ridout},
  \citenamefont {Rocks},\ and\ \citenamefont {Liu}}]{RidoutRockLiuPNAS2022}%
  \BibitemOpen
  \bibfield  {author} {\bibinfo {author} {\bibfnamefont {S.~A.}\ \bibnamefont
  {Ridout}}, \bibinfo {author} {\bibfnamefont {J.~W.}\ \bibnamefont {Rocks}}, \
  and\ \bibinfo {author} {\bibfnamefont {A.~J.}\ \bibnamefont {Liu}},\
  }\href@noop {} {\bibfield  {journal} {\bibinfo  {journal}
  {Proc.~Nat.~Acad.~Sci.~U.S.A.}\ }\textbf {\bibinfo {volume} {119}},\ \bibinfo
  {pages} {e2119006119} (\bibinfo {year} {2022})}\BibitemShut {NoStop}%
\bibitem [{\citenamefont {Heussinger}\ \emph {et~al.}(2010)\citenamefont
  {Heussinger}, \citenamefont {Chaudhuri},\ and\ \citenamefont
  {Barrat}}]{HeussingerChaudhuriBarratSoftMat2010}%
  \BibitemOpen
  \bibfield  {author} {\bibinfo {author} {\bibfnamefont {C.}~\bibnamefont
  {Heussinger}}, \bibinfo {author} {\bibfnamefont {P.}~\bibnamefont
  {Chaudhuri}}, \ and\ \bibinfo {author} {\bibfnamefont {J.-L.}\ \bibnamefont
  {Barrat}},\ }\href@noop {} {\bibfield  {journal} {\bibinfo  {journal} {Soft
  Matter}\ }\textbf {\bibinfo {volume} {6}},\ \bibinfo {pages} {3050} (\bibinfo
  {year} {2010})}\BibitemShut {NoStop}%
\bibitem [{\citenamefont {Gebremichael}\ \emph
  {et~al.}(2004{\natexlab{a}})\citenamefont {Gebremichael}, \citenamefont
  {Vogel},\ and\ \citenamefont {Glotzer}}]{GebremichaelVogelGlotzerMolSim2004}%
  \BibitemOpen
  \bibfield  {author} {\bibinfo {author} {\bibfnamefont {Y.}~\bibnamefont
  {Gebremichael}}, \bibinfo {author} {\bibfnamefont {M.}~\bibnamefont {Vogel}},
  \ and\ \bibinfo {author} {\bibfnamefont {S.}~\bibnamefont {Glotzer}},\
  }\href@noop {} {\bibfield  {journal} {\bibinfo  {journal} {Mol.~Simul.}\
  }\textbf {\bibinfo {volume} {30}},\ \bibinfo {pages} {281} (\bibinfo {year}
  {2004}{\natexlab{a}})}\BibitemShut {NoStop}%
\bibitem [{\citenamefont {Gebremichael}\ \emph
  {et~al.}(2004{\natexlab{b}})\citenamefont {Gebremichael}, \citenamefont
  {Vogel},\ and\ \citenamefont {Glotzer}}]{GebremichaelVogelGlotzerJCP2004}%
  \BibitemOpen
  \bibfield  {author} {\bibinfo {author} {\bibfnamefont {Y.}~\bibnamefont
  {Gebremichael}}, \bibinfo {author} {\bibfnamefont {M.}~\bibnamefont {Vogel}},
  \ and\ \bibinfo {author} {\bibfnamefont {S.}~\bibnamefont {Glotzer}},\
  }\href@noop {} {\bibfield  {journal} {\bibinfo  {journal} {J.~Chem.~Phys.}\
  }\textbf {\bibinfo {volume} {120}},\ \bibinfo {pages} {4415} (\bibinfo {year}
  {2004}{\natexlab{b}})}\BibitemShut {NoStop}%
\bibitem [{\citenamefont {Gebremichael}\ \emph {et~al.}(2005)\citenamefont
  {Gebremichael}, \citenamefont {Vogel}, \citenamefont {Bergroth},
  \citenamefont {Starr},\ and\ \citenamefont
  {Glotzer}}]{GebremichaelEtAlJCPB2005}%
  \BibitemOpen
  \bibfield  {author} {\bibinfo {author} {\bibfnamefont {Y.}~\bibnamefont
  {Gebremichael}}, \bibinfo {author} {\bibfnamefont {M.}~\bibnamefont {Vogel}},
  \bibinfo {author} {\bibfnamefont {M.}~\bibnamefont {Bergroth}}, \bibinfo
  {author} {\bibfnamefont {F.}~\bibnamefont {Starr}}, \ and\ \bibinfo {author}
  {\bibfnamefont {S.}~\bibnamefont {Glotzer}},\ }\href@noop {} {\bibfield
  {journal} {\bibinfo  {journal} {J.~Phys.~Chem. B}\ }\textbf {\bibinfo
  {volume} {109}},\ \bibinfo {pages} {15068} (\bibinfo {year}
  {2005})}\BibitemShut {NoStop}%
\bibitem [{\citenamefont {Chacko}\ \emph {et~al.}(2019)\citenamefont {Chacko},
  \citenamefont {Sollich},\ and\ \citenamefont {Fielding}}]{ChackoPRL2019}%
  \BibitemOpen
  \bibfield  {author} {\bibinfo {author} {\bibfnamefont {R.~N.}\ \bibnamefont
  {Chacko}}, \bibinfo {author} {\bibfnamefont {P.}~\bibnamefont {Sollich}}, \
  and\ \bibinfo {author} {\bibfnamefont {S.~M.}\ \bibnamefont {Fielding}},\
  }\href@noop {} {\bibfield  {journal} {\bibinfo  {journal} {Phys.\ Rev.\
  Lett.}\ }\textbf {\bibinfo {volume} {123}},\ \bibinfo {pages} {108001}
  (\bibinfo {year} {2019})}\BibitemShut {NoStop}%
\bibitem [{\citenamefont {Nishikawa}\ \emph {et~al.}(2022)\citenamefont
  {Nishikawa}, \citenamefont {Ozawa}, \citenamefont {Ikeda}, \citenamefont
  {Chaudhuri},\ and\ \citenamefont {Berthier}}]{Nishikawa2022}%
  \BibitemOpen
  \bibfield  {author} {\bibinfo {author} {\bibfnamefont {Y.}~\bibnamefont
  {Nishikawa}}, \bibinfo {author} {\bibfnamefont {M.}~\bibnamefont {Ozawa}},
  \bibinfo {author} {\bibfnamefont {A.}~\bibnamefont {Ikeda}}, \bibinfo
  {author} {\bibfnamefont {P.}~\bibnamefont {Chaudhuri}}, \ and\ \bibinfo
  {author} {\bibfnamefont {L.}~\bibnamefont {Berthier}},\ }\href {\doibase
  10.1103/PhysRevX.12.021001} {\bibfield  {journal} {\bibinfo  {journal}
  {Phys.~Rev. X}\ }\textbf {\bibinfo {volume} {12}},\ \bibinfo {pages} {021001}
  (\bibinfo {year} {2022})}\BibitemShut {NoStop}%
\bibitem [{\citenamefont {Folena}\ \emph {et~al.}(2020)\citenamefont {Folena},
  \citenamefont {Franz},\ and\ \citenamefont
  {Ricci-Tersenghi}}]{FolenaPRX2020}%
  \BibitemOpen
  \bibfield  {author} {\bibinfo {author} {\bibfnamefont {G.}~\bibnamefont
  {Folena}}, \bibinfo {author} {\bibfnamefont {S.}~\bibnamefont {Franz}}, \
  and\ \bibinfo {author} {\bibfnamefont {F.}~\bibnamefont {Ricci-Tersenghi}},\
  }\href {\doibase 10.1103/PhysRevX.10.031045} {\bibfield  {journal} {\bibinfo
  {journal} {Phys.~Rev. X}\ }\textbf {\bibinfo {volume} {10}},\ \bibinfo
  {pages} {031045} (\bibinfo {year} {2020})}\BibitemShut {NoStop}%
\bibitem [{\citenamefont {Folena}\ \emph {et~al.}(2021)\citenamefont {Folena},
  \citenamefont {Franz},\ and\ \citenamefont
  {Ricci-Tersenghi}}]{FolenaEtalJStatMech2021}%
  \BibitemOpen
  \bibfield  {author} {\bibinfo {author} {\bibfnamefont {G.}~\bibnamefont
  {Folena}}, \bibinfo {author} {\bibfnamefont {S.}~\bibnamefont {Franz}}, \
  and\ \bibinfo {author} {\bibfnamefont {F.}~\bibnamefont {Ricci-Tersenghi}},\
  }\href {\doibase 10.1088/1742-5468/abe29f} {\bibfield  {journal} {\bibinfo
  {journal} {J.~Stat.~Mech.}\ }\textbf {\bibinfo {volume} {2021}},\ \bibinfo
  {pages} {033302} (\bibinfo {year} {2021})}\BibitemShut {NoStop}%
\bibitem [{\citenamefont {Gonzalez-Lopez}\ and\ \citenamefont
  {Lerner}(2020)}]{GonzalezLopezLerner2020}%
  \BibitemOpen
  \bibfield  {author} {\bibinfo {author} {\bibfnamefont {K.}~\bibnamefont
  {Gonzalez-Lopez}}\ and\ \bibinfo {author} {\bibfnamefont {E.}~\bibnamefont
  {Lerner}},\ }\href {\doibase 10.1063/5.0034719} {\bibfield  {journal}
  {\bibinfo  {journal} {J.~Chem.~Phys.}\ }\textbf {\bibinfo {volume} {153}},\
  \bibinfo {pages} {241101} (\bibinfo {year} {2020})}\BibitemShut {NoStop}%
\bibitem [{\citenamefont {Giampaolo}\ \emph {et~al.}(2023)\citenamefont
  {Giampaolo}, \citenamefont {Alessandro},\ and\ \citenamefont
  {Francesco}}]{FolenaPhysicaA_IntroReview}%
  \BibitemOpen
  \bibfield  {author} {\bibinfo {author} {\bibfnamefont {F.}~\bibnamefont
  {Giampaolo}}, \bibinfo {author} {\bibfnamefont {M.}~\bibnamefont
  {Alessandro}}, \ and\ \bibinfo {author} {\bibfnamefont {Z.}~\bibnamefont
  {Francesco}},\ }\href {\doibase 10.1016/j.physa.2022.128152} {\bibfield
  {journal} {\bibinfo  {journal} {Physica A-Statistical Mechanics and its
  Applications}\ }\textbf {\bibinfo {volume} {631}},\ \bibinfo {pages} {128152}
  (\bibinfo {year} {2023})}\BibitemShut {NoStop}%
\bibitem [{\citenamefont {Durian}(1995)}]{durianPRL1995}%
  \BibitemOpen
  \bibfield  {author} {\bibinfo {author} {\bibfnamefont {D.~J.}\ \bibnamefont
  {Durian}},\ }\href@noop {} {\bibfield  {journal} {\bibinfo  {journal} {Phys.\
  Rev.\ Lett.}\ }\textbf {\bibinfo {volume} {75}},\ \bibinfo {pages} {4780}
  (\bibinfo {year} {1995})}\BibitemShut {NoStop}%
\bibitem [{\citenamefont {Durian}(1997)}]{DurianPRE1997}%
  \BibitemOpen
  \bibfield  {author} {\bibinfo {author} {\bibfnamefont {D.~J.}\ \bibnamefont
  {Durian}},\ }\href@noop {} {\bibfield  {journal} {\bibinfo  {journal} {Phys.\
  Rev.\ E}\ }\textbf {\bibinfo {volume} {55}},\ \bibinfo {pages} {4780}
  (\bibinfo {year} {1997})}\BibitemShut {NoStop}%
\bibitem [{Note1()}]{Note1}%
  \BibitemOpen
  \bibinfo {note} {This aspect will be important when we relate our results to
  the work of Chacko \protect \textit {et al.}~ \cite {ChackoPRL2019}: there,
  all ongoing events at a chosen time were analysed, and the total number of
  particles identified as taking part in an event was kept constant at $10\%$
  of the total number, {\protect \em i.e.}\ at $0.1N$.}\BibitemShut {Stop}%
\bibitem [{\citenamefont {Nath}\ and\ \citenamefont
  {Karmakar}(2025)}]{nath2025growthdynamicstaticcorrelations}%
  \BibitemOpen
  \bibfield  {author} {\bibinfo {author} {\bibfnamefont {S.}~\bibnamefont
  {Nath}}\ and\ \bibinfo {author} {\bibfnamefont {S.}~\bibnamefont
  {Karmakar}},\ }\href {https://arxiv.org/abs/2512.17168} {\enquote {\bibinfo
  {title} {Growth of dynamic and static correlations in the aging dynamics of a
  glass-forming liquid},}\ } (\bibinfo {year} {2025}),\ \Eprint
  {http://arxiv.org/abs/2512.17168} {arXiv:2512.17168 [cond-mat.soft]}
  \BibitemShut {NoStop}%
\bibitem [{Note2()}]{Note2}%
  \BibitemOpen
  \bibinfo {note} {The root mean squared particle speed decay exponent has
  since been found to be $0.92$ for a variety of potentials in two dimensions
  and when quenched from sufficiently high temperature~\cite
  {Nishikawa2022}.}\BibitemShut {Stop}%
\bibitem [{Note3()}]{Note3}%
  \BibitemOpen
  \bibinfo {note} {Note that clusters containing only one particle ($s_p=1$)
  have $R_g=0$ and are not shown in the figure.}\BibitemShut {Stop}%
\bibitem [{\citenamefont {Nagamanasa}\ \emph {et~al.}(2015)\citenamefont
  {Nagamanasa}, \citenamefont {Gokhale}, \citenamefont {Sood},\ and\
  \citenamefont {Ganapathy}}]{NagamanasaNatPhys2015}%
  \BibitemOpen
  \bibfield  {author} {\bibinfo {author} {\bibfnamefont {K.~H.}\ \bibnamefont
  {Nagamanasa}}, \bibinfo {author} {\bibfnamefont {S.}~\bibnamefont {Gokhale}},
  \bibinfo {author} {\bibfnamefont {A.~K.}\ \bibnamefont {Sood}}, \ and\
  \bibinfo {author} {\bibfnamefont {R.}~\bibnamefont {Ganapathy}},\ }\href
  {\doibase 10.1038/NPHYS3289} {\bibfield  {journal} {\bibinfo  {journal}
  {Nat.~Phys.}\ }\textbf {\bibinfo {volume} {11}},\ \bibinfo {pages} {403}
  (\bibinfo {year} {2015})}\BibitemShut {NoStop}%
\bibitem [{\citenamefont {Stevenson}\ \emph {et~al.}(2006)\citenamefont
  {Stevenson}, \citenamefont {Schmalian},\ and\ \citenamefont
  {Wolynes}}]{StevensonNatPhys2006}%
  \BibitemOpen
  \bibfield  {author} {\bibinfo {author} {\bibfnamefont {J.}~\bibnamefont
  {Stevenson}}, \bibinfo {author} {\bibfnamefont {J.}~\bibnamefont
  {Schmalian}}, \ and\ \bibinfo {author} {\bibfnamefont {P.}~\bibnamefont
  {Wolynes}},\ }\href {\doibase 10.1038/nphys261} {\bibfield  {journal}
  {\bibinfo  {journal} {Nat.~Phys.}\ }\textbf {\bibinfo {volume} {2}},\
  \bibinfo {pages} {268} (\bibinfo {year} {2006})}\BibitemShut {NoStop}%
\bibitem [{\citenamefont {Parley}\ \emph {et~al.}(2020)\citenamefont {Parley},
  \citenamefont {Fielding},\ and\ \citenamefont
  {Sollich}}]{ParleyFieldingSollich2020}%
  \BibitemOpen
  \bibfield  {author} {\bibinfo {author} {\bibfnamefont {J.~T.}\ \bibnamefont
  {Parley}}, \bibinfo {author} {\bibfnamefont {S.~M.}\ \bibnamefont
  {Fielding}}, \ and\ \bibinfo {author} {\bibfnamefont {P.}~\bibnamefont
  {Sollich}},\ }\href {\doibase 10.1063/5.0033196} {\bibfield  {journal}
  {\bibinfo  {journal} {Phys.~Fluids}\ }\textbf {\bibinfo {volume} {32}},\
  \bibinfo {pages} {127104} (\bibinfo {year} {2020})}\BibitemShut {NoStop}%
\bibitem [{\citenamefont {Parley}\ \emph {et~al.}(2022)\citenamefont {Parley},
  \citenamefont {Mandal},\ and\ \citenamefont
  {Sollich}}]{ParleyMandalPhysRevMat2022}%
  \BibitemOpen
  \bibfield  {author} {\bibinfo {author} {\bibfnamefont {J.~T.}\ \bibnamefont
  {Parley}}, \bibinfo {author} {\bibfnamefont {R.}~\bibnamefont {Mandal}}, \
  and\ \bibinfo {author} {\bibfnamefont {P.}~\bibnamefont {Sollich}},\ }\href
  {\doibase 10.1103/PhysRevMaterials.6.065601} {\bibfield  {journal} {\bibinfo
  {journal} {Phys.~Rev.~Materials}\ }\textbf {\bibinfo {volume} {6}},\ \bibinfo
  {pages} {065601} (\bibinfo {year} {2022})}\BibitemShut {NoStop}%
\bibitem [{\citenamefont {Rodriguez-Lopez}\ \emph {et~al.}(2023)\citenamefont
  {Rodriguez-Lopez}, \citenamefont {Martens},\ and\ \citenamefont
  {Ferrero}}]{Rodriguez-LopezPRMat2023}%
  \BibitemOpen
  \bibfield  {author} {\bibinfo {author} {\bibfnamefont {G.}~\bibnamefont
  {Rodriguez-Lopez}}, \bibinfo {author} {\bibfnamefont {K.}~\bibnamefont
  {Martens}}, \ and\ \bibinfo {author} {\bibfnamefont {E.~E.}\ \bibnamefont
  {Ferrero}},\ }\href {\doibase 10.1103/PhysRevMaterials.7.105603} {\bibfield
  {journal} {\bibinfo  {journal} {Phys.~Rev.~Materials}\ }\textbf {\bibinfo
  {volume} {7}},\ \bibinfo {pages} {105603} (\bibinfo {year}
  {2023})}\BibitemShut {NoStop}%
\end{thebibliography}%
\end{document}